\IfFileExists{revtex4-2.cls}{\documentclass[aps,prl,reprint,superscriptaddress,floatfix]{revtex4-2}}{\documentclass[10pt,twocolumn]{article}\usepackage[margin=0.7in]{geometry}}
\usepackage[T1]{fontenc}
\usepackage{lmodern}
\usepackage{amsmath,amssymb,mathrsfs,mathtools,bm,graphicx,booktabs,array,xcolor,microtype,placeins}
\makeatletter
\@ifpackageloaded{natbib}{}{\usepackage[numbers,sort&compress]{natbib}}
\makeatother
\usepackage[colorlinks=true,allcolors=blue]{hyperref}
\newcommand{\MI}{\mathrm{MI}}

\newcommand{\figart}[2]{\IfFileExists{figures/#1.pdf}{\includegraphics[width=#2]{figures/#1.pdf}}{\fbox{\parbox[c][0.65in][c]{0.90\linewidth}{\centering Figure artwork: \texttt{\detokenize{#1.pdf}}\\Available in the manuscript's figures directory.}}}}
\newcommand{\todo}[1]{\par\noindent\textcolor{blue}{\textit{To complete: #1}}\par}
\newcommand{\eps}{\varepsilon}
\newcommand{\order}{\mathcal O}
\newcommand{\ket}[1]{\lvert #1\rangle}
\newcommand{\bra}[1]{\langle #1\rvert}
\newcommand{\ave}[1]{\langle #1\rangle}
\newcommand{\tV}{\frac{t^2}{V}}
\newcommand{\vac}{\varnothing}
\newcommand{\zcrit}{z_{\rm dyn}}
\newcommand{\suppsection}[2]{\ifdefined\CombinedPaper\ref{#1}\else#2\fi}
\newcommand{\CombinedPaper}{}

\providecommand{\mg}[1]{\textbf{\textcolor{blue}{(#1 --mg)}}}
\providecommand{\PK}[1]{\textbf{\textcolor{red}{(#1 --PK)}}}
\providecommand{\david}[1]{\textbf{\textcolor{orange}{(#1 --DH)}}}

\begin{document}
\ifdefined\CombinedPaper
  \let\MainTextDocumentEnd\relax
\else
\IfFileExists{revtex4-2.cls}{\documentclass[aps,prl,reprint,superscriptaddress,floatfix]{revtex4-2}}{\documentclass[10pt,twocolumn]{article}\usepackage[margin=0.7in]{geometry}}
\usepackage[T1]{fontenc}
\usepackage{amsmath,amssymb,bm,graphicx,xcolor}
\usepackage[colorlinks=true,allcolors=blue]{hyperref}
\newcommand{\MI}{\mathrm{MI}}
\newcommand{\TMI}{\mathrm{TMI}}
\newcommand{\CAI}{\mathrm{CAI}}
\newcommand{\figart}[2]{\IfFileExists{figures/#1.pdf}{\includegraphics[width=#2]{figures/#1.pdf}}{\fbox{\parbox[c][0.65in][c]{0.90\linewidth}{\centering Figure artwork: \texttt{\detokenize{#1.pdf}}\\Available in the manuscript's figures directory.}}}}
\def\MainTextDocumentEnd{\end{document}}
\newcommand{\suppsection}[2]{\ifdefined\CombinedPaper\ref{#1}\else#2\fi}

\providecommand{\mg}[1]{\textbf{\textcolor{blue}{(#1 --mg)}}}
\providecommand{\PK}[1]{\textbf{\textcolor{red}{(#1 --PK)}}}
\providecommand{\david}[1]{\textbf{\textcolor{orange}{(#1 --DH)}}}

\begin{document}
\fi

\title{Cascade of topological Mott  phases in quasiperiodic Hubbard chains}

\author{Miguel Gonçalves}
\thanks{These authors contributed equally.}
\affiliation{Princeton Center for Theoretical Science, Princeton University, Princeton NJ 08544, USA}

\author{Pradip Kattel}
\thanks{These authors contributed equally.}
\affiliation{Department of Quantum Matter Physics, University of Geneva,
Quai Ernest-Ansermet 24, 1211 Geneva, Switzerland}

\author{Mariana Abreu}
\affiliation{Universidade de Lisboa, CeFEMA-LaPMET, Physics Department, Instituto Superior Técnico, 1049-001 Lisboa, Portugal}

\author{David A. Huse}
\affiliation{Department of Physics, Princeton University, Princeton, New Jersey 08544, USA}

\author{Thierry Giamarchi}
\affiliation{Department of Quantum Matter Physics, University of Geneva,
Quai Ernest-Ansermet 24, 1211 Geneva, Switzerland}

\author{Sarang Gopalakrishnan}
\affiliation{Department of Electrical and Computer Engineering,
Princeton University, Princeton, NJ 08544, USA}

\author{J. H. Pixley}
\affiliation{Department of Physics and Astronomy, Center for Materials Theory,
Rutgers University, Piscataway, New Jersey 08854, USA}
\affiliation{Center for Computational Quantum Physics, Flatiron Institute, New York, New York 10010, USA}

\date{\today}
\begin{abstract}
We obtain the ground-state phase diagram of the fermionic half-filled Aubry-Andr\'e-Hubbard chain by combining exact diagonalization and density-matrix-renormalization-group methods with analytical bosonization and perturbation theory calculations. At large quasiperiodic potential $V$ and interaction strength $U$, we reveal a nested structure of nontopological and topological Mott insulating phases determined by the many-body polarizations $P=0$ and $P=1/2$, respectively, and correlated Anderson insulator phases with gapless charge excitations. In this regime, the nontopological and topological Mott phases that occupy the largest portion of the phase diagram are separated by a correlated Anderson insulator region. As $U$ and $V$ decrease, this region narrows, and our results become consistent with a direct topological transition between the Mott phases at intermediate $U$ and $V$. 
Additionally, using bosonization, we show that both these Mott phases extend down to infinitesimal interaction strength, where further increasing $V$ produces a cascade of topological transitions that becomes increasingly dense as the Aubry-André critical point is approached. 
Our independent numerical and analytical results show excellent agreement in their overlapping regimes. They reveal a rich phase diagram that strongly differs from previous results, featuring a hierarchy of Mott phases with no analog when quasiperiodicity and interactions are considered in isolation.
\end{abstract}
\maketitle

\begin{figure*}[t]
\centering
\figart{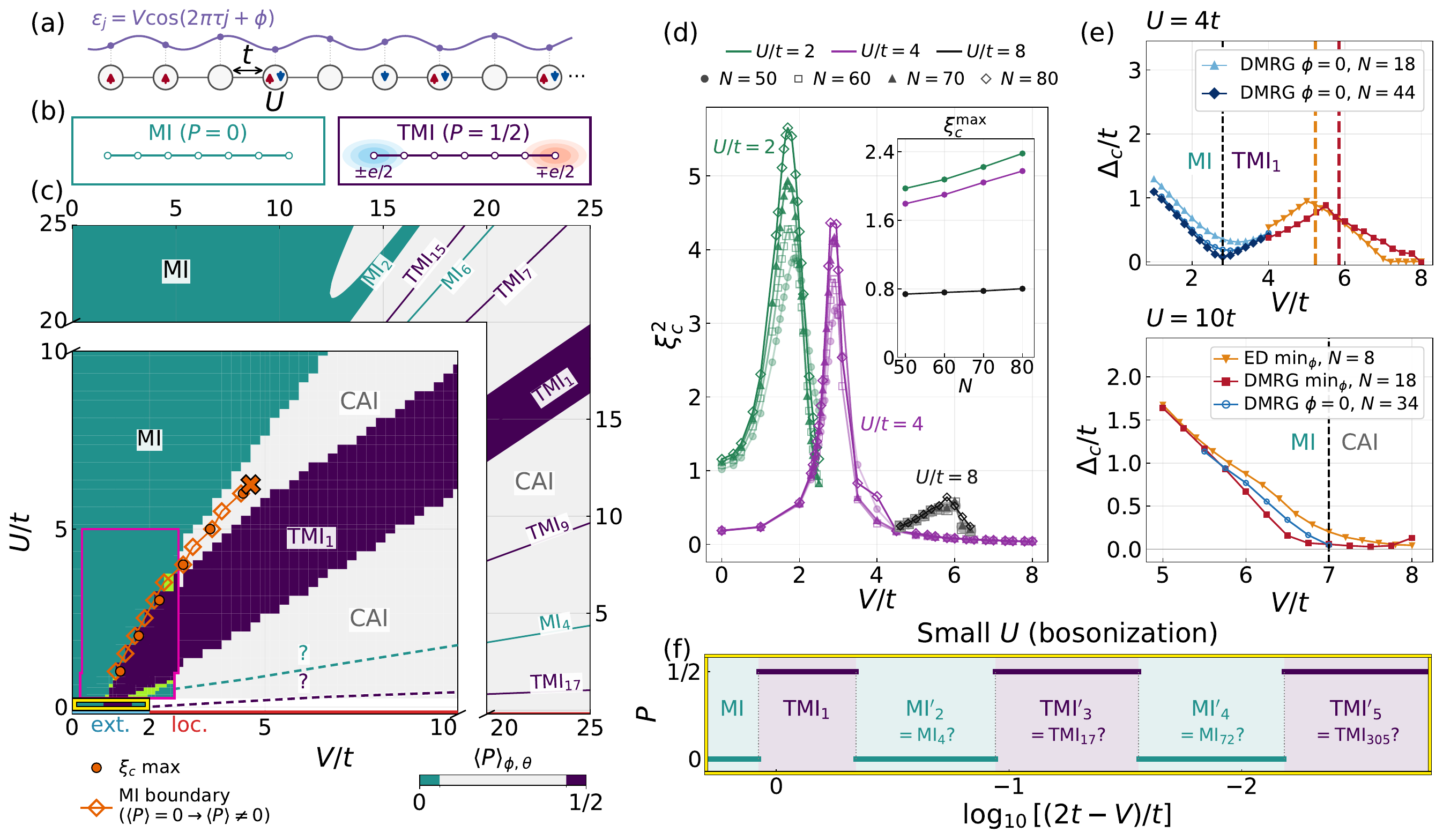}{\textwidth}
\caption{Ground-state phase diagram. (a) Sketch of the model. (b) Representative boundary charges in MI and TMI phases. The TMI sketch shows opposite-sign charges with fractional part $e/2$ modulo $e$. (c) ED and DMRG polarization at intermediate coupling and real-space perturbation theory results at large $U,V$. The magenta box bounds the $N=34$ DMRG data, with light green marking disagreement between sampled $(\phi,\theta)$. Symbols show the $N=80$ charge correlation-length maxima and the $N=34$ MI boundary. The X marks the estimated termination of the direct MI--TMI$_1$ transition. Thin bottom lines denote the non-interacting extended and localized phases. Question marks and dashed connections indicate speculative identifications. (d) The squared charge correlation length $\xi_c^2$ for $N=50,60,70,80$, with darker shades for larger $N$. The inset shows the peak $\xi_c$ versus $N$ for $U/t=2,4,8$. (e) Charge gaps at $U=4t$ (upper) and $10t$ (lower). The upper black dashed line marks the $N=80$ maximum of $\xi_c$, while the colored dashed lines mark the atomic TMI$_1$ resonances for the corresponding approximants. (f) Small-$U$ bosonization results for the region in the yellow box in (c). See End Matter for the numerical parameters.}
\label{fig:phase}
\end{figure*}

\paragraph{Introduction.}

The effects of quasiperiodicity on quantum many-body systems have attracted sustained interest thanks to their experimental accessibility in ultracold atoms~\cite{Roati2008,Fallani2007,Deissler2010,Tanzi2013,DErrico2014,Schreiber2015,Kohlert2019,An2021,Wang2022InteractionMobility,Shimasaki2024,PhysRevLett.133.123401} and, more recently, moir\'e materials and other van der Waals heterostructures~\cite{Ahn2018Quasicrystal,Yao2018Quasicrystal,Uri2023Quasicrystal,Hao2024Quasicrystal,Lai2025Quasicrystal,Li2025Quasicrystal,Liu2026SemiconductorQuasicrystal,Xia2025MagicContinuum,Hoke2026Trilayer}.
On the other hand, Mott physics is the paradigmatic manifestation of strong correlations where repulsive interactions can turn a metallic system at commensurate filling into an insulator ~\cite{LiebWu1968,ImadaFujimoriTokura1998,Giamarchi1997Mott,giamarchi2004quantum}.
Bringing quasiperiodicity and interactions together raises a fundamental question of whether they can conspire to create new types of strongly-correlated phases.

Noninteracting one-dimensional quasiperiodic systems have been understood very well, thanks to analytical and rigorous results on the Aubry-Andr\'e model, including its localization transition and Cantor spectrum~\cite{AubryAndre,Jitomirskaya1999,AvilaJitomirskaya2006,AvilaJitomirskaya2009,Avila2015Global}. Generalizations of the Aubry-Andr\'e model support energy-dependent mobility edges~\cite{SoukoulisEconomou1982,BiddleDasSarma2010,Bodyfelt2014,DanieliBodyfeltFlach2015,GaneshanPixleyDasSarma2015,an2018engineering,Deng2019PowerLaw,Wang2020Mosaic,Yao2019Shallow,An2021} and extended regions of multifractal critical states~\cite{KohmotoSutherlandTang1987,HanThoulessHiramotoKohmoto1994,LiuGhoshChong2015,Wang2020RamanCritical,Liu2022Anomalous,Wang2022Coexisting,Zhou2023ExactCritical,10.21468/SciPostPhys.13.3.046,RG_paper,Goncalves2023CriticalDualities}. Furthermore, quasiperiodic systems can inherit nontrivial topology from higher dimensions, with the mapping between the Aubry-Andr\'e model and the 2D Harper/Hofstadter model being a quintessential example~\cite{Harper1955,Hofstadter1976,Kraus2012Pumping,KrausZilberberg2012Equivalence,MarraNitta2020,Gottlob2025,Moustaj2025Polarization}.


Interacting bosonic systems with quasiperiodicity have been extensively studied in both one~\cite{PhysRevLett.91.080403,PhysRevA.68.023604,PhysRevA.78.013625,Deng2009WeakBosons,Ray2016Bosons,orso2009lattice} and two dimensions~\cite{Zhang2015Bosons2D,NiederleRieger2015,GautierYaoSanchezPalencia2021,ZhuYaoSanchezPalencia2023}, revealing superfluid, Mott-insulating and Bose-glass phases. In 1D, additional gapped phases can occur at incommensurate densities~\cite{PhysRevA.78.023628,PhysRevA.77.063605,PhysRevLett.125.060401,MatsudaTezukaKawakami2014}, including topologically nontrivial incommensurate density-wave phases. The interplay between interactions and quasiperiodicity has also been studied in fermionic systems, predominantly for spinless models. In several regimes, the low-energy physics is controlled mainly by either interactions or quasiperiodicity. Examples include the survival of localization for sufficiently weak interactions deep in the localized regime~\cite{PhysRevLett.115.180401,Mastropietro2016Localization,Mastropietro2017,Mastropietro2022Drude}, and the irrelevance of short-range interactions at quasiperiodic localization transitions~\cite{PhysRevB.65.115114,PhysRevB.101.174203,PhysRevB.109.014211}.  Rigorous weak-quasiperiodicity studies also established the persistence of quasiperiodic spectral gaps~\cite{Mastropietro1999,Mastropietro2016Dense}. Conversely, the Mott charge gap can survive quasiperiodic modulation, as found for strong repulsion in Fibonacci Hubbard chains~\cite{PhysRevLett.86.1331}.

On the other hand, quasiperiodicity and interactions can also jointly reveal new interesting low-energy physics \cite{PhysRevLett.83.3908,PhysRevB.65.014201,goncalves2023incommensurability,Hida2004Fibonacci,Hida2004XXZ,Vieira2005PRL,Vieira2005XXZ,Agrawal2020,Conte2024FractalHubbard,Mastropietro2017Spinful,Mondal2026,vongkovit2024effective,PhysRevLett.126.036803}. Examples include interaction-dependent metal–insulator transitions in self-similar potentials, whose dense Fourier spectrum allows scattering processes that control the low-energy behavior~\cite{PhysRevLett.83.3908,PhysRevB.65.014201}, new types of charge order arising from the combination of interactions and multifractality in narrow-band systems~\cite{goncalves2023incommensurability} and self-similar RG flows into fixed points controlled by quasiperiodicity in quasiperiodic Heisenberg chains \cite{Hida2004Fibonacci,Hida2004XXZ,Vieira2005PRL,Vieira2005XXZ,Agrawal2020,tang2025measurement}. Experiments on moiré heterostructures have also revealed signatures of correlation-induced gaps~\cite{Lai2025Quasicrystal}, as well as flavor-symmetry breaking and superconductivity~\cite{Uri2023Quasicrystal,Xia2025MagicContinuum}, in regimes where quasiperiodic effects are expected to be strong. Moiré-modulated 2D topological insulators offer further experimental
motivation: incommensurate moiré potentials can introduce quasiperiodicity
along their interacting 1D helical edges. Quantum spin Hall states and
moiré-modulated electronic structures have been observed in
germanene~\cite{Bampoulis2023Germanene,Bampoulis2024TwistedGermanene},
while theory predicts that moiré potentials can tune interaction-induced
edge gaps~\cite{ChouCanoPixley2021}.


We consider the Fermionic Aubry-Andr\'e-Hubbard model at half-filling with a quasiperiodic potential of golden-mean wave vector, illustrated in Fig.~\ref{fig:phase}(a). This model has been previously explored numerically, where Mott insulating (MI), Luttinger liquid (LL), and gapless correlated Anderson insulator (CAI) phases were proposed~\cite{PhysRevB.110.165117}. In this work, we obtain the ground-state phase diagram using a combination of exact diagonalization (ED) and density matrix renormalization group (DMRG), together with analytical techniques such as bosonization and real-space perturbation theory. Our phase diagram in the quasiperiodic strength ($V$) and interaction strength ($U$) plane is summarized in Fig.~\ref{fig:phase}(c). In the atomic limit ($U/t,V/t\rightarrow \infty$), only the MI and a correlated Anderson insulator (CAI) phase with gapless spin and charge excitations exist. At large but finite $U/t$ and $V/t$, charge resonances generate a hierarchy of nontopological Mott insulators (MI$_n$) and topological Mott insulators (TMI$_n$), with each phase indexed by the separation $n$ between the resonant sites, as detailed below. As $U$ and $V$ decrease, the CAI region between the MI and the leading TMI$_1$ phase narrows, and our results become compatible with a direct topological transition [Figs.~\ref{fig:phase}(d,e)]. TMI$_1$ extends down to infinitesimally small $U$, being the first topological phase in a cascade of transitions that take place as $V$ approaches $2t$, the $U=0$ critical point of the Aubry-André localization transition [Fig.~\ref{fig:phase}(f)].

\paragraph{Model, symmetries and many-body observables.}
We consider the half-filled, spin-1/2 fermionic Aubry-Andr\'e-Hubbard chain,
\begin{equation}
 \begin{aligned}
 H=&-t\sum_{j,\sigma}\big(c^\dagger_{j+1,\sigma}c_{j,\sigma}+c^\dagger_{j,\sigma}c_{j+1,\sigma}\big)\\
 &+U\sum_j n_{j\uparrow}n_{j\downarrow}+\sum_j(\varepsilon_j-\mu) n_j~.
 \end{aligned}
 \label{eq:H}
\end{equation}
where $n_j=n_{j\uparrow}+n_{j\downarrow}$, $U\geq0$, $\varepsilon_j=V\cos(2\pi\tau j+\phi)$ and $\tau=(1+\sqrt5)/2$. We work at particle number $N_e=N$, with $N$ the number of sites, and measure energies in units of $t$. For the numerical calculations, we use both open and periodic boundary conditions (OBC and PBC).  
With PBC we use rational approximants of $\tau$ and a boundary twist $\theta$  
(see End Matter for the approximants and the used $(\theta,\phi)$ phases).
The Hamiltonian conserves charge and has spin $SU(2)$ symmetry.  For even $N$, it falls in the class of bipartite models for which Lieb's theorem ensures that the ground state is in the $S=0$ sector \cite{Lieb1989TwoTheorems}. For commensurate approximant rings with even $N$ the Hamiltonian has an additional symmetry $\mathcal A\equiv\mathcal T T_{N/2}\mathcal P$ for any fixed $(\phi,\theta)$, with $\mathcal T$ time reversal, $\mathcal P$ particle-hole conjugation and $T_{N/2}$ translation by $N/2$ (see SM). This fixes the bulk half-filling chemical potential to $\mu=U/2$. 

The central quantity to distinguish the different charge gapped phases is the many-body polarization~\cite{Resta}, which is proportional to the Berry phase of the ground-state wavefunction. For the normalized ground state $|\Psi\rangle$, we define
\begin{equation}
 \begin{aligned}
 Z&=\exp\left[\frac{2\pi i}{N}\sum_j j~\delta n_j\right],\\
 \mathcal Z&=\langle\Psi|Z|\Psi\rangle,\qquad
 P=\frac{\arg \mathcal Z}{2\pi}\pmod1 ~.
 \end{aligned}
 \label{eq:P}
\end{equation}
Here $\delta n_j=n_j-1$. Since $\mathcal A Z\mathcal A^{-1}=Z$, a nondegenerate ground state has real $\mathcal Z$. Hence, its sign gives $P=0$ or $1/2$ when $\mathcal Z\ne0$. The neutralizing background fixes $P=0$ for the topologically trivial MI. Note that the symmetry $\mathcal A$ ensures quantization of $P$ for all $\phi$ and $\theta$ if the ground-state is nondegenerate. For charge gapless systems, the finite-size charge gap is generally finite, as is the case in the present model, and the polarization can remain quantized. However, in this case $P$ does not generically take a single value for arbitrary phases $\phi$ and $\theta$ since the charge gap can close at some phases (for which the polarization is undefined).

We also inspect the charge gap $\Delta_c=E(N+1)+E(N-1)-2E(N)$, where $E(N_e)$ is the ground-state energy in the sector with $N_e$ electrons, and the charge correlation length $\xi_c$, defined by $\xi_c^2=-\sum_{i,j}(i-j)^2 C_c(i,j)/(2N)$, with $C_c(i,j)=\langle\delta n_i\delta n_j\rangle_c$ the connected charge correlation function.

\begin{figure}[t]
\centering
\figart{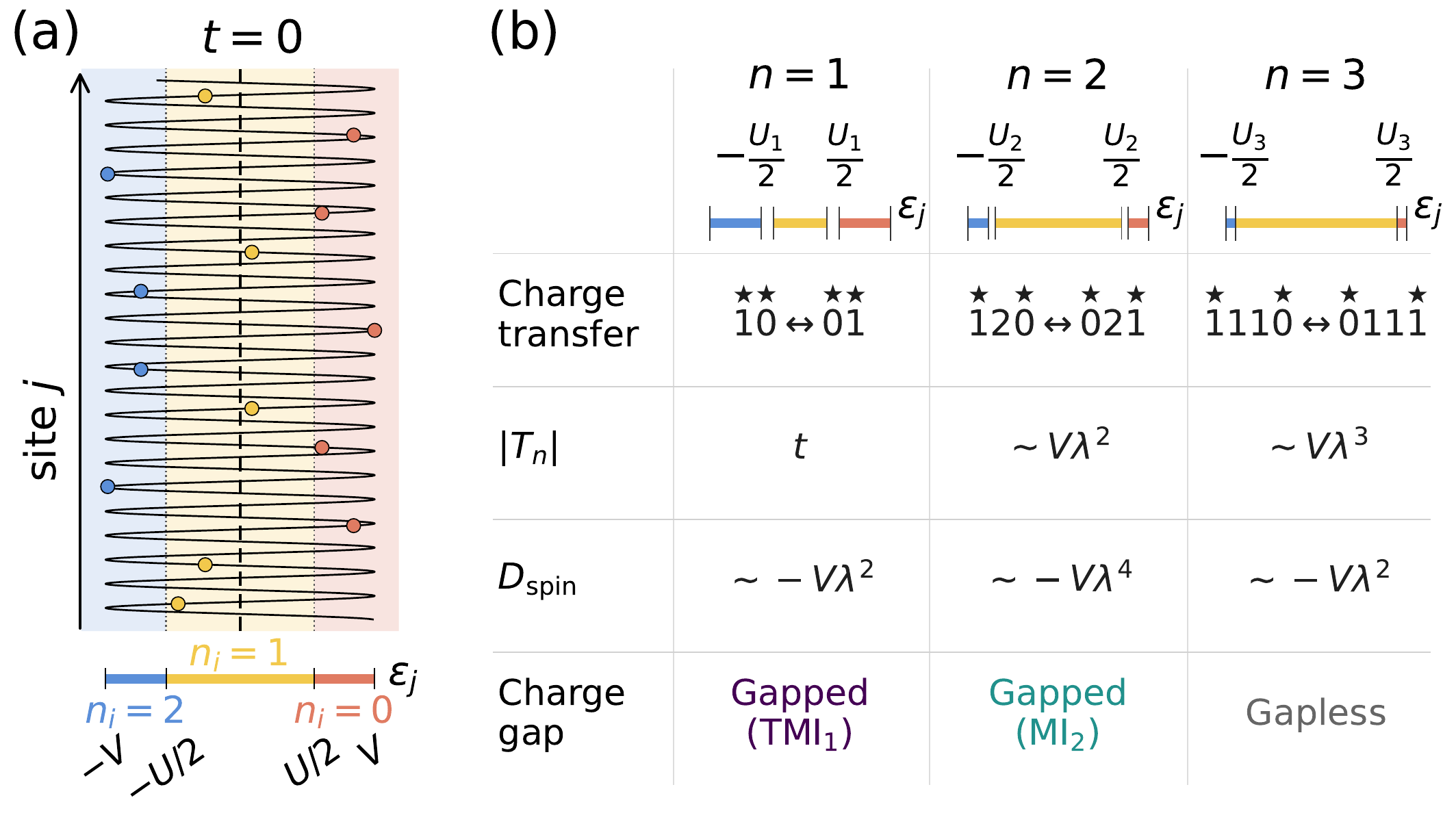}{\columnwidth}
\caption{Strong-coupling results at large $U/t$ and $V/t$. (a) Atomic occupations versus onsite potential $\varepsilon_j$. (b) Charge transfer and spin exchange for $n=1,2,3$. Stars mark resonant sites with degenerate occupations 0 and 1. The table gives the leading-order charge-transfer amplitude $|T_n|$, the spin-exchange contribution $D_{\rm spin}$, and the resulting charge-gap behavior to leading order in $\lambda=t/V$.}
\label{fig:resonances}
\end{figure}

\paragraph{Strong $U/t$ and $V/t$ phase diagram.}
In the $t=0$ atomic limit  [Fig.~\ref{fig:resonances}(a)], sites with potentials below $-U/2$ (above $U/2$) are doubly occupied (empty), while the remaining sites are singly occupied. For $U>2V$ the charge gap is $U-2V$, while for $0<U<2V$ the atomic system is charge gapless. Hopping can open a gap when two sites separated by $n$ bonds are resonant at an occupation threshold, which occurs for
\begin{equation}
 U_n=2V|\cos(\pi n\tau)|.
 \label{eq:rays}
\end{equation}
At the upper threshold $\varepsilon_j=\varepsilon_{j+n}=U/2$, the occupation of each resonant site is degenerate between 0 and 1. We calculate the lowest energies $E_r$ of a resonant word with $r=0,1,2$ electrons on the two threshold sites. Charge transfer mixes the degenerate configurations $(1,0)$ and $(0,1)$, lowering $E_1$. When the one-electron sector is lowest, the local charge gap is $\Delta_{\rm loc}=E_0+E_2-2E_1$. The leading-order width of this phase in $U$ is $\Delta U=2\Delta_{\rm loc}$ (see SM). Charge transfer across $n$ bonds contributes $2|T_n|\sim V\lambda^n$ to the local gap, with $\lambda=t/V$.

There is, however, an important competing effect due to spin exchange that can dominate over the charge transfer mechanism. We denote the spin-exchange contribution to the local gap by $D_{\rm spin}=E_0^{\rm spin}+E_2^{\rm spin}-2E_1^{\rm spin}$, where $E_r^{\rm spin}$ is the lowest energy of the effective spin Hamiltonian with $r$ electrons on the two resonant sites, before charge transfer is included. Reflection symmetry about the center of the resonant word implies $D_{\rm spin}\leq0$ (see SM). When spin exchange dominates, no charge gap opens at leading order.

Figure~\ref{fig:resonances}(b) illustrates the competition between charge transfer and spin exchange for $n=1,2,3$.  Charge transfer for the $n=1$ word $\star\star$ opens the TMI$_1$ gap at order $t$, with exchange contributions only arising at order $V\lambda^2$. For the $n=3$ word $\star11\star$, exchange at order $V\lambda^2$ dominates transfer at order $V\lambda^3$, and no TMI$_3$ phase exists. The surviving MI$_n$/TMI$_n$ phases through $n=17$ are $n=1,2,4,6,7,9,15,17$ (see SM). The surviving phases have $P_n=n/2\pmod1$ [Fig.~\ref{fig:phase}(c), see SM]. We denote the even-$n$ phases by MI$_n$ and the topological odd-$n$ phases by TMI$_n$; primes distinguish the higher small-$U$ phases from this strong-coupling indexing. 

The resonances at $n^{(j)}=F_{3j}/2=1,4,17,72,\ldots$, where $F_j$ is the $j$-th Fibonacci number, have no interior spins/$n_i=1$ ocupations. Each of these resonances occurs at a smaller $U/V$ than all resonances of lower order. Surviving phases between them require higher-order transfer and have parametrically smaller gaps. Their slopes $U_{n^{(j)}}/V$ approach a successive ratio of $\tau^{-3}$ and their polarizations alternate, motivating the conjectured connections in Fig.~\ref{fig:phase}(c) (see SM).

\begin{figure}[t]
\centering
\figart{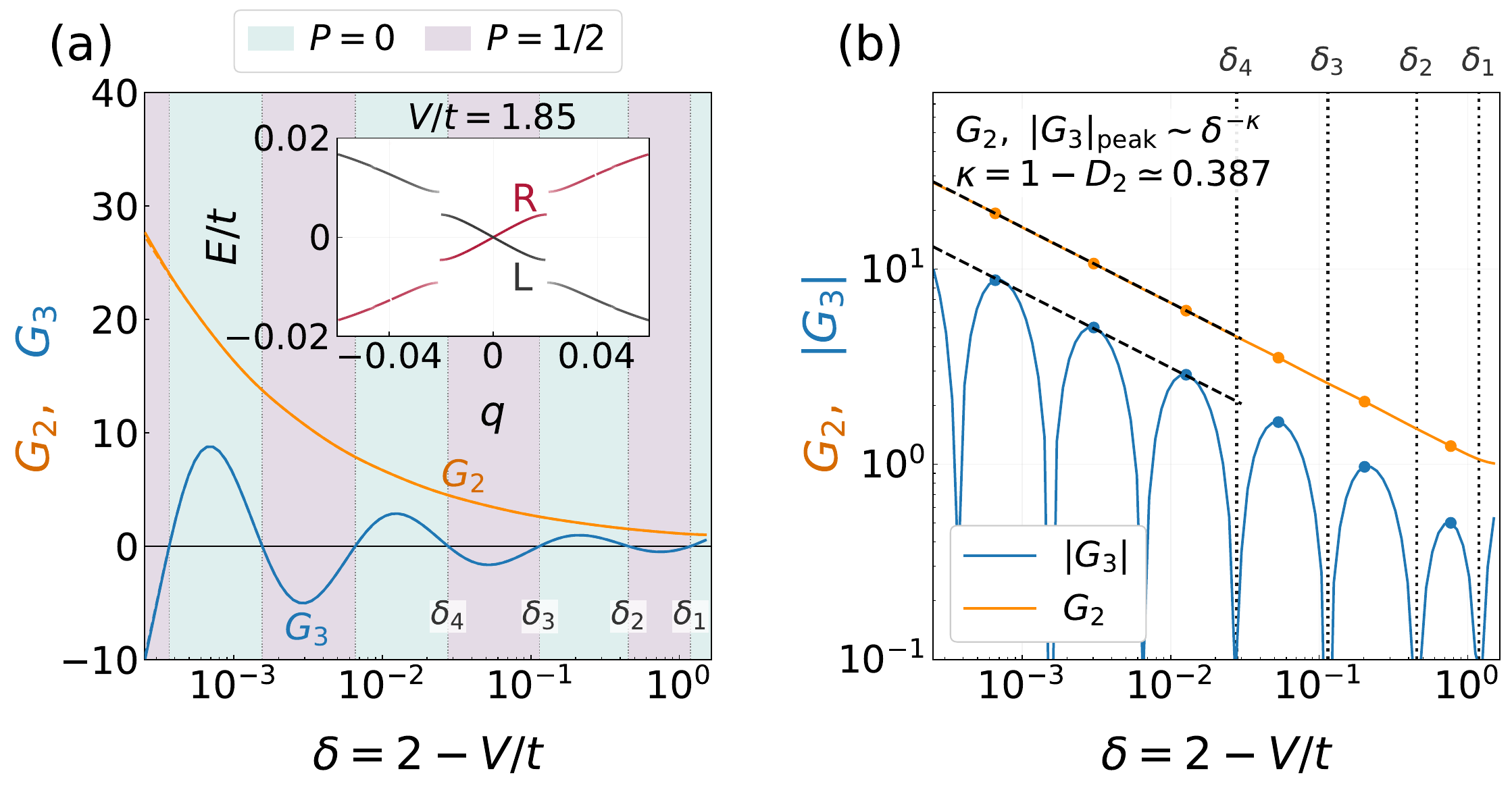}{\columnwidth}
\caption{Weak-$U$ bosonization results. (a) Dressed couplings $G_2,G_3$ versus $\delta=2-V/t$. Shading shows the polarization selected by the sign of $G_3$. The first four transitions are marked in both panels at $\delta_j=2-V_j^*/t$, where $G_3(V_j^*)=0$. The inset at $V/t=1.85$ shows the exact low-energy dispersion, with the right (crimson) and left (charcoal) branches identified by their overlap with the ansatze used to derive Eq.~\eqref{eq:fields}.  (b) Scaling of $G_2$ and $|G_3|$. Dashed guides use $\kappa=1-D_2$, with independently determined $D_2\simeq0.61$ (see SM).}
\label{fig:bosonization}
\end{figure}

\paragraph{Bosonization: Small $U$ phase diagram for $V<2t$.}
We now consider the small $U$ limit, where the phase diagram can be obtained using bosonization for $V<2t$~\cite{giamarchi2004quantum,senechal2004introduction}. At $U=0$ and $V<2t$, the Fermi-level states are extended, while the system has a finite correlation length \cite{AubryAndre}, implying that an effective band description becomes accurate at sufficiently low energies (large enough sizes). This allows us to write the low-energy fermion operators as
\begin{equation}
 c_{j\sigma}\simeq\frac{e^{ik_Fj}u(\vartheta_j)R_\sigma(j)
 +e^{-ik_Fj}u^*(\vartheta_j)L_\sigma(j)}{\sqrt{\mathcal N_u}}~.
 \label{eq:fields}
\end{equation}

Here $k_F=\pi/2$, $\vartheta_j=2\pi\tau j+\phi$, and $\mathcal N_u=\langle|u|^2\rangle_\vartheta$. We also have $u(\vartheta)=\sum_m c_m e^{im\vartheta}$, where $c_m$ are the Fourier coefficients of the right-moving Fermi-level eigenstate, $\psi_R(j)\propto e^{ik_Fj}u(\vartheta_j)$ (thus $u$ encodes the quasiperiodic modulation of the plane wave). The left-moving state has the conjugate modulation $u^*$, while the fields $R_\sigma$ and $L_\sigma$ describe slow variations around these two states. 
The inset of Fig.~\ref{fig:bosonization}(a) tests this
description by comparing exact low-energy eigenstates
with the normalized single-particle ansatze
$\psi_{R,q}(j)\propto e^{i(k_F+q)j}u(\vartheta_j)$ and
$\psi_{L,q}(j)\propto e^{i(-k_F+q)j}u^*(\vartheta_j)$ used to derive Eq.~\eqref{eq:fields} (see SM).
Choosing the branch and momentum $q$ that maximize the squared
overlap reveals an effective miniband with
linear dispersion and overlaps close to 1 at
sufficiently low energies, even when $V$ is close to $2t$.

Substituting Eq.~\eqref{eq:fields} into the Hubbard interaction gives the effective $g$-ology couplings
$g_1=g_2=g_4=UG_2$ and $g_3=UG_3$, where
\begin{equation}
G_2=\frac{\langle|u|^4\rangle_\vartheta}{\mathcal N_u^2},\qquad
G_3=\frac{\langle u^4\rangle_\vartheta}{\mathcal N_u^2}.
\label{eq:G}
\end{equation}
Here, $\langle\cdot\rangle_\vartheta$ denotes the average over $0\leq\vartheta<2\pi$, and $G_2$ and $G_3$ are dimensionless overlap coefficients of the dressed states. The usual $g$-ology charge-umklapp coupling is $g_3=UG_3$. The resulting bosonized Hamiltonian is
\begin{equation}
 \begin{aligned}
 H_{\rm bos}=&\sum_{\nu=c,s}\frac{v_\nu}{2\pi}\int \mathrm{d}x
 \big[K_\nu(\partial_x\theta_\nu)^2+K_\nu^{-1}(\partial_x\varphi_\nu)^2\big]\\
 &+\frac{2U}{(2\pi a)^2}\int \mathrm{d}x
 \big[G_3\cos(\sqrt8\varphi_c)+G_2\cos(\sqrt8\varphi_s)\big],
 \end{aligned}
 \label{eq:bos}
\end{equation}
where $\nu=c,s$ labels charge and spin, $v_\nu$ and $K_\nu$ are the corresponding velocities and Luttinger parameters, $\varphi_\nu,\theta_\nu$ are dual fields, and $a$ is a short-distance cutoff. At weak $U$, $K_c=1-UG_2(V)/[2\pi v^*(V)]+O(U^2)$, where $v^*(V)$ is the Fermi velocity of the noninteracting dressed band. For $U>0$, the spin sector remains gapless, with $K_s\to1$ and logarithmic corrections from marginally irrelevant backscattering~\cite{giamarchi2004quantum}. Charge umklapp is instead relevant whenever $G_3\ne0$, opening a charge gap for arbitrarily small positive $U$~\cite{giamarchi2004quantum,voit1995one}. At leading order in weak $U$, the charge gap is
\begin{equation}
\Delta_c\simeq\Lambda\exp\left[-\frac{\pi v^*(V)}{U G_2(V)}\frac{\operatorname{arccosh}\left(1/|r(V)|\right)}{\sqrt{1-r(V)^2}}\right],
\label{eq:bosonization_gap}
\end{equation}
where $\Lambda$ is a nonuniversal ultraviolet scale and $r(V)=G_3(V)/G_2(V)$, where $G_2$ and $G_3$ are defined in Eq.$\,$\ref{eq:G}. 

The sign of $G_3$ determines where the charge field is pinned. The two pinning patterns differ by $\Delta\varphi_c=\pi/\sqrt8$, resulting in a polarization shift of $\Delta P=\sqrt2\,\Delta\varphi_c/\pi\pmod1 = 1/2$ (see SM). We use the convention $P=0$ for $G_3>0$ and $P=1/2$ for $G_3<0$, compatible with the definition in Eq.~\eqref{eq:P}. Within the leading weak-coupling theory, the zeros of $G_3$ therefore give the topological transitions at small $U$. We denote the successive zeros of $G_3(V)$ by $V_j^*$, ordered as ($V_1^*<V_2^*<\cdots<2t$). Near a zero $V_j^*$, the charge gap closes as $\Delta_c\propto|G_3(V)|^{1/(2-2K_c)}\propto|V-V_j^*|^{1/(2-2K_c)}$.

Figure~\ref{fig:bosonization}(a) shows the calculated $G_2$ and $G_3$, with the corresponding polarization indicated by the background color. The first topological transition occurs at $V\simeq0.81t$ and separates the MI and TMI$_1$ phases. As $V$ approaches $2t$, a cascade of phases with alternating polarization occurs, depicted in the yellow box in Fig.~\ref{fig:phase}(c) and enlarged in Fig.~\ref{fig:phase}(f). The transition points $V_j^*$ become increasingly close to $2t$, with $\delta_{j+1}/\delta_j\to\tau^{-3}$ for $\delta_j=2-V_j^*/t$. Here $j=1,2,\ldots$ orders the successive transitions as $V$ increases. This is the same asymptotic ratio found for the special strong-coupling MI$_n$/TMI$_n$ phases with resonance separations $n^{(j)}=F_{3j}/2=1,4,17,\ldots$, which further supports the weak- and strong-coupling phase connections conjectured in Fig.~\ref{fig:phase}. 

The couplings $G_2$ and $|G_3|$ also increase as the Aubry-Andr\'e critical point is approached. Figure~\ref{fig:bosonization}(b) shows that $G_2$ and the peak values of $|G_3|$ scale as $\delta^{-\kappa}$, with $\delta=2-V/t$. This enhancement directly follows from the spatial structure of the normalized single-particle Fermi-level eigenstate $\psi_F$, with $\sum_j|\psi_F(j)|^2=1$. Eq.~\eqref{eq:G} gives $G_{2,N}=N\,\mathrm{IPR}(\psi_F)$, so the critical scaling $\mathrm{IPR}(\psi_F)\sim N^{-D_2}$ yields $\kappa=1-D_2\simeq0.39$ for $D_2\simeq0.61$ (see SM), compatible with the observed scaling in Fig.~\ref{fig:bosonization}(b). Combining this enhancement with the decreasing velocity, $v^*/t\sim\delta^{z-1}$, where $z$ is the dynamical critical exponent, gives a dimensionless interaction strength $UG_2/(\pi v^*)\sim(U/t)\delta^{-(z-D_2)}$, with the same scaling obtained from the peaks of $U|G_3|/(\pi v^*)$. This dimensionless coupling measures how the dressed interaction scales relative to the low-energy kinetic scale and has a scaling exponent
\begin{equation}
 y_U=z-D_2\simeq1.22~.
 \label{eq:relevance}
\end{equation}
An independent critical RG analysis at $V=2t$ gives the same positive
RG exponent for the Hubbard interaction, consistent
with the scaling above (see SM).

\paragraph{ED and DMRG numerical results at intermediate $U/t$ and $V/t$.}
As $U/t$ and $V/t$ decrease from the $U,V\gg t$ limit, the CAI region separating MI and TMI$_1$ narrows. For $U/t=2,4,6$, Fig.~\ref{fig:phase}(d) shows peaks in $\xi_c^2$ that grow with size, consistent with a divergence at a direct MI--TMI$_1$ topological transition. At $U/t=8$, the peaks do not show comparable growth, which is compatible with a transition between the MI and the charge-localized CAI. The average polarization results also show a transition from $P=0$ to $P=1/2$ that sharpens with increasing system size, consistent with a MI--TMI$_1$ topological transition. At $U/t=7$, the polarization averaged over $(\phi,\theta)$ takes intermediate values once we leave the $P=0$ MI phase, consistent with entering the CAI (see SM).

In Fig.~\ref{fig:phase}(e), the gap at $U=4t$ shows a minimum that decreases with system size at the MI--TMI$_1$ transition. At larger $V$, the gap decreases again as the system approaches the CAI. At $U=10t$, the MI gap instead closes into the wider CAI region, without reopening. A narrow CAI region extending to smaller $U$ cannot, however, be excluded by our numerical results.

The small-$U$ DMRG results in Fig.~\ref{fig:phase}(c) resolve the MI, TMI$_1$ and MI$'_2$ regions down to $U=0.2t$. The region where the polarization depends on $\phi$ and $\theta$ between TMI$_1$ and MI$'_2$ grows as $U$ decreases. Since this region is absent in the small-$U$ bosonization results, it may be a finite-size consequence of the divergent correlation length as $U$ decreases (see SM).

The MI--TMI$_1$ transition is also accompanied by a change of spin correlations, as shown in the SM. While the MI has the strongest spin correlations at $k=\pi$, in TMI$_1$ peaks develop near $k_*=\pi\tau^{-3}$ and $2\pi-k_*$.
Both bosonization and the $U,V \gg t$ calculations give a simple interpretation for these observed spin correlations. Bosonization relates this change to the different pinning
of the charge field in the two phases, which changes
the allowed spin-correlation wavevectors from
$\pi+2mQ$ in the MI to $\pi+(2m+1)Q$ in TMI$_1$,
with $Q=2\pi\tau$ (see SM). The former include $\pi$,
while the pair $\pi\pm Q$ folds to $\pm k_*$, consistent with the observed peaks. This selects the allowed harmonics, while their relative weights determine the dominant peaks. In the atomic limit, the singly occupied sites carry spin-$1/2$ and have density $\rho_1=(2/\pi)\arcsin[U/(2V)]$. In the TMI$_1$ phase, at $U=2V|\cos(\pi\tau)|$, this gives $\rho_1=\tau^{-3}$, so the observed wavevector $k_*=\pi\tau^{-3}$ corresponds to antiferromagnetic correlations among the diluted spins.

In the TMI phases, $P=1/2$ supports fractional boundary charges $\pm e/2$, as illustrated in Fig.~\ref{fig:phase}(b). In the SM, we illustrate the origin of the fractional boundary charges in the TMI$_1$ phase for $U,V\gg t$ and leave the detailed study of the general case to a separate work.

\paragraph{Discussion.}
We find a hierarchy of nontopological and topological charge-gapped phases distinguished by their many-body polarization. Our weak-coupling cascade arises because quasiperiodic dressing makes the umklapp coupling change sign despite the repulsive on-site interaction. Sign-changing spin backscattering can also arise from finite-range repulsion in Rydberg-dressed Fermi gases~\cite{Lee2023Rydberg}. Real-space perturbation theory and bosonization describe this structure in the strong- and weak-coupling regimes, respectively, while the numerical results show how the two regimes approach one another and support a direct MI--TMI$_1$ transition at intermediate coupling. 
Our phase diagram differs from that reported in Ref.~\cite{PhysRevB.110.165117} and does not support the intervening Luttinger-liquid phase proposed there.

Ultracold-atom realizations provide a natural platform to investigate our predictions. The MI and TMI$_1$ phases span a large portion of the phase diagram, and their different boundary charges can be probed through site-resolved density measurements. Similar physics can in principle also be realized at the edge of moiré modulated two-dimensional topological insulators. 

The local charge structure provides another perspective. Each site can be empty, singly occupied, or doubly occupied, so the charge sector has three local configurations that can be represented by a spin-$1$ variable $S_j^z=n_j-1\in\{-1,0,+1\}$. In the corresponding charge spin-$1$ description, we can identify the nontopological and topological charge-insulating phases with the large-$D$ and Haldane phases, respectively~\cite{haldane1983nonlinear}. This connection will be investigated in a separate work, including its implications for the non-local string order parameter and boundary excitations.

Acknowledgments: M.G. thanks Pedro Ribeiro for numerous insightful  discussions. MG also thanks  Alex Jacoby  and  Carlo Vanoni for helpful discussions.  M.G. is supported by a postdoctoral research fellowship
at the Princeton Center for Theoretical Science.  P.K. and T.G. are supported by the Swiss National Science Foundation under grant number 200020-219400. J.H.P. has been supported in part by the US Department of Energy Office of Science, Basic Energy Sciences, under Award No.~DE-SC0026023 (work involved the conceptualization and construction of the project, some calculations, as well as the interpretation of results and the presentation).
M.G., P.K. and J.H.P. thank the organizers of the conference 'Quasiperiodicity and Fractality in Quantum Statistical Mechanics 2026' at SISSA, where they started a fruitful collaboration.
The authors used OpenAI Codex (GPT 5.6 Luna and GPT-6 Astra) for code development and debugging, checks of analytical calculations and manuscript revision. The
authors retain full responsibility for this work.

\newcommand{\NumericalEndMatter}{%
\begingroup
\renewcommand{\addcontentsline}[3]{}
\section*{End Matter}
\endgroup
\paragraph{Numerical methods.}
For PBC, the rational approximants are $\tau_c=13/8$, $29/18$, $55/34$, and $71/44$ for $N=8$, $18$, $34$, and $44$, respectively. A twist $\theta$ multiplies the boundary hopping by $\exp(\pm i\theta)$. In Fig.~\ref{fig:phase}(c), the $N=8$ ED average uses a $15\times15$ grid of $(\phi,\theta)$. For $N=34$ DMRG, we use $\{0,\pi/N\}\times\{0,\pi\}$ and estimate the MI boundary where the average departs from zero. Figure~\ref{fig:phase}(d) uses OBC with the golden-mean $\tau$.

In Fig.~\ref{fig:phase}(e), fixed-phase DMRG uses $\phi=0$ with PBC. The $N=8$ ED minimum uses 200 uniformly spaced $\phi$ at $\theta=0$. For the $N=18$ DMRG minima, we use 10 uniformly spaced $\phi$, with 10 twists at $U=4t$ and $\theta=0$ at $U=10t$. We give the cutoff checks and the definition of $\xi_c^2$ in the SM.
}

\ifdefined\CombinedPaper
\NumericalEndMatter
\else
\NumericalEndMatter
\bibliographystyle{apsrev4-1}
\bibliography{refs.bib}
\fi
\MainTextDocumentEnd

\bibliographystyle{apsrev4-1}
\let\SavedBibliographyAddcontentsline\addcontentsline
\renewcommand{\addcontentsline}[3]{}
\bibliography{refs}
\let\addcontentsline\SavedBibliographyAddcontentsline

\clearpage
\ifdefined\onecolumngrid\onecolumngrid\else\onecolumn\fi
\setcounter{section}{0}
\setcounter{equation}{0}
\setcounter{figure}{0}
\setcounter{table}{0}
\setcounter{secnumdepth}{3}
\setcounter{tocdepth}{2}
\renewcommand{\thesection}{S\arabic{section}}
\renewcommand{\thesubsection}{\thesection.\arabic{subsection}}
\renewcommand{\thesubsubsection}{\thesubsection.\arabic{subsubsection}}
\makeatletter
\renewcommand{\p@subsection}{}
\renewcommand{\p@subsubsection}{}
\makeatother
\renewcommand{\theequation}{S\arabic{equation}}
\renewcommand{\thefigure}{S\arabic{figure}}
\renewcommand{\thetable}{S\arabic{table}}
\renewcommand{\theHsection}{supp.\arabic{section}}
\renewcommand{\theHequation}{supp.\arabic{equation}}
\renewcommand{\theHfigure}{supp.\arabic{figure}}
\renewcommand{\theHtable}{supp.\arabic{table}}
\renewcommand{\topfraction}{0.95}
\renewcommand{\bottomfraction}{0.90}
\renewcommand{\textfraction}{0.05}
\renewcommand{\floatpagefraction}{0.80}
\setcounter{totalnumber}{4}
\pdfbookmark[0]{Supplemental Material}{supplement}
\begin{center}
{\large\bfseries Supplemental Material}
\end{center}
\makeatletter
\renewcommand*\l@section{\@dottedtocline{1}{0em}{2.5em}}
\renewcommand*\l@subsection[2]{\@dottedtocline{2}{1.5em}{3.8em}{\hspace*{1.5em}#1}{#2}}
\renewcommand*\l@subsubsection[2]{}
\renewcommand*\l@paragraph[2]{}
\renewcommand\tableofcontents{\begingroup\let\addcontentsline\@gobblethree\section*{Contents}\endgroup\@starttoc{toc}}
\makeatother
\tableofcontents
\clearpage

\ifdefined\CombinedPaper
  \let\SupplementDocumentEnd\relax
\else
\documentclass[10pt]{article}
\usepackage[margin=0.85in]{geometry}
\usepackage[T1]{fontenc}
\usepackage{lmodern}
\usepackage{amsmath,amssymb,mathrsfs,mathtools,bm,graphicx,booktabs,longtable,array,xcolor,microtype,placeins}
\usepackage[numbers,sort&compress]{natbib}
\usepackage[colorlinks=true,allcolors=blue]{hyperref}
\renewcommand{\thesection}{S\arabic{section}}
\renewcommand{\theequation}{S\arabic{equation}}
\renewcommand{\thefigure}{S\arabic{figure}}
\renewcommand{\thetable}{S\arabic{table}}
\newcommand{\todo}[1]{\par\noindent\textcolor{blue}{\textit{To complete: #1}}\par}
\title{Supplemental Material: Charge-insulating phases and polarization in a quasiperiodic Hubbard chain}
\author{}
\date{}
\newcommand{\eps}{\varepsilon}
\newcommand{\order}{\mathcal O}
\newcommand{\ket}[1]{\lvert #1\rangle}
\newcommand{\bra}[1]{\langle #1\rvert}
\newcommand{\ave}[1]{\langle #1\rangle}
\newcommand{\tV}{\frac{t^2}{V}}
\newcommand{\vac}{\varnothing}
\newcommand{\zcrit}{z}
\renewcommand{\topfraction}{0.95}
\renewcommand{\bottomfraction}{0.90}
\renewcommand{\textfraction}{0.05}
\renewcommand{\floatpagefraction}{0.80}
\setcounter{totalnumber}{4}
\setcounter{tocdepth}{2}
\makeatletter
\renewcommand*\l@subsection{\@dottedtocline{2}{1.5em}{3.1em}}
\makeatother
\def\SupplementDocumentEnd{\end{document}}
\begin{document}
\maketitle
\tableofcontents
\clearpage

\fi

\section{Model and symmetries}
\label{sec:SUP_MODEL_SYMMETRIES}


\subsection{Hamiltonian}
We consider the half-filled Aubry--Andr\'e--Hubbard chain,
\begin{equation}
\begin{aligned}
H(\theta,\phi)&=H_t(\theta)+U\sum_{j=1}^N n_{j\uparrow}n_{j\downarrow}
 +\sum_{j=1}^N[\varepsilon_j(\phi)-\mu]n_j,\\
\varepsilon_j(\phi)&=V\cos(Qj+\phi),\qquad Q=2\pi\tau,\qquad
\tau=\frac{1+\sqrt5}{2}.
\end{aligned}
\label{eq:SUP_H}
\end{equation}
Here $N$ is the number of sites, $N_e$ the number of electrons, and $n_j=n_{j\uparrow}+n_{j\downarrow}$. Half-filling means $N_e=N$. We set the lattice spacing to one and keep $t$ explicit. The Hamiltonian conserves electron number and has spin $SU(2)$ symmetry. 

The total electron-number operator is $N_e=\sum_jn_j$. We define the density relative to half-filling by
\begin{equation}
\delta n_j=n_j-1,\qquad \sum_j\delta n_j=N_e-N.
\label{eq:SUP_delta_density}
\end{equation}

For open boundary conditions (OBC),
\begin{equation}
H_t^{\rm OBC}=-t\sum_{j=1}^{N-1}\sum_\sigma
(c^\dagger_{j+1,\sigma}c_{j,\sigma}+\mathrm{H.c.}).
\end{equation}
On a ring we add $-t\sum_\sigma(e^{i\theta}c^\dagger_{N,\sigma}c_{1,\sigma}+\mathrm{H.c.})$, with $\theta$ a generic phase twist/flux.  We can equivalently distribute the flux uniformly and write
\begin{equation}
H_t^{\rm unif}(\theta)=-t\sum_{j=1}^{N}\sum_\sigma
(e^{-i\theta/N}c^\dagger_{j+1,\sigma}c_{j,\sigma}+\mathrm{H.c.}),\qquad c_{N+1,\sigma}=c_{1,\sigma}.
\label{eq:SUP_uniform_flux}
\end{equation}

For periodic chains, we replace $\tau$ by rational approximants $\tau_c=p/N$ with coprime $p,N$, so $Q=2\pi\tau_c$. We take even $N$ so that the half-filled system admits a $S=0$ state. The chemical potential is fixed to $\mu=\frac U2$. This is the bulk half-filling chemical potential fixed by the PBC particle--hole symmetry derived below. 

\subsection{Modified particle-hole symmetry and the polarization quantization}
\label{sec:SUP_PH_POLARIZATION_QUANTIZATION}

In this section, we identify the symmetry that quantizes the many-body polarization and use it to establish the two possible polarization values that distinguish the insulating phases. 

\paragraph{Particle--hole symmetry.}
On the bipartite chain, particle--hole conjugation acts as
\begin{equation}
\mathcal P c_{j\sigma}\mathcal P^{-1}=(-1)^j c^\dagger_{j\sigma}.
\label{eq:SUP_PH}
\end{equation}
It is unitary and sends $n_{j\sigma}$ to $1-n_{j\sigma}$, $n_j$ to $2-n_j$, and $\delta n_j$ to $-\delta n_j$. On a nearest-neighbor bond,
\begin{equation}
\mathcal P(c^\dagger_{j+1,\sigma}c_{j,\sigma})\mathcal P^{-1}
=(-1)^{2j+1}c_{j+1,\sigma}c^\dagger_{j\sigma}
=c^\dagger_{j\sigma}c_{j+1,\sigma}.
\end{equation}
The hopping is invariant for OBC, while the flux changes sign on an even ring. The interaction and chemical-potential terms obey
\begin{equation}
\mathcal P\left(Un_{j\uparrow}n_{j\downarrow}-\mu n_j\right)\mathcal P^{-1}
=Un_{j\uparrow}n_{j\downarrow}+(\mu-U)n_j+U-2\mu.
\end{equation}
They are invariant at $\mu=U/2$. Since $n_j$ transforms into $2-n_j$, the on-site energy term transforms as
\begin{equation}
\begin{aligned}
\mathcal P\sum_j\varepsilon_j(\phi)n_j\mathcal P^{-1}
=-\sum_j\varepsilon_j(\phi)n_j+2\sum_j\varepsilon_j(\phi)=\sum_j\varepsilon_j(\phi+\pi)n_j+2\sum_j\varepsilon_j(\phi).
\end{aligned}
\end{equation}
Hence
\begin{equation}
\mathcal P H(\theta,\phi)\mathcal P^{-1}
=H(-\theta,\phi+\pi)+2\sum_j\varepsilon_j(\phi).
\label{eq:SUP_PH_covariance}
\end{equation}
The constant term vanishes on a commensurate ring, where the potential sums to zero. 

\paragraph{Translation and time reversal.}
We define the action of translation by $T_a c_{j\sigma}T_a^{-1}=c_{j+a,\sigma}$, with indices understood mod $N$. In the uniform-flux gauge in Eq.~\eqref{eq:SUP_uniform_flux},
\begin{equation}
T_aH(\theta,\phi)T_a^{-1}
=H(\theta,\phi-aQ).
\label{eq:SUP_translation_covariance}
\end{equation}
For an even commensurate ring, coprimality implies that $p$ is odd, and
\begin{equation}
\varepsilon_{j+N/2}(\phi)=-\varepsilon_j(\phi).
\end{equation}
Consequently the combined operation $\widetilde{\mathcal P}=T_{N/2}\mathcal P$ leaves $\phi$ fixed and reverses $\theta$:
\begin{equation}
\widetilde{\mathcal P}H(\theta,\phi)\widetilde{\mathcal P}^{-1}
=H(-\theta,\phi).
\label{eq:SUP_PH_fixed_phi}
\end{equation}
It is a symmetry at $\theta=0,\pi$. For arbitrary flux, we also use spinful time reversal,
\begin{equation}
\mathcal T c_{j\uparrow}\mathcal T^{-1}=c_{j\downarrow},\qquad
\mathcal T c_{j\downarrow}\mathcal T^{-1}=-c_{j\uparrow},\qquad
\mathcal T i\mathcal T^{-1}=-i.
\end{equation}
Since the onsite terms are real and spin independent, $\mathcal T H(\theta,\phi)\mathcal T^{-1}=H(-\theta,\phi)$. 

\paragraph{Modified particle-hole symmetry.}

We can then combine  $\mathcal T$, $T_{N/2}$ and $\mathcal P$ to define the modified particle-hole symmetry
\begin{equation}
\mathcal A=\mathcal T T_{N/2}\mathcal P,\qquad
\mathcal A H(\theta,\phi)\mathcal A^{-1}=H(\theta,\phi)
\label{eq:SUP_A}
\end{equation}
which is an antiunitary symmetry of every fixed-$(\theta,\phi)$ Hamiltonian on the even ring. Note that the same is not true for OBC, for which reflection symmetry exists only at special phases $\phi$, as we will see in Sec.~\ref{subsec:SUP_EDGES_BOUNDARY_CHARGES}.

\paragraph{Chemical potential and half filling.}
We define the bulk half-filling chemical potential as the midpoint
between the electron-removal and electron-addition energies: at this midpoint, creating an electron or a hole costs the same energy.
Using the energies of $H$ in Eq.~\eqref{eq:SUP_H}, which include $-\mu N_e$, we define
\begin{equation}
\epsilon_{\rm e}=E(N+1)-E(N),\qquad
\epsilon_{\rm h}=E(N-1)-E(N),
\label{eq:SUP_charge_costs}
\end{equation}
Their sum gives the charge gap,
\begin{equation}
\Delta_c=\epsilon_{\rm e}+\epsilon_{\rm h}
=E(N+1)+E(N-1)-2E(N).
\label{eq:SUP_charge_gap}
\end{equation}
A more general definition of the charge gap is $\Delta_c^{(2)}=[E(N+2)+E(N-2)-2E(N)]/2$, where two electrons with opposite spins are added or removed to avoid contributions from a possible spin gap. Since the spin sector is expected to be gapless in our case, we use the single-electron definition, as both definitions are then expected to coincide in the thermodynamic limit.

For arbitrary $\mu$, the transformation $\mathcal A$ gives
\begin{align}
\mathcal A N_e\mathcal A^{-1}&=2N-N_e,\\
\mathcal A H\mathcal A^{-1}
&=H+(2\mu-U)(N_e-N).
\label{eq:SUP_A_mu}
\end{align}
Since $\mathcal A$ exchanges the sectors with $N+1$ and $N-1$
electrons, this relation implies
\begin{equation}
\epsilon_{\rm e}-\epsilon_{\rm h}
=E(N+1)-E(N-1)=U-2\mu.
\end{equation}
Equal electron- and hole-creation costs fix the midpoint to
$\mu=U/2$, which we use as the energy reference throughout the paper.
At this value, $\mathcal A$ is a symmetry of the full Hamiltonian and $E(N+q)=E(N-q)$, so
\begin{equation}
\epsilon_{\rm e}=\epsilon_{\rm h}=\frac{\Delta_c}{2}.
\label{eq:SUP_mu_midpoint}
\end{equation}
For a charge-gapped periodic chain, half-filling persists throughout
$U/2-\Delta_c/2<\mu<U/2+\Delta_c/2$, centered on this value.

\subsection{Many-body polarization and its quantization}
For a normalized ground state $|\Psi\rangle$, we use the Resta periodized position operator~\cite{Resta,PhysRevLett.82.370} with background subtraction,
\begin{equation}
Z=e^{2\pi iX_\delta/N},\qquad X_\delta=\sum_{j=1}^N j\,\delta n_j,
\qquad \mathcal Z=\langle\Psi|Z|\Psi\rangle,\qquad
P=\frac{\arg \mathcal Z}{2\pi}\pmod1.
\label{eq:SUP_resta}
\end{equation}
The operator is unitary, but $|\mathcal Z|$ is not 1 in general. Its phase is undefined at $\mathcal Z=0$. With one electron on every site, $\delta n_j=0$ and $\mathcal Z=1$, so the atomic MI has $P=0$. The subtraction also makes origin independence transparent. Shifting every coordinate by $a$ multiplies $Z$ by $\exp[2\pi ia(N_e-N)/N]$, which is unity at half filling. For a translation on a ring (where the site positions are defined $\rm mod ~N$), we get:
\begin{equation}
T_aX_\delta T_a^{-1}=X_\delta-a\sum_j\delta n_j+N\sum_{j=1}^{a}\delta n_j.
\end{equation}
The last term exponentiates to unity because every $\delta n_j$ has integer eigenvalues. Therefore
\begin{equation}
T_aZT_a^{-1}
=Z\exp\left[-\frac{2\pi ia}{N}(N_e-N)\right]
=Z\qquad(N_e=N).
\label{eq:SUP_Z_translation}
\end{equation}
Particle--hole conjugation reverses $X_\delta$. Time reversal leaves $X_\delta$ unchanged and conjugates $i$. Hence
\begin{equation}
\mathcal P Z\mathcal P^{-1}=Z^\dagger,
\qquad \mathcal T Z\mathcal T^{-1}=Z^\dagger,
\qquad \mathcal A Z\mathcal A^{-1}=Z.
\label{eq:SUP_Z_symmetries}
\end{equation}
If the finite-system ground state is nondegenerate, $\mathcal A|\Psi\rangle=e^{i\chi}|\Psi\rangle$. The antiunitary expectation-value identity gives
\begin{equation}
  \mathcal Z=\langle\mathcal A\Psi|\mathcal A Z\mathcal A^{-1}|\mathcal A\Psi\rangle
=\langle\Psi|Z|\Psi\rangle^*,
\end{equation}
and thus
\begin{equation}
\mathcal Z=\mathcal Z^*,\qquad P=0\ \text{or}\ 1/2\pmod1\quad(\mathcal Z\ne0).
\label{eq:SUP_P_quantized}
\end{equation}
The phase of $\mathcal Z$, i.e. $P$, is quantized.

\section{Additional ED and DMRG results}
\label{sec:SUP_ED_DMRG}

In this section, we provide details of the exact diagonalization and DMRG calculations.

\subsection{Many-body quantities}
\label{sec:SUP_many_body_observables}

Here we define the many-body quantities used in the numerical calculations. Unless stated otherwise, expectation values are taken in the half-filled ground state with $N_\uparrow=N_\downarrow=N/2$.

\paragraph{Charge gap.}
We compute the charge gap by adding and removing one spin-up electron, keeping $N_\downarrow=N/2$ fixed. Let $E(N_\uparrow,N_\downarrow)$ denote the lowest energy in the specified spin-resolved particle-number sector. The three energies are
\begin{equation}
\begin{aligned}
E(N)&=E(N/2,N/2),\\
E(N+1)&=E(N/2+1,N/2),\\
E(N-1)&=E(N/2-1,N/2).
\end{aligned}
\label{eq:SUP_charge_sectors}
\end{equation}
Thus the particle and hole calculations have $S^z=+1/2$ and $-1/2$, respectively, while the half-filled calculation has $S^z=0$. Spin $SU(2)$ symmetry makes the corresponding spin-down choice equivalent.

The charge gap in Eq.~\eqref{eq:SUP_charge_gap} is then
\begin{equation}
\begin{aligned}
\Delta_c=E(N/2+1,N/2)+E(N/2-1,N/2)-2E(N/2,N/2)
=\epsilon_{\rm e}+\epsilon_{\rm h}.
\end{aligned}
\label{eq:SUP_charge_gap_spin_resolved}
\end{equation}
where the electron- and hole-creation energies $\epsilon_{\rm e}$ and $\epsilon_{\rm h}$ are given in Eq.~\eqref{eq:SUP_charge_costs}.

\paragraph{Charge and spin correlations.}
We use $\langle\cdot\rangle=\langle\Psi|\cdot|\Psi\rangle$, with $\ket{\Psi}$ the half-filled ground-state, and define the connected charge and spin correlations and spin structure factor by
\begin{align}
C_c(i,j)&=\langle\delta n_i\delta n_j\rangle-\langle\delta n_i\rangle\langle\delta n_j\rangle,\\
C_s(i,j)&=\langle S_i^zS_j^z\rangle-\langle S_i^z\rangle\langle S_j^z\rangle,
\qquad S_j^z=\tfrac12(n_{j\uparrow}-n_{j\downarrow}).
\label{eq:SUP_correlations}
\end{align}

From the connected spin correlations, we also define the spin structure factor as

\begin{equation}
   S_s(k)=\frac1N\sum_{i,j=1}^N e^{ik(i-j)}C_s(i,j).
\label{eq:SUP_spin_structure_factor}
\end{equation}

The subtraction uses the local expectation values, since the quasiperiodic potential produces a nonuniform density even at half filling. For OBC, we will show results below for $C_{c,s}(r)$, the charge/spin correlation function averaged over all sites at a given distance $r$, given by

\begin{equation}
    C_{c,s}(r)=\frac{1}{N-r}\sum_{i=1}^{N-r}C_{c,s}(i,i+r).
    \label{eq:SUP_Cr}
\end{equation}

The charge-correlation second moment used in the main text is
\begin{equation}
\xi_c^2=-\frac1{2N}\sum_{i,j}(i-j)^2C_c(i,j).
\label{eq:SUP_xi}
\end{equation}
At fixed total charge, $\sum_jC_c(i,j)=0$. Expanding $(i-j)^2$ gives, for the unwrapped positions of a chain with OBC,
\begin{equation}
\xi_c^2=\frac1N\sum_{i,j}ij\,C_c(i,j)
=\frac1N\left(\langle X_\delta^2\rangle-\langle X_\delta\rangle^2\right).
\end{equation}
Thus $\xi_c^2$ measures the charge-position fluctuation per site. It can be related to the many-body localization length through the cumulant expansion
\begin{equation}
\ln|\mathcal Z|^2=-\left(\frac{2\pi}{N}\right)^2\operatorname{Var}X_\delta+\cdots.
\end{equation}

\paragraph{Natural occupations.}
The spin-summed natural occupations $\lambda_\alpha$ are the eigenvalues of the single-particle correlation matrix,
\begin{equation}
C_{ij}=\sum_\sigma\langle c^\dagger_{i\sigma}c_{j\sigma}\rangle,
\qquad
\sum_j C_{ij}u_{\alpha j}=\lambda_\alpha u_{\alpha i}.
\label{eq:SUP_s6_natural_orbitals}
\end{equation}
The eigenvectors $u_\alpha$ define the natural orbitals. We sort the eigenvalues from largest to smallest. They satisfy $0\leq\lambda_\alpha\leq2$ and $\sum_\alpha\lambda_\alpha=N$ at half filling. In general, the natural occupations differ from the site occupations $\langle n_j\rangle$. They coincide when $C$ is diagonal in the site basis.

For a spin singlet, the spin-resolved matrices $C^\sigma_{ij}=\langle c^\dagger_{i\sigma}c_{j\sigma}\rangle$ satisfy $C^\uparrow=C^\downarrow=C/2$. Their eigenvalues obey $\lambda_\alpha=2\lambda_{\alpha\uparrow}=2\lambda_{\alpha\downarrow}$ with the same ordering. We use the spin-summed occupations throughout.

\subsection{DMRG convergence}
\label{sec:SUP_dmrg_convergence}

The DMRG calculations are performed using ITensors.jl~\cite{itensorpaper,itensorsjl,itensormpsjl}. We perform calculations at fixed total number of particles and total spin $S_z$. The DMRG convergence is controlled with two cutoffs, $\epsilon_{\rm DMRG}$ and $\epsilon_{\rm obs}$. The first is the truncation cutoff used when compressing the matrix-product state during the DMRG sweeps. It controls the discarded weight, given by the sum of the discarded squared Schmidt coefficients relative to their total weight. After the initial sweeps, the bond dimension is allowed to vary freely according to this cutoff. 

The second cutoff $\epsilon_{\rm obs}$ controls convergence between successive sweeps. We monitor the energy before subtracting the constant $\mu N_e$, the von Neumann entanglement entropy $S_b$ across every bond, and the local spin-resolved densities $\langle n_{j\sigma}\rangle$. For a vector of diagnostics $X$, such as $\{S_b\}$, the change is measured by
\begin{equation}
d_X^{(m)}=
\begin{cases}
\displaystyle\frac{\overline{|X^{(m)}-X^{(m-1)}|}}{\overline{|X^{(m-1)}|}},
&\overline{|X^{(m-1)}|}>10^{-10},\\[6pt]
\overline{|X^{(m)}-X^{(m-1)}|},&\text{otherwise},
\end{cases}
\label{eq:SUP_dmrg_sweep_change}
\end{equation}
where $m$ labels the sweep iteration and the bar denotes an average over sites or bonds.   We only stop sweeping when all these changes are smaller than $\epsilon_{\rm obs}$, up to a maximum of 500 sweeps.

For each choice of parameters and tolerances, we perform at least four independent calculations with random initial states in the required particle-number and spin sector. We retain the lowest-energy state to reduce the risk of converging to a local minimum. For most calculations, we then compare at least two different cutoff choices $(\epsilon_{\rm DMRG},\epsilon_{\rm obs})$ and accept a result as converged only when the relevant quantities agree within a given tolerance. Representative choices are $(\epsilon_{\rm DMRG},\epsilon_{\rm obs})=(10^{-9},10^{-6})$ for OBC and $(10^{-7},10^{-4})$ for PBC, with the settings for the different calculations specified below. 

\begin{figure}[h]
\centering
\includegraphics[width=0.96\linewidth]{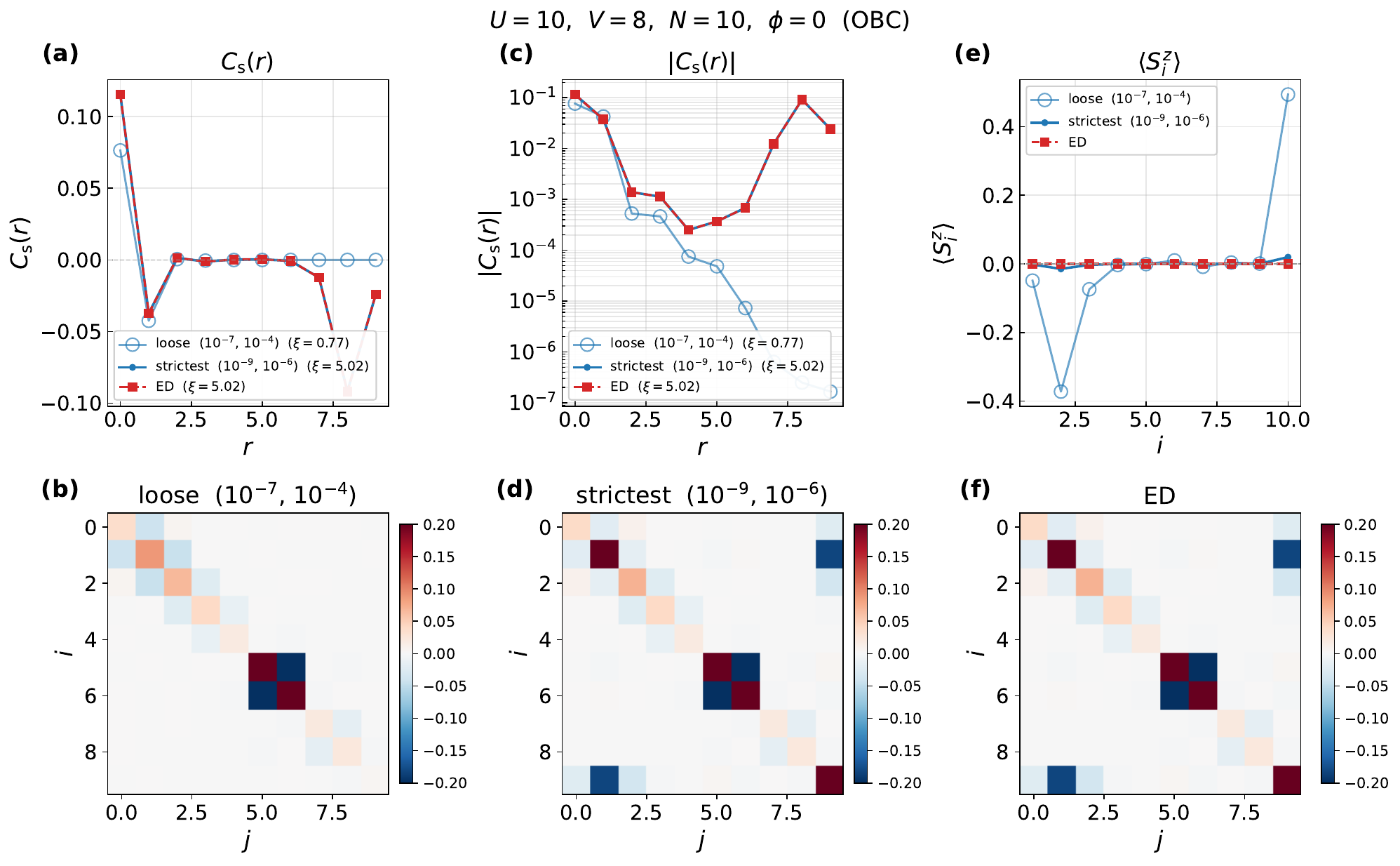}
\caption{DMRG convergence at $U=10t$, $V=8t$, $N=10$, $\phi=0$ and OBC. The upper row shows (a) $C_s(r)$, (c) $|C_s(r)|$ and (e) the local magnetization. The lower row shows the connected spin-correlation matrix for (b) the looser DMRG calculation, (d) the stricter calculation and (f) ED. The looser calculation uses $(\epsilon_{\rm DMRG},\epsilon_{\rm obs})=(10^{-7},10^{-4})$ and the stricter calculation uses $(10^{-9},10^{-6})$. The stricter calculation agrees with ED.}
\label{fig:SUP_s6_convergence}
\end{figure}

\paragraph{Convergence issues at large $U$ and $V$. } At large $U,V$, the typical energy for the charge and spin excitations can be very different. In particular, the spin energy scales can be very small due to exchange contributions between atomic-limit singly-occupied sites/spins that can be far apart.
Figure~\ref{fig:SUP_s6_convergence} shows an example at $U=10t$, $V=8t$ and $N=10$. The looser cutoff calculation produces a finite local magnetization and misses the long-distance spin correlation, arising from the formation of a weak spin singlet. The stricter calculation recovers the ED results. For larger systems, however, weaker singlets can form between spins that are further apart, and the spin energy scales become too small for an accurate DMRG convergence. These convergence issues are why we do not obtain DMRG results at large $U$ and $V$ - instead, we use real-space perturbation theory as described in Sec.$\,$\ref{sec:SUP_LARGE_UV_THEORY} to understand that regime.

The $N=34$ polarization results used for the MI boundary in Fig.~1(c) of the main text and Fig.~\ref{fig:SUP_pol_transition} and the smaller-$U$ polarization map in Fig.~1  compare $(\epsilon_{\rm DMRG},\epsilon_{\rm obs})=(2.5\times10^{-7},2.5\times10^{-4})$ and $(5\times10^{-7},5\times10^{-4})$.  For the $N=18$ phase-twist charge-gap data in Fig.~1(e) of the main text and the corresponding polarization average, we compare $(\epsilon_{\rm DMRG},\epsilon_{\rm obs})=(10^{-7},10^{-4})$ and $(5\times10^{-8},5\times10^{-5})$, retaining only the samples where the two calculations agree well.  For the charge-gap curves in Fig.~1(e), we also compare $(\epsilon_{\rm DMRG},\epsilon_{\rm obs})=(10^{-7},10^{-4})$ and $(5\times10^{-8},5\times10^{-5})$. At $U=4t$, the additional zero-twist calculations for $N=18$ and the $N=34$, $\phi=0$ calculations agree well between cutoffs. For $N=44$ at $U=V=4t$, the gap also agrees well between $(\epsilon_{\rm DMRG},\epsilon_{\rm obs})=(10^{-7},10^{-3})$ and $(10^{-7},10^{-4})$. For the spin structure factor in Fig.~\ref{fig:SUP_spin_transition}, the cutoffs $(\epsilon_{\rm DMRG},\epsilon_{\rm obs})=(10^{-8},10^{-5})$ and $(10^{-9},10^{-6})$ are compared. The spin structure factors agree well for both $N=50$ and $N=80$.

\FloatBarrier

\subsection{Additional phase transition diagnostics}
\label{sec:SUP_additional_transitions}

\begin{figure}[tbp]
\centering
\includegraphics[width=\linewidth]{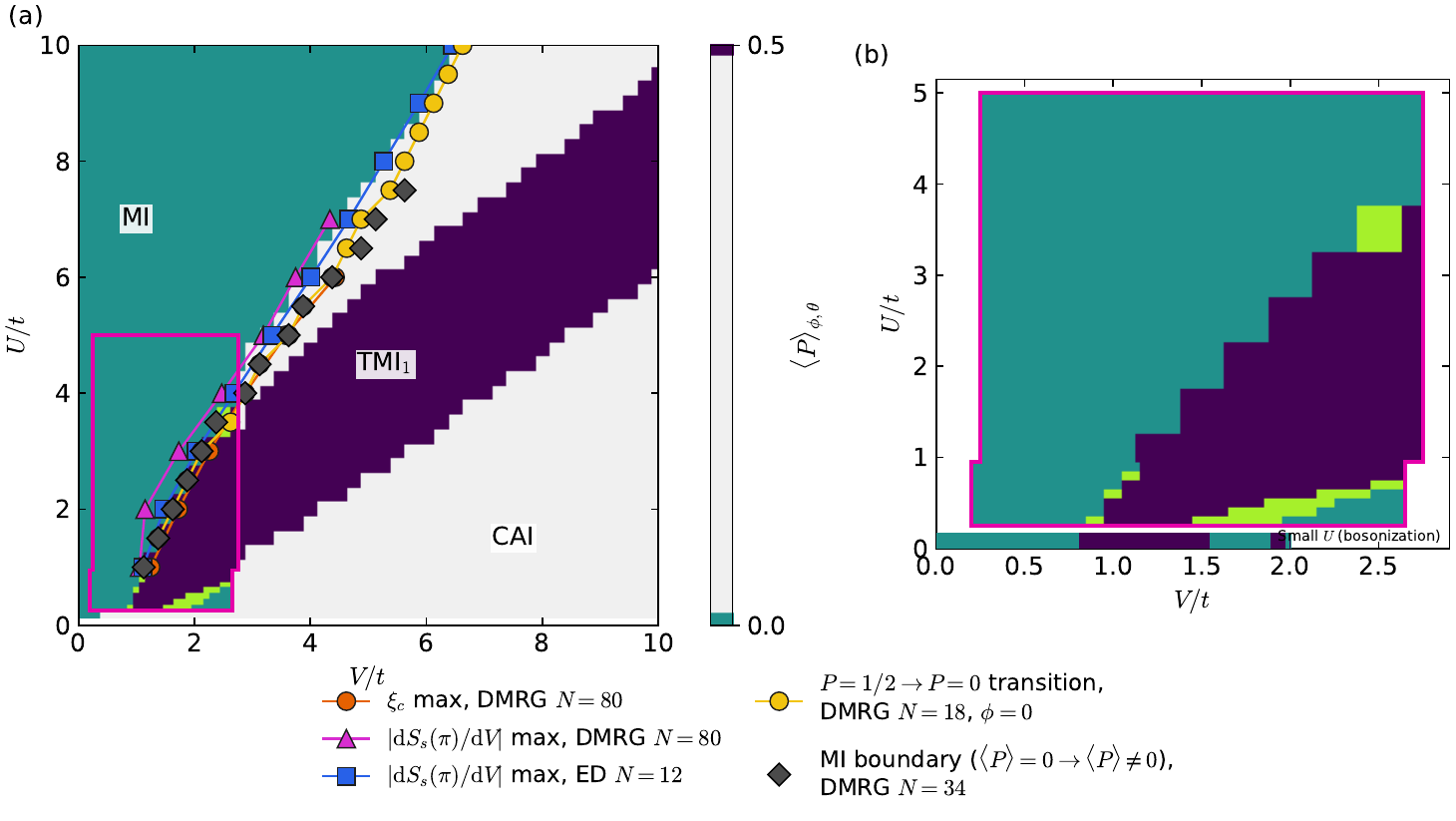}
\caption{Additional numerical estimates of the phase boundaries. (a) ED polarization for $N=8$ and $\tau_c=13/8$, averaged over the same $15\times15$ phase--twist grid as in the main text. The curves and symbols give the estimates indicated in the legend. The magenta outline marks the $N=34$ DMRG region also shown in Fig.~1(c) of the main text. The $\xi_c$ data are the same as the one shown in Fig.1 of the main text; here the $N=34$ MI boundary also includes the points above $U/t=6$. The $N=18$ phase boundary was extracted through the transition between $P=1/2$ and $P=0$ obtained using DMRG for $N=18$ at $\phi=0$ (PBC). The estimates based on $|\mathrm dS_s(\pi)/\mathrm dV|$ use the spin structure factor $S_s(k)$ at $k=\pi$ and will be explained in more detail below. (b) Enlargement of the $N=34$, $\tau_c=55/34$ DMRG polarization map inside the magenta outline, including the finer grid below $U=t$ and the coarse grid from $U=t$ to $5t$. Teal and purple denote a common $P=0$ and $P=1/2$ result for the four $(\phi,\theta)=\{(0,0),(\pi/N,0),(0,\pi),(\pi/N,\pi)\}$ phases sampled, respectively. Light green denotes disagreement between samples. The two unsampled cells at $U/t=0.9$ and $V/t=0.2,0.4$ are shown in the MI color, as in Fig.~1(c). The thick line along the bottom shows the small-$U$ polarization obtained from bosonization. }
\label{fig:SUP_s6_boundaries}
\end{figure}

Figure~\ref{fig:SUP_s6_boundaries}(a) summarizes the numerical estimates for the boundary of the MI phase obtained in the $0\leq U/t,V/t\leq10$ window. In addition to the charge-correlation length maxima and the $N=34$ polarization estimate shown in the main text, we include the maxima of $|\mathrm dS_s(\pi)/\mathrm dV|$ (which we will comment on in more detail below) from DMRG at $N=80$ and ED at $N=12$ (both with OBC), and the MI boundary estimate from $N=18$ DMRG using polarization calculations at $\phi=0$. All the estimates agree well at intermediate coupling, despite the different sizes, methods and many-body quantities involved. 

We also enlarge the small-$U$ DMRG results shown in Fig.1 of the main text in Fig.~\ref{fig:SUP_s6_boundaries}(b). The first MI and TMI$_1$ regions can be followed toward the first two intervals obtained from small-$U$ bosonization. An additional transition from the  TMI$_1$ into the MI$'_2$ phase can also be seen in the DMRG results. Further changes of polarization near $V=2t$ cannot be resolved with the available system sizes. Additionally, we found strong DMRG convergence issues at larger $V$, which limited the window we could reliably access to the region shown. 
We note that there is a transition region between the TMI$_1$ and the MI$'_2$  phases (gray region where the polarization is twist/phase dependent) that grows as $U$ decreases. This region would be compatible with a gapless phase. However, as $U$ decreases, the correlation length becomes larger and the increase of this region may simply be a finite-size artifact. These results do not rule out a sharp transition between TMI$_1$ and the MI$'_2$ phase at finite $U$.

\FloatBarrier

\paragraph{Phase sampling for the charge gaps.}
For the $N=18$ minima in Fig.~1(e) of the main text, we sample $\phi_i=2\pi i/(10N)$ with $i=0,\ldots,9$. At $U=4t$ we use $\theta_j=2\pi j/10$ with $j=0,\ldots,9$. At each $(\phi_i,\theta_j)$ we retain the full gap if it agrees between cutoffs within $0.01t$. Otherwise we use the electron or hole estimates from particle--hole symmetry that satisfy the same tolerance, averaging them if both are available. We then take the minimum over the retained samples. 

\begin{figure}[tbp]
\centering
\includegraphics[width=.47\linewidth]{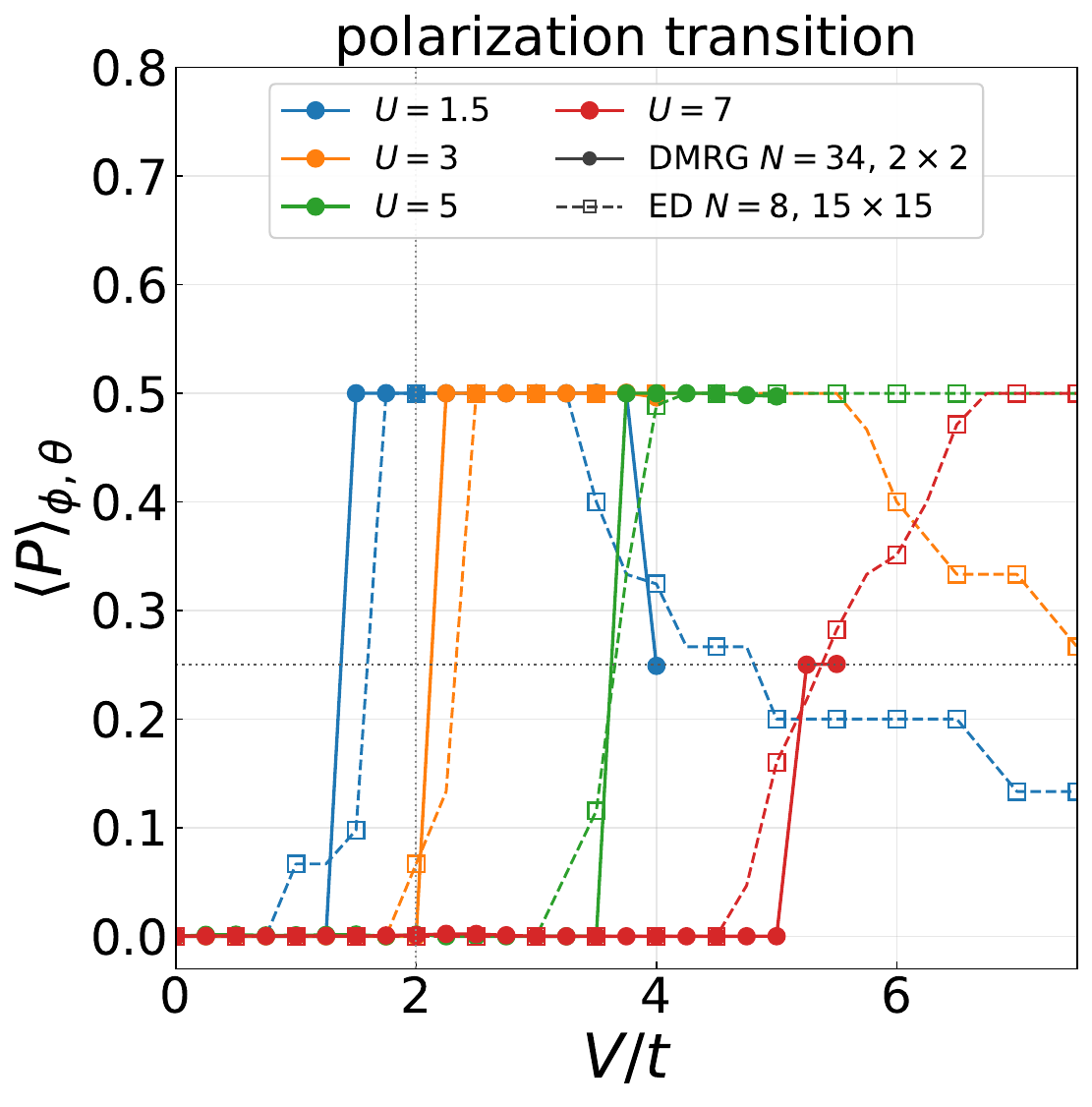}
\caption{Polarization averaged over $(\phi,\theta)$ for $N=34$ DMRG (filled circles, $2\times2$ grid) and $N=8$ ED (open squares, $15\times15$ grid). The phase grids are the same as in Fig.~1(c) of the main text.}
\label{fig:SUP_pol_transition}
\end{figure}

\paragraph{Polarization across the transition.}
Figure~\ref{fig:SUP_pol_transition} shows that the change from $P=0$ to $P=1/2$ sharpens between $N=8$ and $N=34$ for the smaller interactions shown. At $U=7t$, the average polarization takes intermediate values once we leave the $P=0$ MI phase, consistent with entering the CAI.

\begin{figure}[h]
\centering
\begin{minipage}[t]{.54\linewidth}
\raggedright\noindent{\large (a)}\par\nointerlineskip
\includegraphics[width=\linewidth]{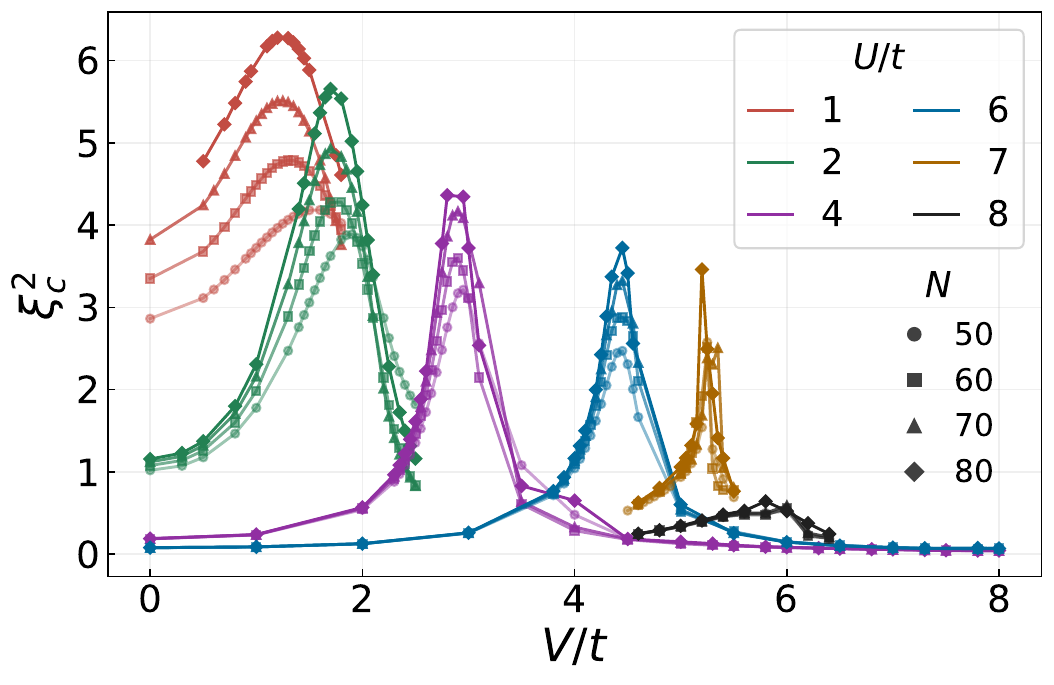}
\end{minipage}\hfill
\begin{minipage}[t]{.43\linewidth}
\raggedright\noindent{\large (b)}\par\nointerlineskip
\includegraphics[width=\linewidth]{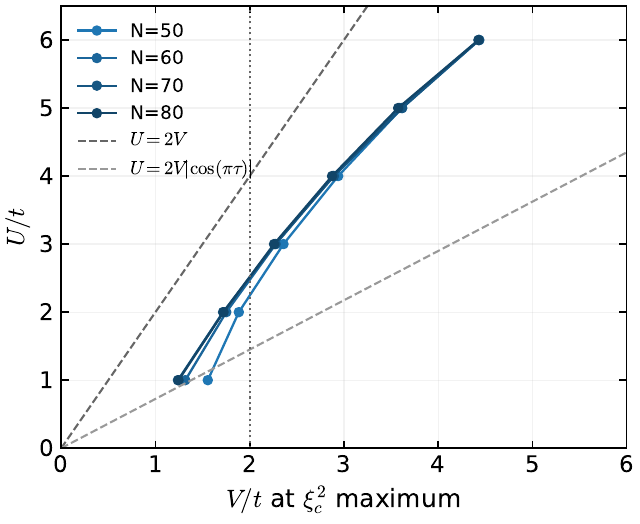}
\end{minipage}
\caption{(a) $\xi_c^2$ versus $V/t$ for $U/t=1,2,4,6,7,8$ from OBC DMRG for $N=50,60,70,80$. For $U/t=7$, we show the scan up to $V/t=5.5$. (b) Interpolated positions of the charge-correlation second-moment maxima for the same system sizes. Darker shades denote larger $N$. The dashed lines show $U=2V$ and the atomic TMI$_1$ resonance $U=2V|\cos(\pi\tau)|$. The dotted line marks $V=2t$.}
\label{fig:SUP_s6_xi}
\end{figure}

\paragraph{Charge-correlation length.}
The charge-correlation second moment defined in Eq.~\eqref{eq:SUP_xi} is shown in Fig.~1(d) of the main text. Figure~\ref{fig:SUP_s6_xi}(a) shows additional scans, and Fig.~\ref{fig:SUP_s6_xi}(b) compares the peak positions for the different system sizes, showing good convergence. For $U/t=1,\ldots,6$, the peaks grow with system size, consistent with a direct MI--TMI$_1$ transition. At $U/t=8,10$, on the other hand, the results are compatible with a crossover, in agreement with the intermediate CAI regime in that range. 

\FloatBarrier

\begin{figure}[tbp]
\centering
\includegraphics[width=.47\linewidth]{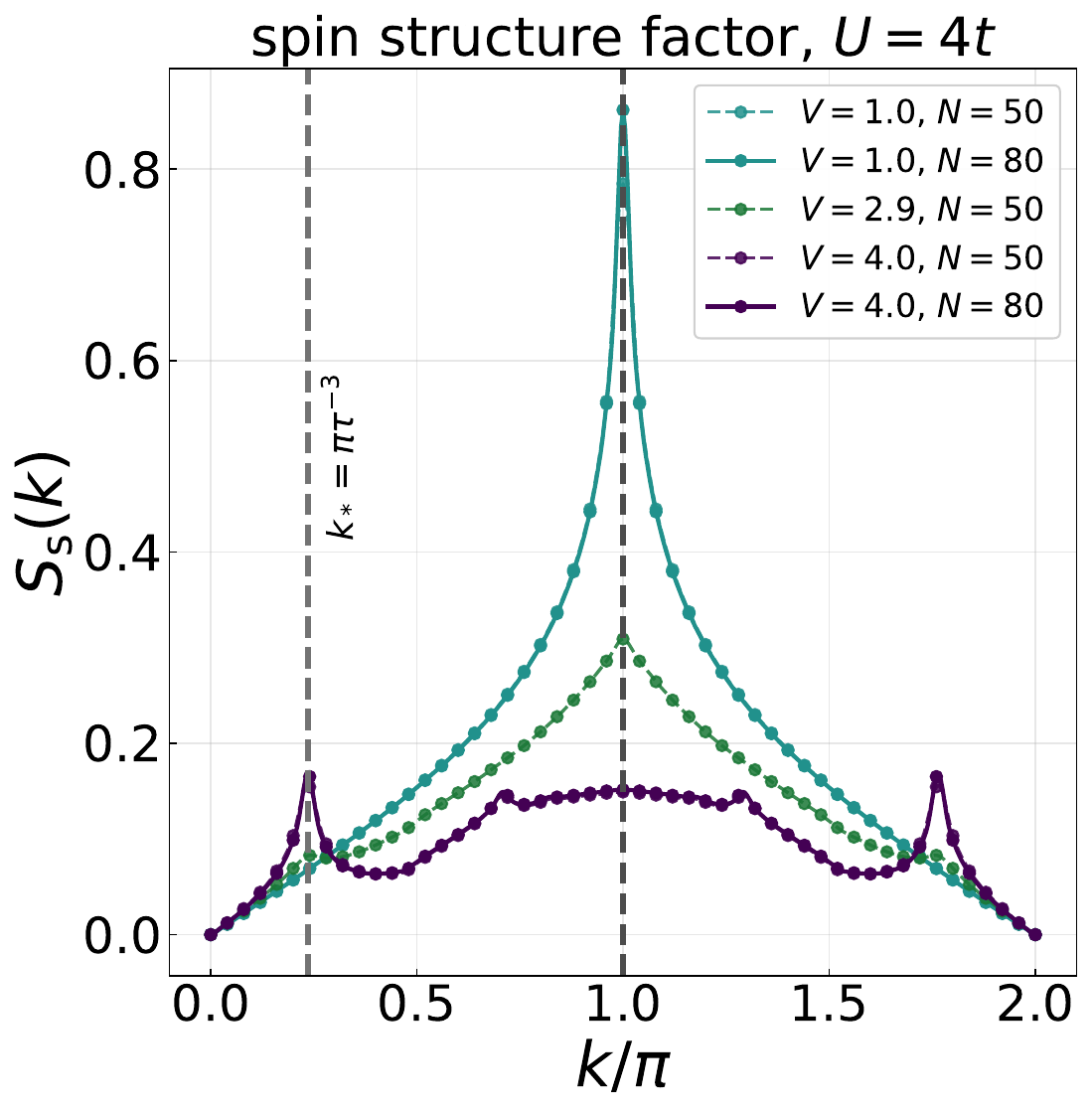}
\caption{Spin structure factor at $U=4t$ in the MI ($V=t$), near the transition ($V=2.9t$), and in TMI$_1$ ($V=4t$). Dashed and solid curves denote $N=50$ and $80$, respectively. Vertical guides mark $k=\pi$ and $k=\pi\tau^{-3}$.}
\label{fig:SUP_spin_transition}
\end{figure}

\begin{figure}[tbp]
\centering
\includegraphics[width=\linewidth]{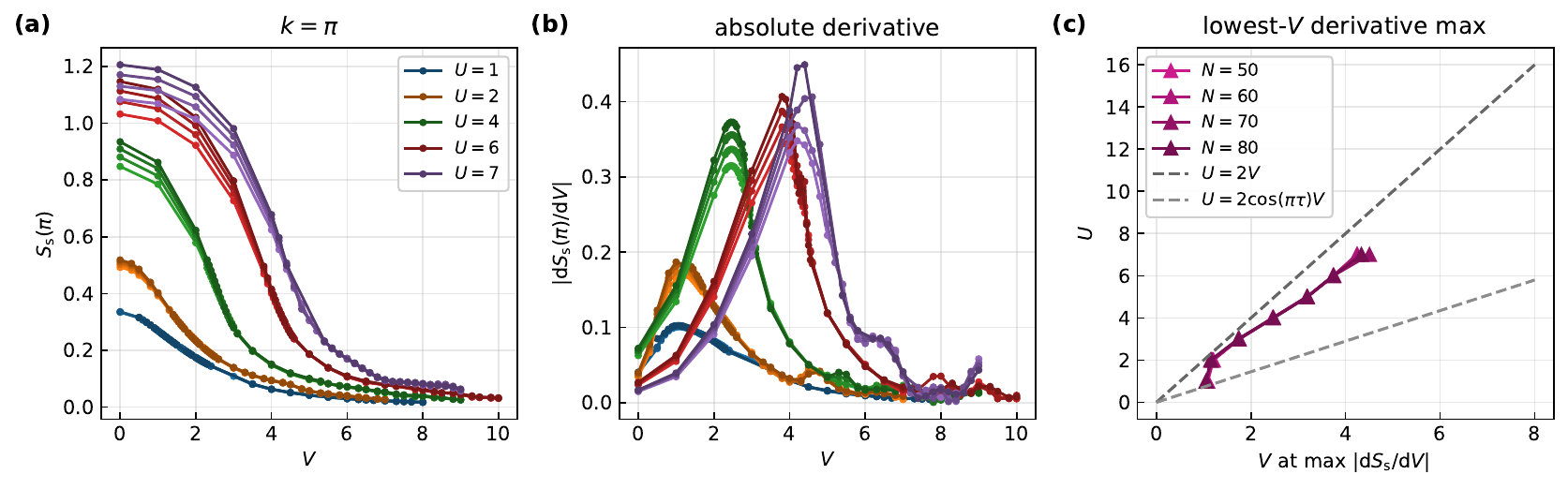}
\caption{DMRG spin-structure factor results. (a) $S_s(\pi)$, (b) $|\mathrm dS_s(\pi)/\mathrm dV|$, (c) interpolated positions of the first maximum of the absolute derivative as $V$ increases. Color denotes $U$ and darker shades denote larger $N$. Panel (c) compares $N=50,60,70,80$. The reference lines are the same as in Fig.~\ref{fig:SUP_s6_xi}.}
\label{fig:SUP_s6_spin_dmrg}
\end{figure}

\paragraph{Spin structure factor.}
We use the spin structure factor defined in Eq.~\eqref{eq:SUP_spin_structure_factor} to follow the dominant wave vectors of the spin correlations across the MI--TMI$_1$ transition. Figure~\ref{fig:SUP_spin_transition} shows that the peak at $k=\pi$ decreases while weight develops near $k_*=\pi\tau^{-3}$ and $2\pi-k_*$. Figure~\ref{fig:SUP_s6_spin_dmrg} shows $S_s(\pi)$ as a function of $V$, together with its derivative and the corresponding peak positions.

\begin{figure}[tbp]
\centering
\includegraphics[width=\linewidth]{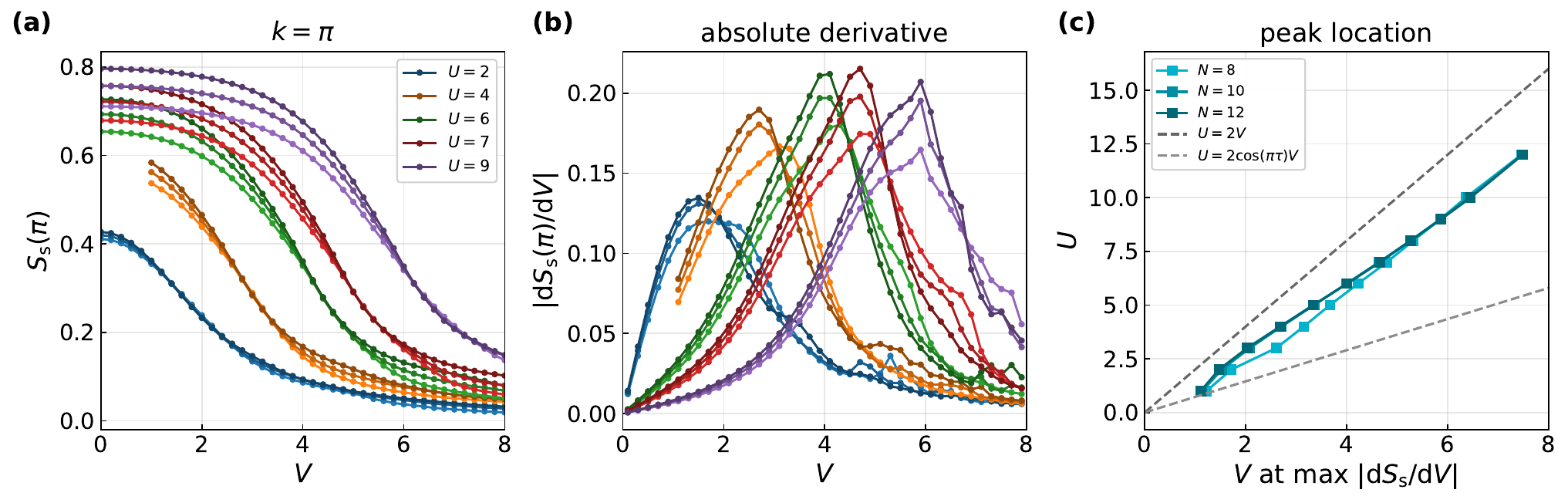}
\caption{ED spin-structure factor results for $N=8,10,12$. (a) $S_s(\pi)$, (b) $|\mathrm dS_s(\pi)/\mathrm dV|$ and (c) interpolated derivative-peak positions. Color denotes $U$ and darker shades denote larger $N$. The $N=12$ estimates are included in Fig.~\ref{fig:SUP_s6_boundaries}(a).}
\label{fig:SUP_s6_spin_ed}
\end{figure}

The ED results in Fig.~\ref{fig:SUP_s6_spin_ed} give an independent estimate of the transition from much smaller systems. Agreement between the spin-derivative estimates and the charge-correlation maxima supports the single transition out of the MI phase shown in Fig.~\ref{fig:SUP_s6_boundaries}. We leave the detailed study of the decay of charge and spin correlations to a separate work.

\clearpage

\subsection{Charge densities and natural orbitals}
\label{sec:SUP_densities_orbitals}

The expectation value of the local density operator gives an additional characterization of the charge configurations in different regions of the phase diagram. In the atomic limit, sites with $\varepsilon_j<-U/2$ are doubly occupied, sites with $\varepsilon_j>U/2$ are empty, and the remaining sites are singly occupied. Hopping smooths these occupation steps and mixes nearby charge configurations. This smoothening occurs near the charge resonances at the boundaries of the occupation thresholds, which will be discussed in detail in Sec.~\ref{SC:sec:detailed-calculations}. 

In this section, we will explore the charge densities along some cuts in the phase diagram, as well as  the spin-summed natural occupations defined in Eq.~\eqref{eq:SUP_s6_natural_orbitals}, along the same cuts.

\begin{figure}[tbp]
\centering
\includegraphics[width=\linewidth]{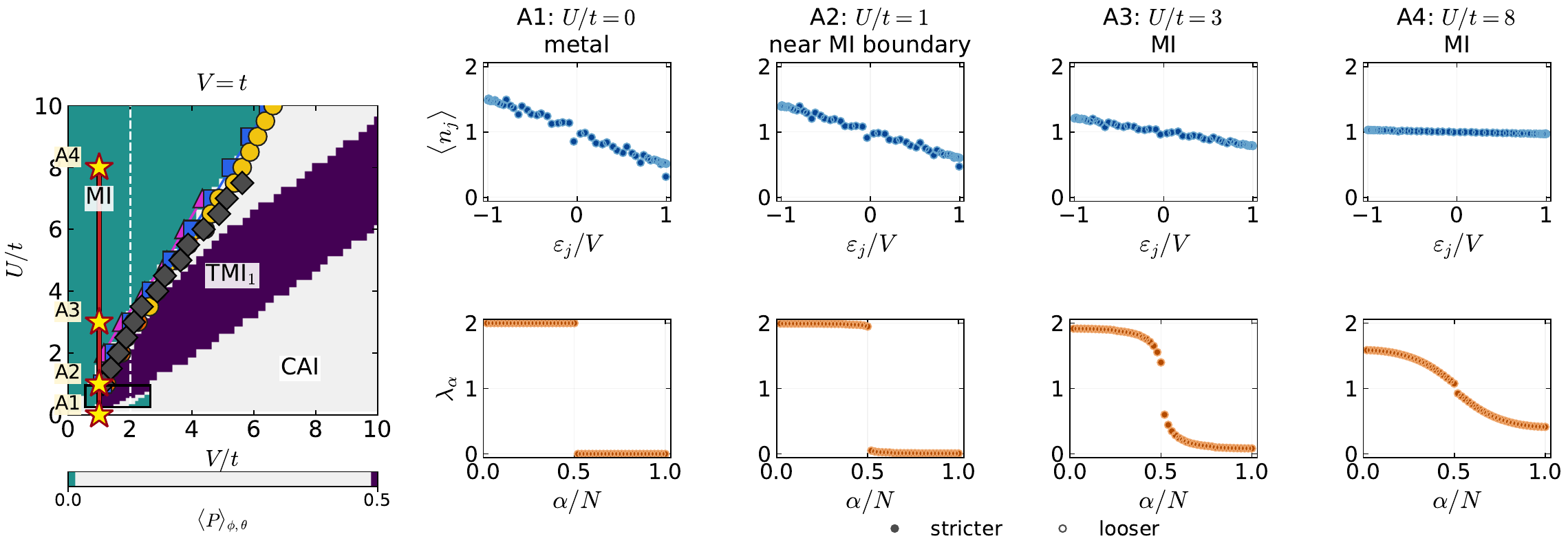}
\caption{Evolution of site densities (top) and natural occupations (bottom) along the $V=t$ path indicated in the leftmost panel, for $N=50$, $\tau_c=81/50$, $\phi=0.1$ and OBC.   Filled and open markers use $(\epsilon_{\rm DMRG},\epsilon_{\rm obs})=(10^{-9},10^{-6})$ and $(10^{-8},10^{-5})$, showing perfect agreement. }
\label{fig:SUP_s6_cut_V1}
\end{figure}

\begin{figure}[tbp]
\centering
\includegraphics[width=\linewidth]{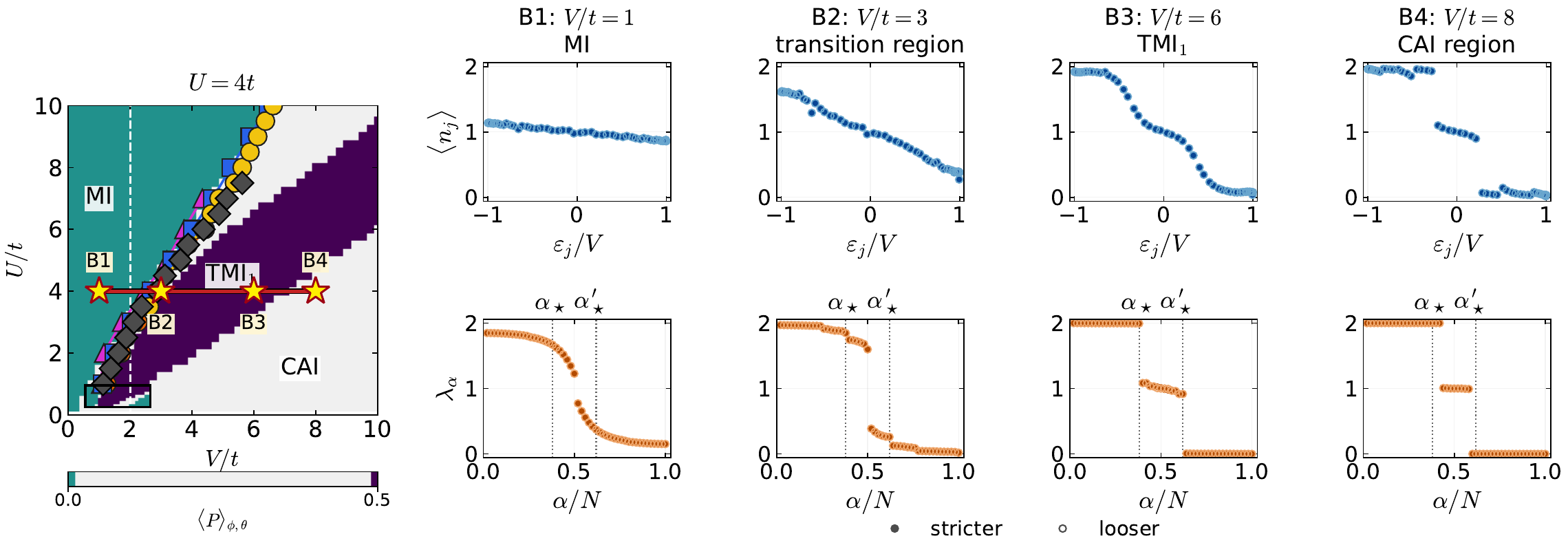}
\caption{
Evolution of site densities (top) and natural occupations (bottom) along the $U=4t$ path indicated in the lefmost panel, for $N=50$, $\tau_c=81/50$, $\phi=0.1$ and OBC.   Filled and open markers use $(\epsilon_{\rm DMRG},\epsilon_{\rm obs})=(10^{-9},10^{-6})$ and $(10^{-8},10^{-5})$, showing perfect agreement. 
All occupation panels mark $\alpha_\star=19$ and $\alpha_\star'=31$ with dotted guides. }
\label{fig:SUP_s6_cut_U4}
\end{figure}

\begin{figure}[tbp]
\centering
\includegraphics[width=\linewidth]{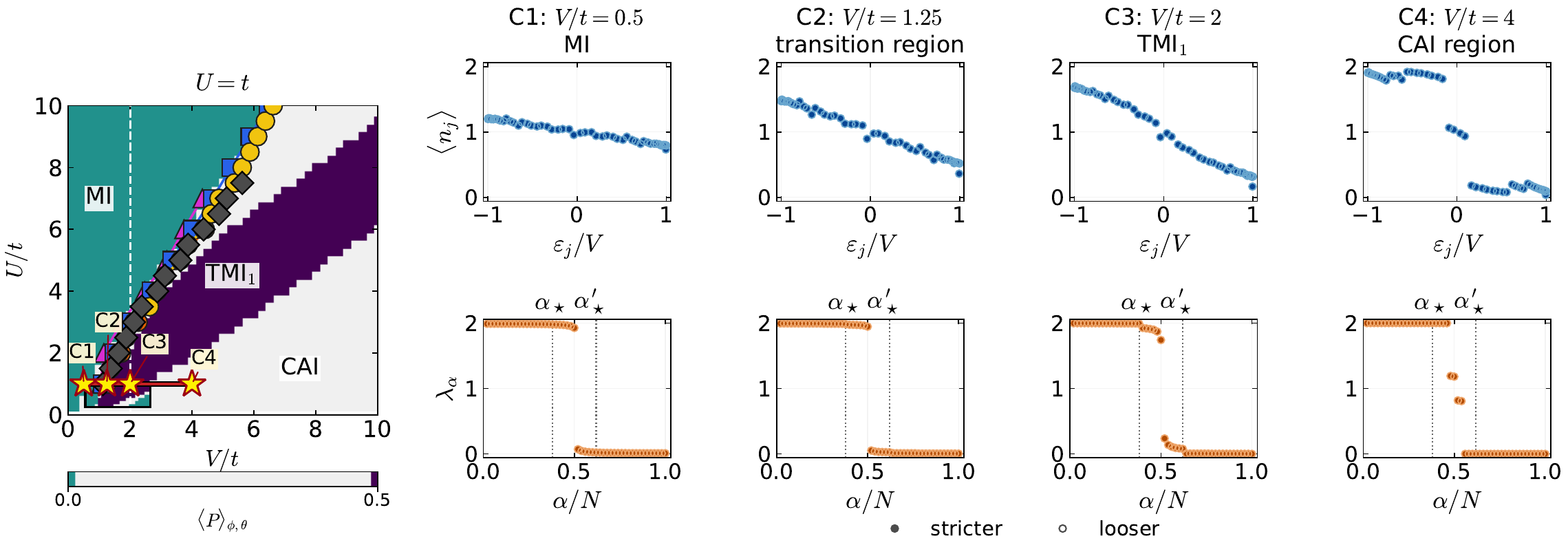}
\caption{Evolution of site densities (top) and natural occupations (bottom) along the $U=t$ path indicated in the lefmost panel, for $N=50$, $\tau_c=81/50$, $\phi=0.1$ and OBC.   Filled and open markers use $(\epsilon_{\rm DMRG},\epsilon_{\rm obs})=(10^{-9},10^{-6})$ and $(10^{-8},10^{-5})$, showing perfect agreement. 
All occupation panels mark $\alpha_\star=19$ and $\alpha_\star'=31$ with dotted guides. }
\label{fig:SUP_s6_cut_U1}
\end{figure}

Figures~\ref{fig:SUP_s6_cut_V1},~\ref{fig:SUP_s6_cut_U4} and ~\ref{fig:SUP_s6_cut_U1} compare the site densities and spin-summed natural occupations for the cuts $V=t$, $U=4t$ and $U=t$, respectively. 
At $V=t$ (Fig.\ref{fig:SUP_s6_cut_V1}), the $U=0$ endpoint is a noninteracting metal and has occupations 0 and 2.
On the other hand, sufficiently
increasing $U$ into the MI phase brings the site densities and natural occupations closer to 1, as expected deep in the large $U$ limit of this phase. Along $U=4t$ (Fig.\ref{fig:SUP_s6_cut_U4}), increasing $V$ into the TMI$_1$ phase creates smothened plateaus around $\langle n_j \rangle = 0,1,2$, as expected from switching on $t$ from the atomic limit. The natural occupations, on the other hand show a very sharp distinction between natural orbitals with $\lambda_\alpha\approx0$, 1 or 2. The fractions of these different groups of natural orbitals are fixed within the TMI$_1$ phase at sufficiently large $U/t$ and $V/t$, as we now explain in detail. 

The strong-coupling picture identifies the fractions of the three occupation groups. We denote by $\rho_n$ the fraction of sites with $n$ electrons in the atomic charge configuration, so $\rho_0$, $\rho_1$ and $\rho_2$ are the fractions of empty, singly occupied and doubly occupied sites, respectively. At the atomic TMI$_1$ resonance, $U_1=2V|\cos(\pi\tau)|$, counting the occupation intervals in the infinite irrational chain gives
\begin{equation}
\rho_0=\rho_2=\tau^{-2},\qquad \rho_1=\tau^{-3}.
\label{eq:SUP_s6_qi1_fractions}
\end{equation}
For a fixed atomic charge configuration and a spin-rotation-invariant state, the spin-summed natural occupations are 2, 1 and 0 on doubly occupied, singly occupied and empty sites. Thus the upper and lower groups each contain a fraction $\tau^{-2}$ of the orbitals, while the middle group contains $\tau^{-3}$.

To see why these counts remain fixed across the strong-coupling TMI$_1$ interval, we consider the leading-order ground state of a resonant pair. The pair near $+U/2$ contains one electron, while its partner near $-U/2$ contains three electrons (or one hole relative to a fully occupied pair). 
The ground state of the local two-site charge resonance Hamiltonian is separated from the excited state by the local charge gap, which is greater than or equal to the thermodynamic charge gap, to leading order in $t/V$. Defining $P_e$ and $P_h$ as the rank-one projectors onto the selected electron and hole orbitals in their respective two-site subspaces, the corresponding spin-summed one-body density matrices are
\begin{equation}
C^{\rm pair}_{\rm upper}=P_e,\qquad
C^{\rm pair}_{\rm lower}=2\mathbb I_2-P_h,\qquad
P_{e,h}^2=P_{e,h},\quad\operatorname{Tr}P_{e,h}=1.
\label{eq:SUP_qi1_pair_occupations}
\end{equation}
The two pair matrices have natural occupations $(1,0)$ and $(2,1)$, respectively (due to the projectors having rank 1). This is true as long as the charge gap does not close, and within the whole TMI$_1$ phase.  
The full occupation spectrum retains the three groups with the fractions in Eq.~\eqref{eq:SUP_s6_qi1_fractions}, and with occupations of approximately $0$, $1$ and $2$. Small virtual corrections shift the occupations without closing the gaps between the three groups at sufficiently small $t/V$. This fixes the ranks $\alpha_\star\simeq N\tau^{-2}$ and $\alpha_\star'\simeq N(1-\tau^{-2})$ at which the gaps in the natural occupations are observed, even though the natural orbitals and site densities change. At intermediate coupling, these occupation gaps persist, as illustrated in Fig.~\ref{fig:SUP_s6_cut_U4} for $U=4t$ (point B3). At smaller $U$ within the TMI$_1$ phase, our numerical results are consistent with the persistence of finite but small occupation gaps at $\alpha_\star'$ and $\alpha_\star'$, as illustrated in   Fig.~\ref{fig:SUP_s6_cut_U1} (point C3). 

In the CAI phase, there are still gaps in the natural occupations at sufficiently large $U/t$ and $V/t$, but are no longer pinned to $\alpha_\star$ and $\alpha_\star'$, as illustrated by point B4 in Fig.\ref{fig:SUP_s6_cut_U4} and point C4 in Fig.~\ref{fig:SUP_s6_cut_U1}.

The 'occupation gap' in the TMI$_1$ phase can be defined as (the gap at $\alpha_\star'$ is the same by particle-hole symmetry)
\begin{equation}
\Delta\lambda_{\alpha_\star}
=\lambda_{\alpha_\star}-\lambda_{\alpha_\star+1},
\qquad
\alpha_\star=\operatorname{round}(N\tau^{-2}).
\label{eq:SUP_s6_occupation_gap}
\end{equation}

\begin{figure}[tbp]
\centering
\includegraphics[width=0.8\linewidth]{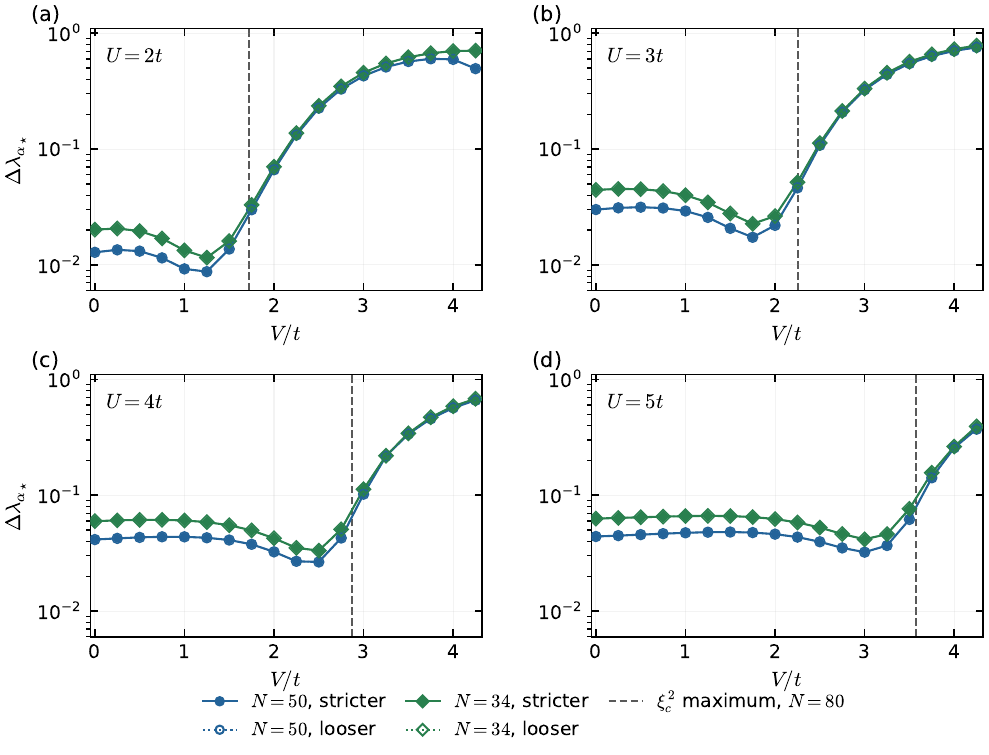}
\caption{Spin-summed natural-occupation gap in Eq.~\eqref{eq:SUP_s6_occupation_gap} from OBC DMRG at $\phi=0.1$. Panels (a)--(d) show $U/t=2,3,4,5$, comparing $N=50$, $\tau_c=81/50$, $\alpha_\star=19$, and $N=34$, $\tau_c=55/34$, $\alpha_\star=13$. Filled and open markers compare $(\epsilon_{\rm DMRG},\epsilon_{\rm obs})=(10^{-9},10^{-6})$ and $(10^{-8},10^{-5})$, showing perfect agreement. Dashed lines give the $N=80$ charge-correlation maxima used as independent boundary estimates in Fig.~\ref{fig:SUP_s6_boundaries}.}
\label{fig:SUP_s6_occupations}
\end{figure}

We compute it in Fig.~\ref{fig:SUP_s6_occupations} for different $U$ and system size, as function of $V$. From these results we can see that while the occupation gap decreases as the system size increases in the MI phase, it converges in system size within the TMI$_1$ phases for all the studied cases. This suggested the finite pinned occupation gap as a general property of the TMI$_1$ phase.

\clearpage

\section{Large $U$ and $V$ theory}

We denote the nontopological even-$n$ phases by MI$_n$ and the topological odd-$n$ phases by TMI$_n$, where $n$ is the resonant-site separation. Primes distinguish the higher small-$U$ phases from this strong-coupling indexing.
\label{sec:SUP_LARGE_UV_THEORY}

In this section, we derive the strong-coupling phase diagram by expanding to leading order in $\lambda=t/V\ll1$.

\subsection{Atomic occupations and resonances}
\label{SC:sec:resonant-words}
We split the Hamiltonian into atomic and hopping terms,
\begin{align}
H&=H_0+H_t,\\
H_0&=\sum_j\left[(\eps_j-U/2)n_j+U n_{j\uparrow}n_{j\downarrow}\right],\qquad \eps_j=V\cos(Qj+\phi),\\
H_t&=-t\sum_{j,\sigma}(c^\dagger_{j+1,\sigma}c_{j,\sigma}+\mathrm{h.c.}).
\end{align}
At $t=0$ the one-site energies are
\begin{equation}
\mathcal E_j(0)=0,\quad\mathcal E_j(1)=\eps_j-U/2,\quad\mathcal E_j(2)=2\eps_j.
\end{equation}
Thus, for $0<U<2V$, $n_j=0$ if $\eps_j>U/2$, $n_j=1$ if $|\eps_j|<U/2$, and $n_j=2$ if $\eps_j<-U/2$. At the upper \textit{occupation threshold} $\eps_j=U/2$, the empty and singly occupied states are degenerate. We denote such a resonant site by $\star$. Its doubly occupied state lies an energy $U$ above these two states, so only occupations $n_\star=0,1$ enter its low-energy description. At the lower threshold $\eps_j=-U/2$, the singly and doubly occupied states are instead degenerate.

For $U>2V$, all sites are singly occupied and the atomic state is a Mott insulator with charge gap $U-2V$. For $0<U<2V$, the chain contains empty, singly occupied and doubly occupied sites. For irrational $\tau$, the site potentials densely fill the interval $[-V,V]$ in the thermodynamic limit. There are sites with potentials arbitrarily close to $\varepsilon_j=\pm U/2$, where adding or removing an electron costs arbitrarily small energy. The atomic charge gap consequently vanishes. We now identify the local degeneracies through which hopping can open a gap.

\paragraph{Charge resonances.}
A charge gap can open when hopping mixes sites that are simultaneously close to an atomic occupation threshold. We consider two sites separated by $n$, with potentials $V\cos\vartheta$ and $V\cos(\vartheta+nQ)$. For the upper threshold, the relevant charge configurations are $(1,0)$ and $(0,1)$. Their atomic energy difference is the difference of the two site potentials. They are degenerate when
\begin{equation}
\cos\vartheta=\cos(\vartheta+nQ).
\label{SC:eq:overview-equal-potentials}
\end{equation}
Since $\tau$ is irrational, $nQ$ is not a multiple of $2\pi$. The equality requires $\vartheta+nQ/2=k\pi$. The common endpoint potential is then $(-1)^kV\cos(\pi n\tau)$. Choosing the positive value and requiring it to coincide with $U/2$ gives
\begin{equation}
{U_n=2V|\cos(\pi n\tau)|.}
\label{SC:eq:overview-resonance-ray}
\end{equation}

This same condition also fixes the spatial symmetry of the resonance. We label the endpoints by $0,n$, absorbing the original position of the pair into the phase. Since the phase at their midpoint is an integer multiple of $\pi$, the potential at resonance can be written as
\begin{equation}\label{SC:eq:res-phase}
\eps_j=Vs_n\cos[Q(j-n/2)],\qquad
s_n=\mathrm{sgn}[\cos(\pi n\tau)].
\end{equation}
The choice of $s_n$ makes both endpoint potentials positive. Defining $x_n=|\cos(\pi n\tau)|$, we have $\varepsilon_0=\varepsilon_n=Vx_n$ and can equivalently write the resonance condition as
\begin{equation}\label{SC:eq:ray}
U_n=2Vx_n.
\end{equation}
Therefore, reflection through the midpoint,
\begin{equation}\label{SC:eq:resonance-reflection}
\mathcal R_n:j\longmapsto n-j,
\end{equation}
leaves every site potential unchanged:
\begin{equation}\label{SC:eq:resonance-reflection-potential}
\varepsilon_{n-j}=\varepsilon_j\quad\text{for every integer }j,
\qquad \varepsilon_{-r}=\varepsilon_{n+r}\quad(r\ge1).
\end{equation}
Thus the sites between the endpoints and the environments on either side are reflected copies. The center is a site for even $n$ and a bond midpoint for odd $n$. With real hopping and reflected terminations, the local Hamiltonian has the same symmetry.

At the lower occupation threshold, the corresponding pair mixes $(1,2)$ with $(2,1)$ at the same $U_n$. Its charge costs follow from those of the upper-threshold pair by particle--hole conjugation, which exchanges empty and doubly occupied sites and changes $\phi$ by $\pi$.

Connecting the configurations $(1,0)$ and $(0,1)$ requires at least $n$ nearest-neighbor hopping processes. Each hopping process contributes a factor $t$, and the $n-1$ intermediate virtual states contribute energy denominators of order $V$. The first possible charge-transfer contribution is of order $t^n/V^{n-1}$. However, spin exchange contributions can occur at lower order and we will see below that because of this a charge gap does not necessarily open for any $n$.

Equal site potentials alone also do not imply low-energy charge mixing. At $U=U_n$, an equal-potential pair with separation $m<n$ has common energy $\pm V|\cos(\pi m\tau)|$, away from the atomic energies $\pm U_n/2$. Both sites are empty, both singly occupied, or both doubly occupied in the atomic ground state. Its distance from the nearest occupation threshold is
\begin{equation}
\Delta_{m,n}^{\rm th}
=V\left|\,|\cos(\pi m\tau)|-|\cos(\pi n\tau)|\,\right|>0.
\label{SC:eq:overview-inactive-resonances}
\end{equation}
Equality would require $(n-m)\tau$ or $(n+m)\tau$ to be an integer. This is excluded by irrationality. For fixed $n$, the finite set $1\le m<n$ thus remains separated from the thresholds by a positive constant times $V$ as $t/V\to0$.

This distinction is made clear by the $n=2$ example. Here $U_2/(2V)\simeq0.737$. The first-order equal-potential pairs have $|\varepsilon|/V\simeq0.362$ and are well inside the singly occupied interval, as illustrated in Fig.~\ref{fig:SUP_resonance_overview}. Their charge state is $(1,1)$. Hopping to $(0,2)$ or $(2,0)$ costs $U$ at equal potentials, so there is no first-order degenerate charge mixing. The configurations $(0,2)$ and $(2,0)$ enter only as virtual intermediate states. Eliminating them gives energy corrections and spin exchange within the singly occupied configuration $(1,1)$, rather than an additional degenerate charge resonance. Pairs separated by more than $n$ lattice constants require more than $n$ nearest-neighbor hopping processes for charge transfer. Thus, at the first possible charge-transfer order, we only need to retain the degenerate endpoint configurations of the separation-$n$ resonance. The other sites keep their atomic occupations in this low-energy description.

\begin{figure}[tbp]
\centering
\includegraphics[width=0.7\linewidth]{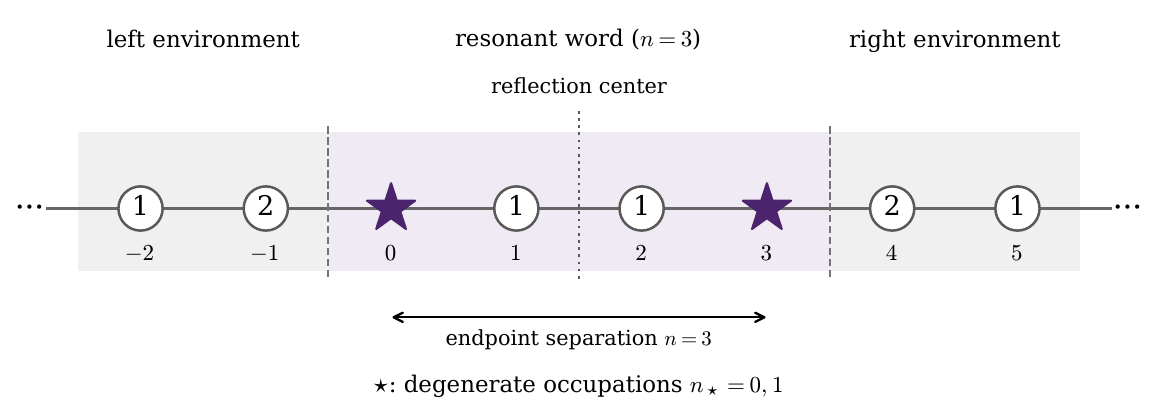}
\caption{Resonant word and its environment, illustrated at $U=U_3=2V|\cos(3\pi\tau)|$. The numbers inside circles are atomic occupations, while the numbers below are site indices. Stars mark the upper-threshold sites, where occupations $n_\star=0,1$ are degenerate. The shaded central region is the core word, including both endpoints. The exterior sites shown here have occupations $1,2$ on the left and $2,1$ on the right. Reflection through the midpoint exchanges the endpoints and the two environments. }
\label{fig:SUP_word_environment}
\end{figure}

\begin{figure}[tbp]
\centering
\includegraphics[width=\linewidth]{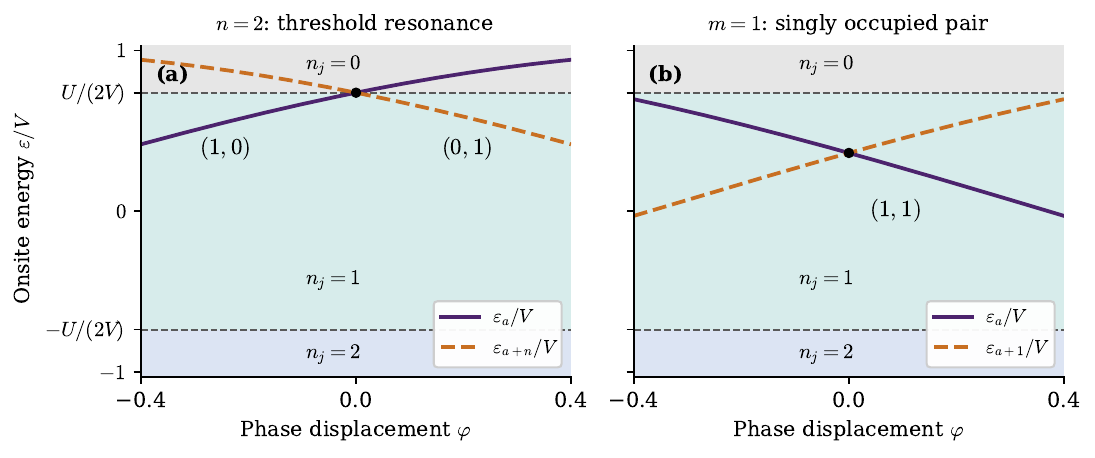}
\caption{A potential resonance opens a low-energy charge avoided crossing only when it lies at an occupation threshold. Both panels use $U=U_2$, with $U/(2V)\simeq0.737$. Shading indicates the atomic occupations of an individual site. (a) The two endpoint potentials of an $n=2$ word cross at the upper threshold. On opposite sides of the crossing the endpoint charge configurations are $(1,0)$ and $(0,1)$. Hopping connects them at order $t^2/V$. (b) An $n=1$ equal-potential pair at the same $U$ crosses inside the singly occupied interval. Both sites have occupation 1 near the crossing. The virtual doublon--hole states cost $U$ there and do not form an additional active charge resonance. The horizontal coordinate $\varphi$ is the displacement of the local potential phase from the value at which the two displayed sites have equal positive potentials. For a pair at $a,a+d$, the plotted curves are $\varepsilon_a/V=s_d\cos(\varphi-\pi d\tau)$ and $\varepsilon_{a+d}/V=s_d\cos(\varphi+\pi d\tau)$, with $s_d=\operatorname{sgn}[\cos(\pi d\tau)]$. Here $d=2$ in (a) and $d=1$ in (b), so $\varphi=0$ denotes a different local neighborhood in each panel. The shaded energy intervals are labeled by the atomic occupation $n_j$ of an individual site. The pairs $(n_a,n_{a+d})$ give the occupations of the two plotted sites.}
\label{fig:SUP_resonance_overview}
\end{figure}

We describe the local atomic occupations by a sequence of symbols $0$, $1$, $2$ and $\star$ denoting their occupations (with  $\star$ denoting the resonant sites), which we call a \emph{word}. The core word runs from one threshold site to the other. The sites on either side form its environment. Figure~\ref{fig:SUP_word_environment} illustrates these definitions for $n=3$, whose core word is $\star-1-1-\star$. Its endpoints are at $0,3$, and the interior sites are $1,2$.

\paragraph{Atomic occupation fractions.}
We denote the fractions of empty, singly occupied and doubly occupied sites by $\rho_0$, $\rho_1$ and $\rho_2$, respectively. For $0<U<2V$, these fractions are the angular lengths of the corresponding occupation intervals divided by $2\pi$, since the phases $Qj+\phi$ are uniformly distributed mod $2\pi$ in the infinite irrational chain. This gives
\begin{equation}
\rho_1=\frac2\pi\arcsin\frac{U}{2V},\qquad
\rho_0=\rho_2=\frac{1-\rho_1}{2}.
\label{SC:eq:SUP_atomic_fractions}
\end{equation}
The average density is $\rho_1+2\rho_2=1$. Each singly occupied site carries a free spin at $t=0$, so a fixed atomic charge configuration still has a degenerate spin state.

\subsection{Effective Hamiltonian}
\label{SC:sec:effective-Hamiltonian}
To compare charge transfer and spin exchange, we retain the different endpoint occupations of an upper-threshold word and all spin states compatible with them. We keep the surrounding atomic occupations fixed and denote their electron number by $N_0$. Each endpoint can be empty or singly occupied, giving the configurations $00$, $10$, $01$ and $11$. The digits specify the left and right occupations $(n_L,n_R)$, and $N_\star=n_L+n_R$ counts the endpoint electrons. We use $r=N_\star=0,1,2$ to label the three particle-number sectors, so the corresponding cluster contains $N_0+r$ electrons.

Including the necessary exterior spins, the endpoint charge basis $00,10,01,11$ gives the block form
\begin{equation}\label{SC:eq:exchange-full-effective-H}
H^{\rm eff}=
\begin{pmatrix}
H_{00}^{\rm diag}&0&0&0\\
0&H_{10}^{\rm diag}&\mathsf T&0\\
0&\mathsf T^\dagger&H_{01}^{\rm diag}&0\\
0&0&0&H_{11}^{\rm diag}
\end{pmatrix}.
\end{equation}
Each diagonal block acts on all spin states for that charge configuration. The operator $\mathsf T$ transfers the endpoint electron between $10$ and $01$. The other off-diagonal blocks vanish because the corresponding retained configurations have different total electron numbers. The first possible charge transfer between endpoints separated by $n$ bonds uses $n$ hopping processes, giving $\mathsf T_n=\order(t^n/V^{n-1})$.

Charge transfer lowers the ground-state energy in the one-endpoint-electron sector $r=1$. Spin exchange changes the energies of all three particle-number sectors and can instead favor $r=0$ or $r=2$ endpoint electrons. A stable MI or TMI phase requires the charge-transfer lowering to overcome the competing spin contribution, as we will see below. To establish the dominant contribution, we need both the diagonal spin blocks and the off-diagonal charge-transfer operator in Eq.~\eqref{SC:eq:exchange-full-effective-H}.

For left and right endpoint occupations $a=n_L$ and $b=n_R$, with $a,b\in\{0,1\}$, we separate each diagonal block into scalar energies and spin interactions,
\begin{equation}\label{SC:eq:exchange-effective-block-definition}
H_{ab}^{\rm diag}
=\bigl(E_{ab}^{\rm at}+\Sigma_{ab}^{\rm ch}\bigr)I_{ab}
+H_{ab}^{\rm spin},\qquad a,b\in\{0,1\}.
\end{equation}
Here $E_{ab}^{\rm at}$ is the atomic energy, $\Sigma_{ab}^{\rm ch}$ contains the spin-independent corrections from virtual hopping that returns to the same charge configuration, and $I_{ab}$ is the identity on its spin space. The operator $H_{ab}^{\rm spin}$ contains the spin interactions retained at the order studied. We include the constant $-J_{ij}/4$ together with its exchange $J_{ij}(\mathbf S_i\cdot\mathbf S_j-1/4)$ in $H_{ab}^{\rm spin}$, rather than counting it again in $\Sigma_{ab}^{\rm ch}$.

To calculate the terms in Eqs.~\eqref{SC:eq:exchange-full-effective-H} and \eqref{SC:eq:exchange-effective-block-definition}, we retain hopping within the low-energy charge space and include virtual hopping through higher-energy charge configurations. A sequence that returns to the same endpoint configuration contributes to its scalar energy shift or spin interactions. A sequence connecting $10$ to $01$ contributes to $\mathsf T$. Their coefficients depend on the excitation energies of the intermediate states. A spin-$\sigma$ electron can hop from $i$ to $j$ only
if initially $n_{i\sigma}=1$ and $n_{j\sigma}=0$.
Writing $n_i,n_j$ for the initial total site occupations,
this hop changes $(n_i,n_j)$ to $(n_i-1,n_j+1)$
and costs the atomic energy
\begin{equation}\label{SC:eq:general-denominator}
\Delta_{i\to j}=\eps_j-\eps_i+U(n_j-n_i+1).
\end{equation}
A state can be treated as a virtual intermediate state only when its excitation energy is large compared with the hopping matrix element. If that energy vanishes, the two charge configurations are degenerate and must instead be included together in the low-energy Hamiltonian and diagonalized.

The standard two-spin virtual process $(1,1)\leftrightarrow(0,2),(2,0)$ gives, to second order,
\begin{align}\label{SC:eq:exchange}
H_{ij}^{(2)}&=J_{ij}(\bm S_i\cdot\bm S_j-\tfrac14),\\
J_{ij}&=2t^2\left[\frac1{U+\eps_i-\eps_j}+\frac1{U-\eps_i+\eps_j}\right]
=\frac{4t^2 U}{U^2-(\eps_i-\eps_j)^2}.
\end{align}
The two virtual states have excitation energies $U+\eps_i-\eps_j$ and $U-\eps_i+\eps_j$. Both must be positive and much larger than $|t|$ for this second-order expression to apply. The resulting exchange lowers the singlet energy by $J_{ij}$, while the triplet energy remains unchanged. It is one of the interactions entering $H_{ab}^{\rm spin}$. Together with the spin-independent energy shifts and the charge-transfer matrix elements, these interactions specify the effective Hamiltonian whose charge gap we now calculate.

\subsubsection{Charge gap}

\paragraph{Local charge gap.}
To decide whether the effective Hamiltonian produces a stable MI or TMI phase, we compare its ground-state energies for 0, 1 and 2 endpoint electrons, for the resonant word in the upper threshold (with $\epsilon_j=\epsilon_{j+n}=U/2$). Their differences give the local particle addition and removal costs. Additionally including the lower-threshold word related by particle--hole symmetry then gives the bulk charge gap.

We denote the ground-state energy of each diagonal block $H_{ab}^{\rm diag}$ by $E_{ab}$. For $N_\star=0$ or 2, only one charge configuration is retained, giving $E_0=E_{00}$ and $E_2=E_{11}$. Hopping out of either charge configuration produces virtual states, whose energy shifts and spin interactions are already included in these blocks. The one-electron sector additionally contains the charge transfer block,
\begin{equation}\label{SC:eq:local-one-electron-block}
H_1^{\rm eff}=\begin{pmatrix}H_{10}^{\rm diag}&\mathsf T\\
\mathsf T^\dagger&H_{01}^{\rm diag}\end{pmatrix},
\end{equation}
and $E_1$ is its ground-state energy. Reflection exchanges $10$ and $01$, including their spin environments, so $E_{10}=E_{01}$ at the symmetric phase.

If $E_1$ is lower than both $E_0$ and $E_2$, the word has one endpoint electron in its ground state. In that case, removing that electron or adding a second one costs, respectively,
\begin{equation}\label{SC:eq:local-removal-addition}
\delta_{\rm h}=E_0-E_1\ge0,\qquad
\delta_{\rm e}=E_2-E_1\ge0.
\end{equation}
We call their sum the local charge gap,
\begin{equation}\label{SC:eq:local-gap-definition}
\Delta_{\rm loc}=\delta_{\rm h}+\delta_{\rm e}
=E_0+E_2-2E_1.
\end{equation}
To isolate the charge-transfer contribution, we add and subtract $2E_{10}$ in $\Delta_{\rm loc}$. Since $E_{10}=E_{01}$ at the symmetric word, the remaining diagonal contribution, which we denote by $D_{\rm conn}$, is:
\begin{equation}\label{SC:eq:connected}
D_{\rm conn}=E_{00}+E_{11}-E_{10}-E_{01},
\qquad
\Delta_{\rm loc}=D_{\rm conn}+2(E_{10}-E_1).
\end{equation}
The nonnegative energy lowering $E_{10}-E_1$ comes from charge transfer between $10$ and $01$, while $D_{\rm conn}$ is the diagonal contribution depending jointly on the two endpoint occupations. A term $B+h_La+h_Rb$ cancels from $D_{\rm conn}$, so separate endpoint shifts do not contribute. If projection onto the relevant spin states gives a two-state matrix with charge-transfer element $T$, then $E_1=E_{10}-|T|$ and $\Delta_{\rm loc}=D_{\rm conn}+2|T|$. Otherwise we diagonalize the full spin blocks together with $\mathsf T$ and use the same energy differences.

Both local costs refer to the upper-threshold word. To obtain the bulk charge gap associated with this resonance, we also include the lower-threshold word related to it by particle--hole symmetry. Its addition and removal costs are interchanged, as we show next.

\paragraph{Bulk charge gap.}
Particle--hole conjugation maps an upper-threshold word with $r$ endpoint electrons to a lower-threshold word with $4-r$. We denote the partner energies by $\widetilde E_2,\widetilde E_3,\widetilde E_4$. These obey, up to a common constant $C$,
\begin{equation}\label{SC:eq:partner-local-energies}
\widetilde E_2=E_2+C,\qquad
\widetilde E_3=E_1+C,\qquad
\widetilde E_4=E_0+C.
\end{equation}
When the upper-threshold word has 1 endpoint electron, its lower-threshold partner has three endpoint electrons. Adding an electron costs $\delta_{\rm e}$ in the upper word or $\delta_{\rm h}$ in its partner. Removing one costs $\delta_{\rm h}$ in the upper word or $\delta_{\rm e}$ in its partner. Addition and removal in the full chain need not occur in the same word. The smallest cost of either process within this complementary pair is 
\begin{equation}\label{SC:eq:pair-cost-gap}
\delta_{\rm e}^{\rm pair}=\delta_{\rm h}^{\rm pair}
=\min(\delta_{\rm h},\delta_{\rm e}),\qquad
\Delta_c=2\min(\delta_{\rm h},\delta_{\rm e})
=\Delta_{\rm loc}-|E_2-E_0|.
\end{equation}
Thus the smaller of the two costs in the upper-threshold word determines both the addition and removal energies once its particle--hole partner is included. Their sum gives the bulk charge gap $\Delta_c$ in the leading-order resonance calculation. Section~\ref{SC:sec:resonance-phase-minimum} shows that displacing the local phase away from the symmetric resonance increases both costs for the stable resonances considered there.

In the atomic limit, the resonance occurs at $U_n=2V|\cos(\pi n\tau)|$. Virtual hopping and spin exchange shift the energies of the different charge sectors and hence the resonance center. We denote the shifted center by $U_*$ and define it by equal addition and removal costs, or equivalently $E_2(U_*,0)=E_0(U_*,0)$. Here $\varphi=0$ denotes the reflection-symmetric local phase. We use $\phi$ for the original potential phase and $\varphi$ for its displacement from this symmetric value. To leading order we have $U_*=U_n+\mathcal O(t^2/V)$. For $n>2$, this shift can be larger than the order-$t^n/V^{n-1}$ gap, so it must be included when locating the insulating interval. At $U_*$,
\begin{equation}\label{SC:eq:balanced-local-bulk-gap}
\delta_{\rm h}=\delta_{\rm e}=\frac{\Delta_{\rm loc}}2,
\qquad \Delta_c=\Delta_{\rm loc}.
\end{equation}

\paragraph{Width in $U$ at fixed $V$.}
The insulating interval ends when either the addition or the removal cost reaches zero. We can locate these boundaries by following the two costs as $U$ varies. An upper-threshold endpoint has atomic energies $0$ and $\varepsilon_j-U/2$ for occupations 0 and 1, respectively. At fixed $V$ and local phase, each added endpoint electron contributes a slope $-1/2$ in $U$. Keeping the leading-order virtual and spin coefficients fixed across the narrow resonance interval gives
\begin{equation}\label{SC:eq:local-cost-slopes}
\frac{d\delta_{\rm h}}{dU}=\frac12,\qquad
\frac{d\delta_{\rm e}}{dU}=-\frac12.
\end{equation}
The common background energy cancels in both differences. With $\Delta_*=\Delta_{\rm loc}(U_*,0)>0$, we obtain to this order
\begin{equation}\label{SC:eq:gap-width-profile}
\begin{aligned}
\delta_{\rm h}(U,0)&=\frac{\Delta_*+U-U_*}{2},\\
\delta_{\rm e}(U,0)&=\frac{\Delta_*-U+U_*}{2},\\
\Delta_c(U,0)&=\Delta_*-|U-U_*|.
\end{aligned}
\end{equation}
The ground state has one endpoint electron between $U_-=U_*-\Delta_*$ and $U_+=U_*+\Delta_*$. The leading-order width of this MI$_n$/TMI$_n$ interval in $U$ at fixed $V$ is
\begin{equation}\label{SC:eq:width}
{W=U_+-U_-=2\Delta_*
=2(E_{00}+E_{11}-2E_1)\big|_{U_*,0}
=2D_{\rm conn}+4|T|.}
\end{equation}
The last equality applies when the one-electron problem reduces to the two-state matrix with off-diagonal element $T$. When this resonance controls the bulk thresholds, $\Delta_c^{\max}=\Delta_*$ and $W=2\Delta_c^{\max}$. Away from the center, $\Delta_{\rm loc}$ is constant at this order whereas the bulk gap decreases towards zero. 

If the right-hand side of Eq.~\eqref{SC:eq:width}
is negative, the one-electron
sector is no longer the ground state. The expression then gives neither a MI$_n$/TMI$_n$ interval in $U$ nor a physical charge gap.
For dominant spin exchange, we establish the closure of the charge gap
by following the ground-state  changes with quasiperiodic
phase $\phi$ in Sec.~\ref{SC:sec:exchange-gapless-proof}.

Corrections to individual endpoint energies shift the
resonance center without changing the leading-order width $W$ in $U$ [Eq.~\eqref{SC:eq:width}].
The leading-order gap coefficients can be evaluated
at $U_n$: the sector shifts $-r(U-U_n)/2$ cancel from
$E_0+E_2-2E_1$, while the $U$ dependence of the virtual
coefficients gives higher-order corrections.
For a surviving resonance, the resulting $\Delta_{\rm loc}$
is the maximum bulk gap at the corrected center $U_*$,
where addition and removal costs are equal
[Eq.~\eqref{SC:eq:gap-width-profile}].

\subsubsection{Charge transfer versus spin exchange}
Equation~\eqref{SC:eq:connected} separates the charge-transfer lowering from the diagonal energy combination $D_{\rm conn}$. We now determine which diagonal terms can compete with leading-order charge transfer. Scalar corrections confined to one endpoint cancel from this combination, whereas the spin ground-state energy need not separate into independent endpoint contributions.

The atomic energy is a sum of separate site energies. Likewise, a scalar virtual correction involving only one endpoint cannot depend on the occupation of the other. These contributions have the additive form
\begin{equation}\label{SC:eq:scalar-endpoint-additivity}
E_{ab}^{\rm at}+\Sigma_{ab}^{\rm ch}
=B+h_La+h_Rb
\end{equation}
until a connected virtual process involves both endpoints. In particular,
\begin{equation}
E_{11}^{\rm at}+\Sigma_{11}^{\rm ch}
=\bigl(E_{10}^{\rm at}+\Sigma_{10}^{\rm ch}\bigr)
+\bigl(E_{01}^{\rm at}+\Sigma_{01}^{\rm ch}\bigr)
-\bigl(E_{00}^{\rm at}+\Sigma_{00}^{\rm ch}\bigr).
\end{equation}
These scalar shifts consequently cancel from $D_{\rm conn}$. They still enter the sector energies and the individual addition and removal costs, shifting the resonance center without setting the leading-order charge gap at that center or the interval width $W=2\Delta_c^{\max}$ in $U$ [Eq.~\eqref{SC:eq:width}].

A connected scalar charge correction that survives this cancellation must visit both endpoints and return to the original charge configuration. For nearest-neighbor hopping on the chain, every bond between the endpoints must then be crossed in both directions. At least $2n$ hopping operations are required. Two independent return processes at opposite ends instead give separate energy shifts and cancel as above. Provided the eliminated charge states have excitation energies of order $V$, the first possible connected scalar charge contribution is 
\begin{equation}\label{SC:eq:connected-scalar-charge-order}
D_{\rm ch}=\Sigma_{00}^{\rm ch}+\Sigma_{11}^{\rm ch}
-\Sigma_{10}^{\rm ch}-\Sigma_{01}^{\rm ch}
=\order\left(\frac{t^{2n}}{V^{2n-1}}\right).
\end{equation}
This is higher order than a nonzero order-$n$ charge-transfer splitting. The counting eliminates only high-energy charge states. Spin states remain in the diagonal blocks.

The spin ground-state energy need not have the separability of Eq.~\eqref{SC:eq:scalar-endpoint-additivity}. Local exchange interactions can connect the retained spins into a common cluster. Occupying either endpoint changes that cluster, and its ground-state energy cannot in general be written as independent left- and right-end contributions. Diagonalizing the spin Hamiltonian can produce a connected energy at an order lower than charge transfer, even though each exchange interaction originates from local virtual hopping.

For fixed left and right endpoint occupations $a,b\in\{0,1\}$, the spin
ground-state energy is
\begin{equation}\label{SC:eq:exchange-spin-ground-definition}
E_{ab}^{\rm spin}
=\min_{\langle\chi|\chi\rangle=1}
\langle\chi|H_{ab}^{\rm spin}|\chi\rangle.
\end{equation}
where the minimum runs over all normalized states
$|\chi\rangle$ in the corresponding spin Hilbert space. The full diagonal energies are $E_{ab}=E_{ab}^{\rm at}+\Sigma_{ab}^{\rm ch}+E_{ab}^{\rm spin}$. The one-electron energy $E_1$ additionally includes charge transfer between $10$ and $01$, as in Eq.~\eqref{SC:eq:exchange-full-effective-H}. Thus the diagonal part competing with charge transfer is
\begin{equation}\label{SC:eq:connected-spin-charge-decomposition}
D_{\rm conn}=D_{\rm spin}+D_{\rm ch},\qquad
D_{\rm spin}=E_{00}^{\rm spin}+E_{11}^{\rm spin}
-E_{10}^{\rm spin}-E_{01}^{\rm spin}.
\end{equation}
The scalar contribution starts only at order $2n$, but the connected spin energy can occur before order-$n$ charge transfer. We establish its sign and consequences in Secs.~\ref{SC:sec:exchange-sign-proof} and \ref{SC:sec:exchange-gapless-proof}.

For each word, we calculate the virtual charge corrections, resolve the spin interactions at the lower orders, and evaluate charge transfer between the resulting low-energy spin states. A spin cluster can be replaced by its ground-state multiplet only when its excitation gap is larger than its couplings to the remaining spins. A singlet then leaves no effective spin, while a doublet retains spin $1/2$. If these scales are comparable, the full cluster must be kept. Extending the environment can change individual energies, so we check the connected combination at the order being calculated.

\subsection{Phase dependence of the charge gap}
\label{SC:sec:resonance-phase-minimum}

To obtain the bulk charge gap, we must minimize the addition and removal
costs over the local phase. We show that, when the one-endpoint-electron
state is stable, both costs are minimized at the reflection-symmetric
word: phase detuning lowers $E_1$ while leaving $E_0,E_2$ unchanged
at the retained order.

We fix $U,V,t$ and place the endpoints at sites $0$ and $n$.
We measure the local phase displacement $\varphi$ from
the reflection-symmetric configuration at the upper
occupation threshold. With $Q=2\pi\tau$, the potential is
\begin{equation}
\varepsilon_j(\varphi)
=Vs_n\cos[Q(j-n/2)+\varphi],
\qquad
s_n=\operatorname{sgn}[\cos(nQ/2)].
\label{SC:eq:local-phase-potential}
\end{equation}
The sign $s_n$ ensures that both endpoint potentials
at $\varphi=0$ are positive, as required by the upper threshold resonance:
\begin{equation}
\varepsilon_0(0)=\varepsilon_n(0)
=V|\cos(nQ/2)|=\frac{U_n}{2}.
\end{equation}
A small phase displacement raises one endpoint potential
and lowers the other. Defining the linear coefficient
$\gamma=Vs_n\sin(nQ/2)$, we obtain
\begin{align}
\varepsilon_0(\varphi)-\varepsilon_0(0)
&=\gamma\varphi-\frac{U_n}{4}\varphi^2
+\mathcal O(V|\varphi|^3),\\
\varepsilon_n(\varphi)-\varepsilon_n(0)
&=-\gamma\varphi-\frac{U_n}{4}\varphi^2
+\mathcal O(V|\varphi|^3).
\label{SC:eq:local-phase-detuning}
\end{align}
Thus the endpoint splitting changes linearly with
$\varphi$, while their mean potential changes only
quadratically. The occupations of the other sites are fixed in the retained atomic configurations, so their atomic energy change is the same for every endpoint configuration and every spin state. We can subtract this common background change from all three energies $E_0,E_1,E_2$, which leaves the charge costs unchanged.

For small $\varphi$, the endpoint potentials change
by $\pm\gamma\varphi$ to leading order and we neglect their quadratic
corrections. We also neglect the phase
dependence of the virtual couplings. As long as the
eliminated charge states cost energies of order $V$,
a coupling of order $V\lambda^p$ changes by only
$\mathcal O(V\lambda^p|\varphi|)$, smaller than the
endpoint detuning by $\lambda^p$, where $\lambda=t/V$
and $p>0$. We keep the linear endpoint
detuning and evaluate all virtual couplings at
$\varphi=0$, retaining all spin states. At the order retained, the one-endpoint-electron Hamiltonian obeys
\begin{equation}\label{SC:eq:phase-effective-block}
H_1(\varphi)=H_1(0)+\gamma\varphi(n_0-n_n).
\end{equation}
Here $H_1(0)$ includes the virtual energy shifts, spin exchange and charge transfer between $10$ and $01$, with all their spin states retained.  Reflection exchanges the endpoints and maps $\varphi$ to $-\varphi$, so the ground-state energies satisfy $E_1(\varphi)=E_1(-\varphi)$.
To determine whether this energy increases or decreases, we use the variational principle. The linear phase dependence gives $H_1(0)=[H_1(\varphi)+H_1(-\varphi)]/2$. For any normalized ground state $|\Psi_0\rangle$ of $H_1(0)$,
\begin{align}\label{SC:eq:phase-one-electron-lowering}
E_1(0)
&=\frac{\langle\Psi_0|H_1(\varphi)|\Psi_0\rangle+
\langle\Psi_0|H_1(-\varphi)|\Psi_0\rangle}{2}\\
&\ge\frac{E_1(\varphi)+E_1(-\varphi)}2
=E_1(\varphi).
\end{align}
Thus phase detuning lowers the one-endpoint-electron ground-state energy, independently of whether charge transfer or spin exchange dominates.

For $00$, the endpoint potential contribution is exactly zero. For $11$, the opposite linear changes cancel, while the remaining atomic change is $-U_n\varphi^2/2+\order(V\varphi^4)$. After neglecting this quadratic term and the higher-order phase variations of the virtual corrections, $E_0$ and $E_2$ are constant at the order studied. If the one-electron state is stable, both charge costs obey
\begin{equation}\label{SC:eq:phase-local-gap}
\delta_{\rm h}(\varphi)-\delta_{\rm h}(0)
=\delta_{\rm e}(\varphi)-\delta_{\rm e}(0)
=E_1(0)-E_1(\varphi)\ge0.
\end{equation}
Including the lower-threshold word related by particle--hole symmetry, the minimum charge costs consequently give
\begin{equation}\label{SC:eq:phase-pair-gap}
\Delta_c=2\min\{\delta_{\rm h}(0),\delta_{\rm e}(0)\}
\end{equation}
in the leading-order resonance calculation. A positive gap at the symmetric word cannot be closed by nearby phase displacements at this order.

\subsection{Sign of the connected spin energy}
\label{SC:sec:exchange-sign-proof}

We now establish the sign of the connected spin contribution to the
local charge gap. At the symmetric word, reflection gives
$E_{10}^{\rm spin}=E_{01}^{\rm spin}$. For the reflected antiferromagnetic
spin Hamiltonians specified below, we prove
\begin{equation}\label{SC:eq:exchange-energy-inequality}
D_{\rm spin}\le0.
\end{equation}
The proof keeps arbitrary spin states in both halves of the word.
In Sec.~\ref{SC:sec:exchange-gapless-proof}, we combine this bound with
the phase dependence to show that the charge gap vanishes when a strictly negative $D_{\rm spin}$ dominates charge transfer.

\subsubsection{Left and right halves}
To prove $D_{\rm spin}\le0$, we compare the spin ground-state energies for endpoint occupations $00$, $01$ and $11$. We divide the retained spins into two halves at the midpoint between the resonant endpoints $0,n$, retaining the exchange across the cut. This partition is possible for either parity of $n$. For odd $n$, the reflection axis lies between sites. For even $n$, it passes through site $n/2$, where Eq.~\eqref{SC:eq:res-phase} gives $\varepsilon_{n/2}=Vs_n=\pm V$, while
\begin{equation*}
\frac{U_n}{2}=V|\cos(\pi n\tau)|<V.
\end{equation*}
The central site is empty for $s_n=+1$ and doubly occupied for $s_n=-1$, and carries no retained spin. No retained spin lies on the reflection axis, so the spin Hilbert space splits into left and right halves for any $n$.

A half is of type $0$ when its resonant endpoint is empty and type $1$ when that endpoint is singly occupied. Both types include the other retained interior and exterior spins. Their spin Hilbert spaces are $\mathcal H_0,\mathcal H_1$, with dimensions $d_0,d_1$ and internal Hamiltonians $h_0,h_1$. We use the $01$ ground state to construct trial states for $00$ and $11$.

\begin{figure}[tbp]
\centering
\includegraphics[width=0.85\linewidth]{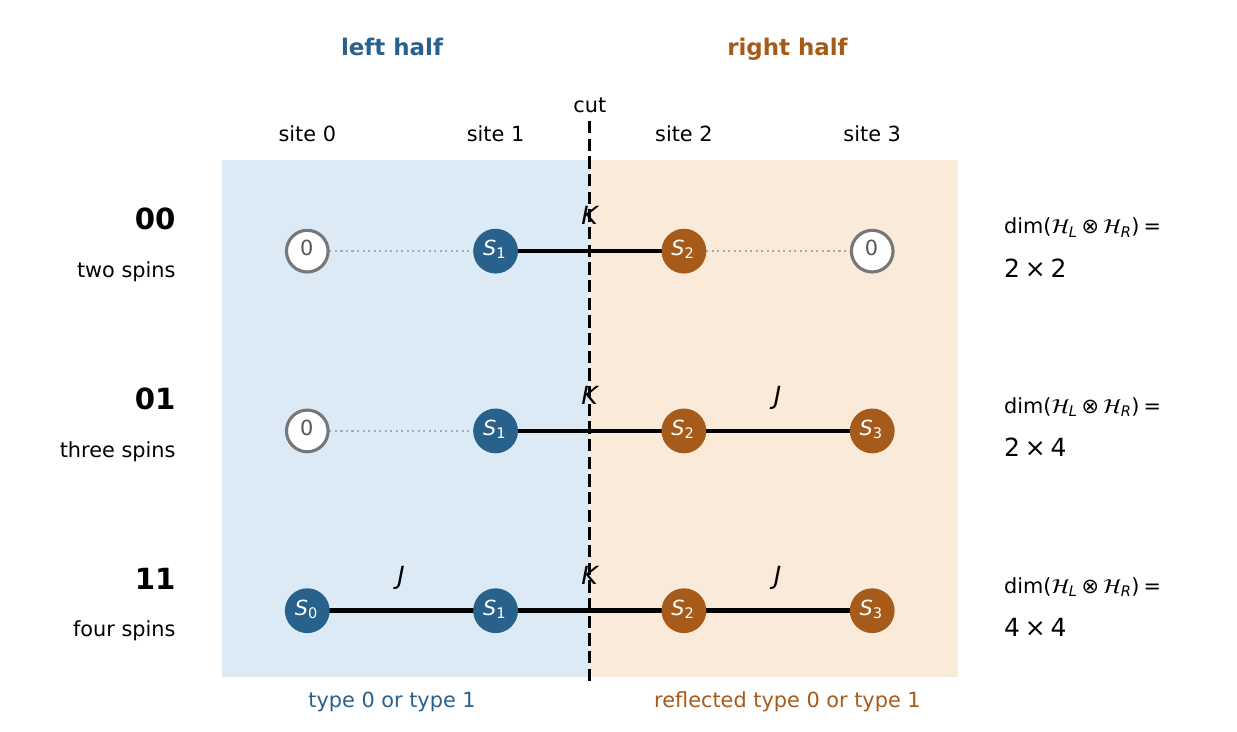}
\caption{The half-systems used in the reflection comparison, illustrated by the TMI$_3$ core. The dashed line is a Hilbert-space partition between sites $1$ and $2$. The crossing exchange $K$ remains present in all three systems. Filled circles denote retained spins, without specifying their orientations, and hollow circles marked $0$ denote empty threshold endpoints. The shading indicates left and right halves, not phases of the phase diagram. A type-$0$ half contains one interior spin, while a type-$1$ half contains that spin and its endpoint spin. Thus the $00$, $01$, and $11$ spin spaces have dimensions $2\times2$, $2\times4$, and $4\times4$. Reflection maps $j\mapsto3-j$. It exchanges $01$ with $10$ and maps each of $00,11$ to itself. Exterior spins, when required, are appended in reflected pairs. None of the two interior spins shown here is integrated out.}
\label{fig:SUP_reflection_halves}
\end{figure}

An example is shown in Fig.~\ref{fig:SUP_reflection_halves} for the TMI$_3$ core $\star_0-1_1-1_2-\star_3$, in which case the cut is placed between sites $1$ and $2$. The internal Hamiltonians are $h_0=0$ on a two-dimensional one-spin space and $h_1=J(\mathbf S_{\mathrm{cut}}\cdot\mathbf S_{\mathrm{outer}}-1/4)$ on a four-dimensional two-spin space. 

The labels $a,b\in\{0,1\}$ specify the left and right resonant-endpoint
occupations. Within a half of type $a$, $h_a$ contains its internal
spin interactions and $\mathbf s_a$ is the spin operator adjacent
to the cut, acting in $\mathcal H_a$. The subscript $a$ labels the
endpoint occupation, not the position of this spin. If the crossing
spin is absent, $\mathbf s_a=0$. Reflection identifies the matrices
on the two sides when corresponding bases are used:
\begin{equation}\label{SC:eq:exchange-reflected-half-matrices}
h_a^R=h_a^L=h_a,\qquad
(s_a^\mu)^R=(s_a^\mu)^L=s_a^\mu.
\end{equation}
For left and right resonant-endpoint occupations $a,b\in\{0,1\}$
($0$: empty; $1$: singly occupied), the retained spin Hamiltonian
with one antiferromagnetic exchange bond across the cut is
\begin{equation}\label{SC:eq:exchange-half-H}
H_{ab}^{\mathrm{spin}}
=h_a\otimes I_b+I_a\otimes h_b
+J_c\sum_{\mu=x,y,z}s_a^\mu\otimes s_b^\mu+c_\times I,
\qquad J_c\ge0,
\end{equation}
where $I_a$ is the identity on $\mathcal H_a$. The first two terms
act within the halves. The third couples the spins beside the cut.
For TMI$_3$, $a,b$ are occupations at sites $0,3$, whereas the crossing
bond is $K(\mathbf S_1\cdot\mathbf S_2-1/4)$ between neighboring
sites $1,2$. Thus $J_c=K$ and $c_\times=-K/4$.
Equation~\eqref{SC:eq:exchange-half-H} is an exact decomposition of
the retained effective spin Hamiltonian, whose derivation from the
microscopic model uses the strong-coupling approximation.
The constant $c_\times$ is common to the compared sectors and cancels
from $D_{\rm spin}$. Internal exchange constants are included in
$h_a,h_b$. 

\subsubsection{Energy expectation}
We need a representation of a mixed-system state from which normalized trial states for $00$ and $11$ can be constructed. We write an arbitrary normalized $01$ state in product-$S^z$ bases of its two halves,
\begin{equation}
|\psi_{01}\rangle
=\sum_{i=1}^{d_0}\sum_{j=1}^{d_1}C_{ij}
|i\rangle_0^L\otimes|j\rangle_1^R,
\qquad \operatorname{Tr}(C^\dagger C)=\sum_{ij}|C_{ij}|^2=1.
\end{equation}
Rows of $C$ label left-half states. Columns label right-half states. The matrix can be rectangular and contains arbitrary entanglement. For TMI$_3$, a state in the three-spin $S^z=1/2$ sector has the form
\begin{align}
|\psi_{01}\rangle={}&
\alpha|\downarrow_1\rangle\otimes|\uparrow_2\uparrow_3\rangle
+\beta|\uparrow_1\rangle\otimes|\downarrow_2\uparrow_3\rangle
+\gamma|\uparrow_1\rangle\otimes|\uparrow_2\downarrow_3\rangle.
\end{align}
With left basis $(\uparrow_1,\downarrow_1)$ and right basis $(\uparrow_2\uparrow_3,\uparrow_2\downarrow_3,\downarrow_2\uparrow_3,\downarrow_2\downarrow_3)$, its unrotated coefficient matrix is
\begin{equation}
C=\begin{pmatrix}0&\gamma&\beta&0\\ \alpha&0&0&0\end{pmatrix},
\qquad |\alpha|^2+|\beta|^2+|\gamma|^2=1.
\end{equation}
The general argument does not require this particular total-spin component or a real coefficient matrix.

For arbitrary operators $A,B$ on the two halves, expanding the expectation gives
\begin{align}\label{SC:eq:exchange-expectation-identity}
\langle\psi|A\otimes B|\psi\rangle
&=\sum_{i,j,k,l}C_{ij}^*A_{ik}C_{kl}B_{jl}
=\sum_{j,l}(C^\dagger A C)_{jl}B_{jl}\\
&=\operatorname{Tr}(C^\dagger A C B^{\mathsf T}).
\end{align}
The transpose follows from $\operatorname{Tr}(DB^{\mathsf T})=\sum_{jl}D_{jl}B_{jl}$. It is not initially a Hermitian conjugate. This identity uses neither reflection nor any restriction on entanglement. Applied to Eq.~\eqref{SC:eq:exchange-half-H}, it gives
\begin{align}
\mathcal E_{01}(C)
=\operatorname{Tr}(CC^\dagger h_0)
+\operatorname{Tr}(C^\dagger C h_1^{\mathsf T})+c_\times+J_c\sum_\mu\operatorname{Tr}\left[C^\dagger s_0^\mu C(s_1^\mu)^{\mathsf T}\right].
\end{align}
Here $\mathcal E$ denotes an expectation in a specified state. $E_{01}^{\mathrm{spin}}$ is its minimum over normalized $C$.

The isotropic Heisenberg half-Hamiltonians with real couplings obey $h_a^{\mathsf T}=h_a$ exactly in these bases. Each internal $S_i^xS_j^x$ and $S_i^zS_j^z$ term is real symmetric, while transposing $S_i^yS_j^y$ changes the sign of both factors, leaving their product unchanged. Scalar shifts are unchanged too. We can then remove the transpose on $h_1$. 

\paragraph{Rotation of the right-half basis.}
For a right half of type $a$, let $U_a=\exp(-i\pi S^y_{R,\mathrm{tot}})$ rotate every retained spin in that half by $\pi$ about $y$. The mixed system $01$ uses $U_1$. This is a change of basis for the same state: $|\widetilde j\rangle=U_1|j\rangle$ and $\widetilde C=CU_1^*$. Normalization and energy are unchanged. For a spin-$1/2$, the rotated basis obeys $|\widetilde\uparrow\rangle=|\downarrow\rangle$ and $|\widetilde\downarrow\rangle=-|\uparrow\rangle$. In the TMI$_3$ example the two right spins are both rotated, giving
\begin{equation}
\widetilde C=\begin{pmatrix}0&-\beta&-\gamma&0\\0&0&0&\alpha\end{pmatrix}
\end{equation}
where the columns are ordered in the rotated two-spin basis. For instance, $\beta|\uparrow_1\rangle\otimes|\downarrow_2\uparrow_3\rangle=-\beta|\uparrow_1\rangle\otimes|\widetilde\uparrow_2\widetilde\downarrow_3\rangle$. Since both spins of each internal dot product are rotated, $U_1^\dagger h_1U_1=h_1$ exactly. Only the right spin of a crossing bond is rotated, giving
\begin{equation}
U_1^\dagger s_1^xU_1=-s_1^x,\qquad
U_1^\dagger s_1^yU_1=s_1^y,\qquad
U_1^\dagger s_1^zU_1=-s_1^z.
\end{equation}
In the product-$S^z$ basis, $(s^x)^{\mathsf T}=s^x$, $(s^y)^{\mathsf T}=-s^y$, and $(s^z)^{\mathsf T}=s^z$. Combining the rotation with the transpose in Eq.~\eqref{SC:eq:exchange-expectation-identity} gives a minus sign for every crossing component: for $x,z$ it comes from the rotation, and for $y$ from the transpose. Hence
\begin{align}\label{SC:eq:exchange-energy-C}
\mathcal E_{01}(\widetilde C)
=\operatorname{Tr}(\widetilde C\widetilde C^\dagger h_0)
+\operatorname{Tr}(\widetilde C^\dagger\widetilde C h_1)+c_\times-J_c\sum_\mu\operatorname{Tr}\left[
\widetilde C^\dagger s_0^\mu\widetilde C s_1^\mu\right].
\end{align}

\subsubsection{Reflected trial states}
We now use the coefficient matrix of the $01$ state to construct one trial state for $00$ and one for $11$. The average contribution of the interactions within the two halves will equal that in the original state, leaving only the exchange across the cut to compare. The required coefficient matrices are the positive Hermitian square roots
\begin{equation}\label{SC:eq:exchange-trial-roots}
L=(\widetilde C\widetilde C^\dagger)^{1/2},\qquad
R=(\widetilde C^\dagger\widetilde C)^{1/2}.
\end{equation}
They exist because, for example, $v^\dagger\widetilde C\widetilde C^\dagger v=\|\widetilde C^\dagger v\|^2\ge0$. Their dimensions are $d_0\times d_0$ and $d_1\times d_1$, precisely those of coefficient matrices for $00$ and $11$. Moreover,
\begin{equation}
\operatorname{Tr}(L^\dagger L)=\operatorname{Tr}(L^2)
=\operatorname{Tr}(\widetilde C\widetilde C^\dagger)=1,
\qquad \operatorname{Tr}(R^\dagger R)=1.
\end{equation}
Thus
\begin{equation}
|\phi_{00}\rangle=\sum_{i,i'}L_{ii'}|i\rangle_0^L\otimes|\widetilde{i'}\rangle_0^R,
\qquad
|\phi_{11}\rangle=\sum_{j,j'}R_{jj'}|j\rangle_1^L\otimes|\widetilde{j'}\rangle_1^R
\end{equation}
are normalized trial states. Corresponding reflected bases are used on the two halves, and each right basis has the same spin rotation as above. 

\paragraph{Energy comparison.}
We now calculate the energy expectation values in these trial states. We first evaluate the terms $h_a^L\otimes I_b+I_a\otimes h_b^R$ and then include the exchange across the cut. For the $00$ trial state, Eq.~\eqref{SC:eq:exchange-expectation-identity} gives
\begin{align}
\langle\phi_{00}|h_0^L\otimes I_0+I_0\otimes h_0^R|\phi_{00}\rangle
&=\operatorname{Tr}(LL^\dagger h_0^L)
+\operatorname{Tr}\left[L^\dagger L(h_0^R)^{\mathsf T}\right]\\
&=\operatorname{Tr}(L^2h_0^L)+\operatorname{Tr}(L^2h_0^R)
=2\operatorname{Tr}(L^2h_0).
\end{align}
The second line uses $L=L^\dagger$ and $(h_0^R)^{\mathsf T}=h_0^R$. The last equality uses reflection, $h_0^R=h_0^L=h_0$. The corresponding contribution in $|\phi_{11}\rangle$ is $2\operatorname{Tr}(R^2h_1)$. Including the exchange across the cut, with the same right-half basis rotation as in Eq.~\eqref{SC:eq:exchange-energy-C}, the full trial-state energies are 
\begin{align}\label{SC:eq:exchange-trial-full-energies}
\mathcal E_{00}(L)
&=2\operatorname{Tr}(L^2h_0)+c_\times
-J_c\sum_\mu\operatorname{Tr}(Ls_0^\mu Ls_0^\mu),\\
\mathcal E_{11}(R)
&=2\operatorname{Tr}(R^2h_1)+c_\times
-J_c\sum_\mu\operatorname{Tr}(Rs_1^\mu Rs_1^\mu).
\end{align}
Since $L^2=\widetilde C\widetilde C^\dagger$ and $R^2=\widetilde C^\dagger\widetilde C$,
\begin{equation}\label{SC:eq:exchange-internal-equality}
\operatorname{Tr}(\widetilde C\widetilde C^\dagger h_0)
+\operatorname{Tr}(\widetilde C^\dagger\widetilde C h_1)
=\operatorname{Tr}(L^2h_0)+\operatorname{Tr}(R^2h_1).
\end{equation}
Thus the first two terms of $\mathcal E_{01}(\widetilde C)$ in Eq.~\eqref{SC:eq:exchange-energy-C} equal the average of the corresponding terms in the two trial-state energies. The constant $c_\times$ is also the same. Only the terms proportional to $J_c$ remain to be compared, which is the purpose of the following trace inequality.

\paragraph{Trace inequality.}
We take arbitrary Hermitian matrices $A$ on $\mathcal H_0$ and $B$ on $\mathcal H_1$. We will prove
\begin{equation}\label{SC:eq:exchange-trace-bound}
\operatorname{Tr}(\widetilde C^\dagger A\widetilde C B)
\le\frac12\left[\operatorname{Tr}(LALA)+\operatorname{Tr}(RBRB)\right].
\end{equation}
Each $s_a^\mu$ is Hermitian, including the imaginary $y$ matrix, so this one result will apply separately to all three components.  We use the compact singular-value decomposition
\begin{equation}
\widetilde C=U\Sigma V^\dagger,\qquad
U^\dagger U=V^\dagger V=I_r,\qquad
\Sigma=\mathrm{diag}(\sigma_1,\ldots,\sigma_r),\quad\sigma_i>0.
\end{equation}
Here $r$ is the rank, $U$ has size $d_0\times r$, and $V$ has size $d_1\times r$. They need not be square. Then $\widetilde C\widetilde C^\dagger=U\Sigma^2U^\dagger$ and $\widetilde C^\dagger\widetilde C=V\Sigma^2V^\dagger$, so
\begin{equation}
L=U\Sigma U^\dagger,\qquad R=V\Sigma V^\dagger.
\end{equation}
We introduce two $r\times r$ Hermitian matrices
\begin{equation}
X=\Sigma^{1/2}U^\dagger A U\Sigma^{1/2},\qquad
Y=\Sigma^{1/2}V^\dagger B V\Sigma^{1/2}.
\end{equation}
Substitution and cyclicity of the trace give
\begin{align}
\operatorname{Tr}(\widetilde C^\dagger A\widetilde C B)
&=\operatorname{Tr}(V\Sigma U^\dagger A U\Sigma V^\dagger B)\\
&=\operatorname{Tr}(\Sigma U^\dagger A U\Sigma V^\dagger B V)
=\operatorname{Tr}(XY),\\
\operatorname{Tr}(LALA)
&=\operatorname{Tr}(\Sigma U^\dagger A U\Sigma U^\dagger A U)
=\operatorname{Tr}(X^2),\\
\operatorname{Tr}(RBRB)&=\operatorname{Tr}(Y^2).
\end{align}
Since $X-Y$ is Hermitian,
\begin{align}
0&\le\operatorname{Tr}[(X-Y)^\dagger(X-Y)]
=\operatorname{Tr}[(X-Y)^2]\\
&=\operatorname{Tr}(X^2)+\operatorname{Tr}(Y^2)
-\operatorname{Tr}(XY)-\operatorname{Tr}(YX)\\
&=\operatorname{Tr}(X^2)+\operatorname{Tr}(Y^2)-2\operatorname{Tr}(XY).
\end{align}
The first expression is a sum of squared absolute values of matrix entries, and the last equality uses cyclicity. Rearranging proves Eq.~\eqref{SC:eq:exchange-trace-bound}. Equality holds exactly when $X=Y$. This matrix step is independent of spatial reflection and uses no special spin property beyond Hermiticity of $A,B$.

\paragraph{Variational bound.}
For each component, we insert $A=s_0^\mu$, $B=s_1^\mu$ into Eq.~\eqref{SC:eq:exchange-trace-bound}. Multiplying by $-J_c$ reverses the inequality because $J_c\ge0$. Summing the three components gives
\begin{equation}
-J_c\sum_\mu\operatorname{Tr}(\widetilde C^\dagger s_0^\mu\widetilde C s_1^\mu)
\ge-\frac{J_c}{2}\sum_\mu
\left[\operatorname{Tr}(Ls_0^\mu Ls_0^\mu)
+\operatorname{Tr}(Rs_1^\mu Rs_1^\mu)\right].
\end{equation}
This compares the exchange terms in Eqs.~\eqref{SC:eq:exchange-energy-C} and \eqref{SC:eq:exchange-trial-full-energies}. The terms containing $h_0,h_1$ match by Eq.~\eqref{SC:eq:exchange-internal-equality}, and $c_\times$ is common to all three energies. Adding these terms gives
\begin{equation}\label{SC:eq:exchange-trial-comparison}
\mathcal E_{01}(\widetilde C)
\ge\frac{\mathcal E_{00}(L)+\mathcal E_{11}(R)}2.
\end{equation}
This holds for any normalized state in the $01$ charge configuration. We choose $\widetilde C$ to represent a ground state of $01$. The left side becomes $E_{01}^{\mathrm{spin}}$. The trial states remain normalized, so the variational principle gives $\mathcal E_{00}(L)\ge E_{00}^{\mathrm{spin}}$ and $\mathcal E_{11}(R)\ge E_{11}^{\mathrm{spin}}$. Hence
\begin{equation}
E_{01}^{\mathrm{spin}}
\ge\frac{\mathcal E_{00}(L)+\mathcal E_{11}(R)}2
\ge\frac{E_{00}^{\mathrm{spin}}+E_{11}^{\mathrm{spin}}}2.
\end{equation}
This proves Eq.~\eqref{SC:eq:exchange-energy-inequality}. No step requires equal half-system dimensions, a singlet mixed ground state, or independent spins in either half.

\subsection{Charge-gap closure when spin exchange dominates}
\label{SC:sec:exchange-gapless-proof}
We now combine the preceding two results to show that dominant spin
exchange prevents a bulk charge gap from opening at leading order. Suppose
$D_{\rm spin}=-c_nV\lambda^{p_{\rm s}}+o(V\lambda^{p_{\rm s}})$,
with $c_n>0$, and
\begin{equation}\label{SC:eq:exchange-dominance-conditions}
p_{\rm s}<n,\qquad \|\mathsf T_n\|=\order(V\lambda^n),
\qquad D_{\rm ch}=\order(V\lambda^{2n}).
\end{equation}
Charge transfer and the connected scalar charge correction are then
subleading. Writing $d=-D_{\rm conn}>0$, reflection gives
\begin{equation}\label{SC:eq:gapless-one-sector-above-average}
E_1(0)=\frac{E_0(0)+E_2(0)+d}{2}
>\min\{E_0(0),E_2(0)\}.
\end{equation}
Thus the symmetric word has zero or two endpoint electrons.
Their ordering is fixed by
\begin{equation}\label{SC:eq:gapless-even-sector-ordering}
E_2(U,0)-E_0(U,0)=U_*-U,
\end{equation}
so zero electrons are favored for $U<U_*$ and two for $U>U_*$.
The corrected center $U_*=U_n+\order(t^2/V)$ includes the virtual
and spin energy shifts; the sign of $D_{\rm spin}$ alone does not
select between these sectors at $U_n$.

We next vary $\varphi$ at fixed $U$. Neglecting subleading charge
transfer in Eq.~\eqref{SC:eq:phase-effective-block} gives
\begin{equation}\label{SC:eq:gapless-leading-phase-sectors}
E_0(\varphi)=E_0(0),\qquad
E_1(\varphi)=E_1(0)-|\gamma\varphi|,\qquad
E_2(\varphi)=E_2(0)
\end{equation}
to leading order. The one-electron state crosses the lower of the
other two sectors at
\begin{equation}\label{SC:eq:gapless-general-crossing}
|\varphi_*|=\frac{d+|E_2(0)-E_0(0)|}{2|\gamma|}.
\end{equation}
Near resonance, the numerator is small compared with $V$, while
$|\gamma|=V|\sin(nQ/2)|$ is of order $V$ at fixed $n$.
The crossing occurs at a small phase displacement. In particular, 
at $U=U_*$, $|\varphi_*|\sim\lambda^{p_{\rm s}}$.
The omitted terms shift its position but preserve the change of the
ground-state particle number.

At the crossing, the electron-addition cost vanishes for
$U<U_*$, while the hole-creation cost vanishes for $U>U_*$.
The particle--hole-related region supplies the complementary
zero-cost process [Eq.~\eqref{SC:eq:partner-local-energies}].
Thus electrons and holes can be created at arbitrarily low
energies in different regions of the chain: for irrational
$\tau$, the local phases approach both crossings arbitrarily
closely. Since the bulk charge gap is the sum of the lowest
addition and removal costs, we obtain
\begin{equation}\label{SC:eq:exchange-gapless-charge-gap}
\Delta_c=0
\quad\text{to leading order when spin exchange dominates}.
\end{equation}

\subsection{Polarization parity}
\label{SC:sec:qi-polarization-parity}

Having established the charge-gap criteria, we now determine the polarization of a surviving resonance. We first count the atomic charges in a whole periodic chain and then show that the leading-order charge-transfer mixing preserves the sign of its polarization expectation value. Symmetry and continuity extend that result to the insulating phase. For a surviving MI$_n$/TMI$_n$ phase we have
\begin{equation}\label{SC:eq:qi-polarization-result}
{P=\frac n2\pmod1}
\end{equation}
The existence of a stable charge gap is established separately by the resonance analysis above. The present argument determines the polarization of the surviving MI$_n$/TMI$_n$ phases.

\paragraph{Atomic occupations.}
We take $\tau_c=p/N\to\tau$, with $N$ even and $p,N$ coprime. Then $p$ is odd. We label the sites by $j=0,\ldots,N-1$ and understand all indices mod $N$. This change from the labeling in Sec.~\ref{sec:SUP_MODEL_SYMMETRIES} leaves the half-filled polarization unchanged, by Eq.~\eqref{eq:SUP_Z_translation}. The potential and charge-twist operator are
\begin{equation}\label{SC:eq:qi-resta-polarization}
\varepsilon_j=V\cos(Q_Nj+\phi),\qquad Q_N=\frac{2\pi p}{N},\qquad
Z=\exp\left[\frac{2\pi i}{N}\sum_{j=0}^{N-1}j\,\delta n_j\right],
\qquad \mathcal Z=\langle\Psi|Z|\Psi\rangle.
\end{equation}
The atomic occupation rule of Sec.~\ref{SC:sec:resonant-words} gives
\begin{equation}\label{SC:eq:qi-polarization-atomic-occupations}
n_j^{(0)}=
\begin{cases}
0,&\varepsilon_j>U/2,\\
1,&-U/2<\varepsilon_j<U/2,\\
2,&\varepsilon_j<-U/2.
\end{cases}
\end{equation}
We first choose $\phi$ so that no site lies exactly at either occupation threshold $\varepsilon_j=\pm U/2$. The charge configuration is then unique. There is still an atomic spin degeneracy on the singly occupied sites, but $Z$ acts as the same scalar on every state with this charge configuration.

We set $M=N/2$. The half-ring translation gives
\begin{equation}\label{SC:eq:qi-polarization-complementary-sites}
\varepsilon_{j+M}
=V\cos(Q_Nj+\phi+\pi p)=-\varepsilon_j,
\qquad n_{j+M}^{(0)}=2-n_j^{(0)},\qquad
\delta n_{j+M}^{(0)}=-\delta n_j^{(0)}.
\end{equation}
Every complementary pair thus contains two electrons. It is either $(1,1)$ or an empty--doublon pair, $(0,2)$ or $(2,0)$. The full atomic state has $N_e=N$. We denote the number of empty--doublon pairs by $N_c$. Each such pair contains one empty site and one doublon, so $N_c$ is also the total number of doublons, and the number of singly occupied sites is $N_{\mathrm s}=N-2N_c$. This number is even. A spin singlet can be chosen in the atomic spin manifold, and its charge polarization is the same as that of any other spin state in that manifold.

\paragraph{Atomic polarization.}
We pair the terms at $j$ and $j+M$ in the position sum. Equation~\eqref{SC:eq:qi-polarization-complementary-sites} gives
\begin{align}\label{SC:eq:qi-polarization-background}
X_\delta^{(0)}
&=\sum_{j=0}^{M-1}\left[j\,\delta n_j^{(0)}+(j+M)\delta n_{j+M}^{(0)}\right]
=-M\sum_{j=0}^{M-1}\delta n_j^{(0)},\\
\mathcal Z_{\mathrm{at}}
&=\exp\left[-i\pi\sum_{j=0}^{M-1}\delta n_j^{(0)}\right]
=(-1)^{\sum_{j=0}^{M-1}\delta n_j^{(0)}}.
\end{align}
For a $(1,1)$ pair, $\delta n_j^{(0)}=0$. For an empty--doublon pair it is $+1$ or $-1$, which have the same parity. Consequently
\begin{equation}\label{SC:eq:qi-polarization-atomic-count}
\sum_{j=0}^{M-1}\delta n_j^{(0)}\equiv N_c\pmod2,
\qquad {\mathcal Z_{\mathrm{at}}=(-1)^{N_c},\qquad
P_{\mathrm{at}}=\frac{N_c}{2}\pmod1.}
\end{equation}
Equivalently, a frozen empty site at $j$ and its complementary doublon at $j+M$ contribute the following factor to $\mathcal Z_{\rm at}$:
\begin{equation}
e^{-2\pi ij/N}e^{2\pi i(j+M)/N}=-1.
\end{equation}
A complementary pair of singly occupied sites contributes $+1$. The count $N_c$ includes all empty--doublon pairs on the ring, including sites arbitrarily close to an occupation threshold.

For $U>2V$, all sites are singly occupied, giving $N_c=0$ and the atomic MI value $P=0$. We now count $N_c$ on the order-$n$ resonance ray inside $0<U<2V$.

\begin{figure}[tbp]
\centering
\includegraphics[width=0.6\linewidth]{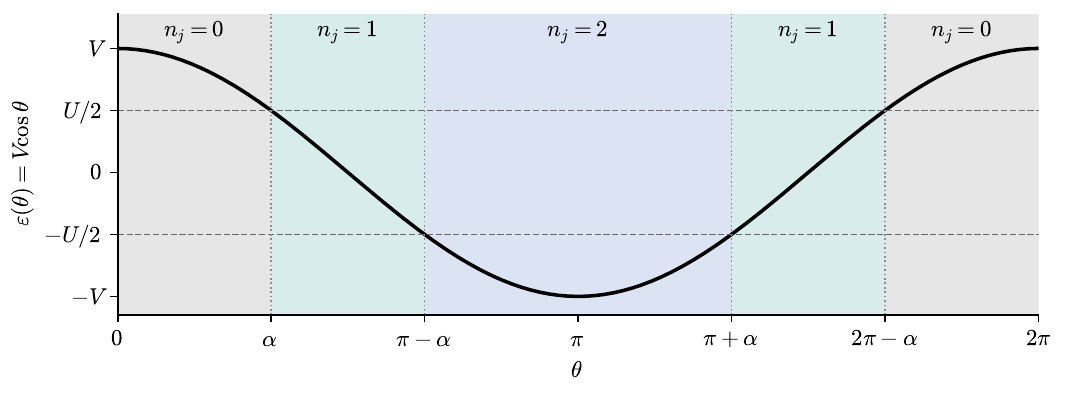}
\caption{Atomic occupation as a function of the potential phase $\theta$, with $\alpha=\arccos(U/2V)$. The empty intervals have total width $2\alpha$, the doublon interval $(\pi-\alpha,\pi+\alpha)$ has the same width, and the remaining sites are singly occupied. The choice $U/(2V)=1/2$ is illustrative. The half-ring translation sends $\theta$ to $\theta+\pi$ and exchanges empty sites with doublons.}
\label{SC:fig:atomic-occupation-intervals}
\end{figure}

\paragraph{Doublon count.}
We keep $n$ fixed, take $N>2n$, and evaluate the atomic state at the commensurately matched ratio
\begin{equation}\label{SC:eq:qi-polarization-matched-ray}
U=U_n(N)=2V\left|\cos\frac{\pi np}{N}\right|.
\end{equation}
To count the doublons, introduce the integer
\begin{equation}\label{SC:eq:qi-polarization-integer-distance}
r_n^{(N)}=\min_{\ell\in\mathbb Z}|np-\ell N|.
\end{equation}
This is an integer distance in the commensurate phase grid, not a second resonance separation. Coprimality and $0<n<N/2$ imply $0<r_n^{(N)}<N/2$: $r_n^{(N)}=0$ would require $n$ to be a multiple of $N$, while $r_n^{(N)}=N/2$ would require $n=N/2$ mod $N$. We write $np=\ell_nN+\sigma_n r_n^{(N)}$, with $\sigma_n=\pm1$. Then
\begin{equation}
\left|\cos\frac{\pi np}{N}\right|
=\left|(-1)^{\ell_n}\cos\frac{\pi\sigma_n r_n^{(N)}}{N}\right|
=\cos\frac{\pi r_n^{(N)}}{N}.
\end{equation}
The last cosine is positive because $r_n^{(N)}<N/2$. We define
\begin{equation}
\alpha_n=\arccos\frac{U_n(N)}{2V}
=\frac{\pi r_n^{(N)}}{N}.
\end{equation}
A doublon occurs precisely when
\begin{equation}
\cos\theta_j<-\cos\alpha_n,
\qquad \theta_j=Q_Nj+\phi\pmod{2\pi},
\end{equation}
namely when $\theta_j$ lies in the open interval $(\pi-\alpha_n,\pi+\alpha_n)$, of angular width $2\alpha_n$. The occupation intervals are illustrated in Fig.~\ref{SC:fig:atomic-occupation-intervals}.

Because $p,N$ are coprime, multiplying the site index $j$ by $p$ mod $N$ permutes the residues. This only reorders the phases for counting. It does not reorder the physical sites in $Z$. The set of potential phases is exactly
\begin{equation}
\{\theta_j:j=0,\ldots,N-1\}
=\left\{\phi+\frac{2\pi k}{N}\pmod{2\pi}:k=0,\ldots,N-1\right\}.
\end{equation}
It is a uniformly spaced grid, independently of how those phases are ordered along the chain. Dividing the doublon interval by the grid spacing $2\pi/N$ gives an interval of length
\begin{equation}
\frac{2\alpha_n}{2\pi/N}=r_n^{(N)}.
\end{equation}
An interval spanning an integer $r_n^{(N)}$ grid spacings contains exactly $r_n^{(N)}$ points when neither endpoint lies on the grid. Periodic wrapping does not change the count. We have thus obtained the exact full-ring result
\begin{equation}\label{SC:eq:qi-polarization-charge-count-ray}
{N_c=r_n^{(N)},\qquad N_{\mathrm s}=N-2r_n^{(N)}}
\end{equation}
for every generic $\phi$ at the matched ratio~\eqref{SC:eq:qi-polarization-matched-ray}.

It remains to determine the parity of this count. Reducing $np=\ell_nN+\sigma_n r_n^{(N)}$ mod $2$, the term $\ell_nN$ vanishes because $N$ is even, the sign $\sigma_n$ is immaterial mod $2$, and $p$ can be replaced by one because it is odd. Hence
\begin{equation}\label{SC:eq:qi-polarization-sign}
r_n^{(N)}\equiv np\equiv n\pmod2,
\qquad {\mathcal Z_{\mathrm{at}}=(-1)^n,\qquad
P_{\mathrm{at}}=\frac n2\pmod1.}
\end{equation}

\paragraph{Polarization under resonant charge mixing.}
For fixed $n$ and $t/V\ll1$, we include the leading-order charge mixing within each near-resonant word of a surviving MI$_n$/TMI$_n$ phase, treating the spatially separated words independently and retaining the atomic charges elsewhere.

We denote the upper-threshold word by $A=(a,b)$, with $b=a+n$, and its complementary lower-threshold word by $B=(a+M,b+M)$. The interiors of the words are included in the effective Hamiltonian. We display only their endpoint charges below. An atomic configuration with
$\varepsilon_a<U/2<\varepsilon_b$ has
\begin{equation}\label{SC:eq:qi-polarization-atomic-cluster}
(10)_A(12)_B
\quad\longleftrightarrow\quad
(n_a,n_b,n_{a+M},n_{b+M})=(1,0,1,2).
\end{equation}
Here $(10)_A$ labels the occupations of $a,b$, whereas $(12)_B$ labels those of $a+M,b+M$. There are four endpoint electrons, but only one doublon. Regrouping these sites into the complementary pairs used in the atomic count gives $(1,1)$ on $(a,a+M)$ and $(0,2)$ on $(b,b+M)$. The empty site at $b$ and doublon at $b+M$ contribute $-b+(b+M)=M=N/2$ to $X_\delta$, while the singly occupied endpoints contribute zero. Their contribution to $\mathcal Z_{\rm at}$ is $e^{2\pi iM/N}=-1$, consistently with Eq.~\eqref{SC:eq:qi-polarization-atomic-count}.

Hopping allows the electron in $A$ and the extra electron in $B$ to move between their respective endpoints. The retained endpoint sector contains
\begin{equation}\label{SC:eq:qi-polarization-four-configurations}
\begin{gathered}
C_1=(10)_A(12)_B,\qquad C_2=(01)_A(12)_B,\\
C_3=(10)_A(21)_B,\qquad C_4=(01)_A(21)_B.
\end{gathered}
\end{equation}
All four configurations have four electrons, one doublon and one empty site. They are allowed basis configurations, not four simultaneously occupied atomic ground states. At the generic atomic point just specified, $C_1$ is the minimizing configuration. If $\delta=\varepsilon_b-\varepsilon_a>0$, their atomic endpoint energies relative to $C_1$ are $0,\delta,\delta,2\delta$. For the opposite detuning, $C_4$ is the atomic reference. At exact resonance these endpoint choices are degenerate before hopping is included.

We set $k_Z=2\pi/N$. Only the empty and doubly occupied endpoints contribute to the background-subtracted twist. For each configuration its factor is $\exp[ik_Z(x_{\rm doublon}-x_{\rm empty})]$, giving
\begin{equation}\label{SC:eq:qi-polarization-cluster-eigenvalues}
\begin{array}{ccl}
C_1:&e^{ik_Z[(b+M)-b]}&=-1,\\
C_2:&e^{ik_Z[(b+M)-a]}&=-e^{ik_Zn},\\
C_3:&e^{ik_Z[(a+M)-b]}&=-e^{-ik_Zn},\\
C_4:&e^{ik_Z[(a+M)-a]}&=-1.
\end{array}
\end{equation}
The extra phases in $C_2,C_3$ arise because the empty site and doublon are displaced from their atomic half-ring separation by $\pm n$. Thus the number of doublons alone does not determine the twist of an arbitrary hopping-generated configuration. We must average these factors in the mixed state.

Denoting the probability of $C_\ell$ by $p_\ell$, summed over its spin states, we have
\begin{equation}\label{SC:eq:qi-polarization-cluster-average}
\mathcal Z_{AB}=-\left[p_1+p_4+p_2e^{ik_Zn}+p_3e^{-ik_Zn}\right],
\qquad \sum_{\ell=1}^4p_\ell=1.
\end{equation}
The particle--hole/half-translation symmetry of Sec.~\ref{sec:SUP_MODEL_SYMMETRIES} acts on the occupations as
\begin{equation}
(n_a,n_b,n_{a+M},n_{b+M})
\longmapsto
(2-n_{a+M},2-n_{b+M},2-n_a,2-n_b).
\end{equation}
It exchanges $C_2$ and $C_3$, while leaving the charge patterns $C_1$ and $C_4$ separately fixed. In a symmetry-preserving state, $p_2=p_3=q$. Therefore
\begin{equation}\label{SC:eq:qi-polarization-pair}
\mathcal Z_{AB}=-F_{AB},\qquad
F_{AB}=1-2q\left[1-\cos\frac{2\pi n}{N}\right].
\end{equation}
Since $0\le2q\le1$, for $N>4n$ we have
\begin{equation}\label{SC:eq:qi-polarization-pair-positive}
0<\cos\frac{2\pi n}{N}\le F_{AB}\le1.
\end{equation}
This proves the needed statement: resonant mixing changes the magnitude of the complementary pair's contribution, but preserves its atomic negative sign. The result allows arbitrary detuning and joint probabilities within this four-endpoint sector. 

\paragraph{Full-ring polarization.}
We collect each active order-$n$ word with its complementary partner. We use $N_r$ for the number of these four-endpoint clusters and $N_f$ for the atomic doublons on all remaining sites, including the fixed interior charges of the words. Each active cluster contains exactly one atomic-reference doublon, as shown explicitly in Eq.~\eqref{SC:eq:qi-polarization-atomic-cluster}. Every atomic doublon is counted once:
\begin{equation}\label{SC:eq:qi-polarization-object-count}
N_f+N_r=N_c^{\rm at}=r_n^{(N)}.
\end{equation}
The remaining charges contribute $(-1)^{N_f}$. Using $\mathcal Z_\alpha=-F_\alpha$ for each active cluster, the full-ring expectation in the leading-order independent-cluster description is
\begin{equation}\label{SC:eq:qi-polarization-full-blocks}
\mathcal Z_{\rm lead}
=(-1)^{N_f}\prod_{\alpha=1}^{N_r}\mathcal Z_\alpha
=(-1)^{N_f+N_r}\prod_{\alpha=1}^{N_r}F_\alpha
=(-1)^n\prod_{\alpha=1}^{N_r}F_\alpha,
\qquad F_\alpha>0.
\end{equation}
All almost-resonant words of order $n$ are included, with their own mixing probabilities.  For fixed-order local blocks, $1-F_\alpha=\order(N^{-2})$. An extensive number of such blocks gives $\log|\mathcal Z_{\rm lead}|=\order(N^{-1})$. Their number does not change the sign or drive the leading-order expectation value to zero. We then obtain
\begin{equation}
{\operatorname{sgn}\mathcal Z_{\rm lead}=(-1)^n,\qquad
P_{\rm lead}=\frac n2\pmod1.}
\end{equation}

\subsection{Special resonance orders}
\label{SC:sec:special-hierarchy}
We now turn to the MI$_n$/TMI$_n$ phases near the resonances in Eq.~\eqref{SC:eq:overview-resonance-ray}. Among them, the orders $1,4,17,72,\ldots$ reach successively smaller $U/V$ with the lowest possible charge-transfer order. We derive this sequence and show that its words have no interior spins. This removes the competing interior exchange, and we check that exterior spins do not defeat leading-order charge transfer either.

\subsubsection{Smallest resonance slopes}
Since $u_n=2|\cos(\pi n\tau)|$, a small slope requires $n\tau$ close to a half-integer. With $\omega=\tau^{-3}=\sqrt5-2$ and $2\tau=3+\omega$, the mismatch and slope are
\begin{equation}
\eta_n=\min_{p\in\mathbb Z,\ n+p\ {\rm odd}}|n\omega-p|,
\qquad u_n=2\sin(\pi\eta_n/2).
\label{SC:eq:hierarchy-parity-mismatch}
\end{equation}
The parity condition ensures that $3n+p$ is the odd integer approximating $2n\tau$. The continued fraction $\omega=1/(4+1/(4+\cdots))$ has successive convergent denominators
\begin{equation}
n_0^\star=0,\qquad n_j^\star=\frac{F_{3j}}2
=1,4,17,72,305,\ldots,
\qquad n_{j+1}^\star=4n_j^\star+n_{j-1}^\star,
\label{SC:eq:hierarchy-special-orders}
\end{equation}
where $F_0=0,F_1=1$ and $F_{k+1}=F_k+F_{k-1}$. The corresponding numerator is $n_{j-1}^\star$. Adjacent denominators have opposite parity, so these approximants satisfy the required constraint. Their signed errors obey
\begin{equation}
e_j^\star=n_j^\star\omega-n_{j-1}^\star
=(-1)^{j+1}\omega^j,
\qquad e_{j+1}^\star=-\omega e_j^\star.
\label{SC:eq:hierarchy-signed-error}
\end{equation}
The best-approximation property excludes $|n\omega-p|<|e_j^\star|$ for every $0<n<n_{j+1}^\star$. Hence these are precisely the orders giving successive new minima of the slope,
\begin{equation}
{u_j^\star=2\sin(\pi\omega^j/2).}
\label{SC:eq:hierarchy-special-slopes}
\end{equation}
Any nonspecial order has an earlier special order with both a smaller slope and fewer charge-transfer steps.

\subsubsection{Interior and exterior spins}
At $n=n_j^\star$, the symmetric potential gives
\begin{equation}
\frac{|\varepsilon_\ell|}{V}
=\left|\sin\left[\pi\left(\ell\omega-\frac{e_j^\star}{2}\right)\right]\right|,
\qquad x_n=\sin(\pi|e_j^\star|/2).
\end{equation}
The occupation rule $|\varepsilon_\ell|<Vx_n$ requires an integer $m$ such that
\begin{equation}
0<\frac{\ell\omega-m}{e_j^\star}<1.
\label{SC:eq:hierarchy-spin-interval}
\end{equation}
In either sign of $e_j^\star$, this implies $|\ell\omega-m|<|e_j^\star|$. Best approximation excludes it for $0<\ell<n_j^\star$. Thus every interior site is empty or doubly occupied, and none carries a spin.

The same test locates the nearest exterior spins. At $\ell=-n_{j+1}^\star$, the error is $-e_{j+1}^\star=\omega e_j^\star$, inside the required interval. At $\ell=n_j^\star+n_{j+1}^\star$, it is $(1-\omega)e_j^\star$, also inside. A closer exterior site would give an approximation with denominator below $n_{j+1}^\star$ and error smaller than $|e_j^\star|$. Therefore
\begin{equation}
\ell_L=-n_{j+1}^\star,\qquad
\ell_R=n_j^\star+n_{j+1}^\star.
\label{SC:eq:hierarchy-exterior-spins}
\end{equation}
For MI$_4$ these sites are $-17,21$, and for TMI$_{17}$ they are $-72,89$. Their exchange with the endpoints starts at order $2n_{j+1}^\star$, later than order-$n_j^\star$ charge transfer. With no interior spins, the first endpoint exchange or connected scalar return requires at least $2n_j^\star$ hopping processes.

\subsection{Resonant words and surviving MI$_n$/TMI$_n$ phases}
\label{SC:sec:consolidated-current}
We now collect the resonant words through $n=17$ and the lowest nonzero perturbative orders that decide whether they produce an MI or TMI phase. Table~\ref{SC:tab:words-environments} gives the core occupations at the upper threshold. The environments enter the spin calculation and are specified for the explicit examples below.

\begin{table}[tbp]
\centering
\small
\begin{tabular}{cl}
\toprule
$n$ & Core word on sites $0,\ldots,n$\\\midrule
1 & $\star\,\star$ \\
2 & $\star\,2\,\star$ \\
3 & $\star\,1\,1\,\star$ \\
4 & $\star\,2\,0\,2\,\star$ \\
5 & $\star\,1\,1\,1\,1\,\star$ \\
6 & $\star\,1\,2\,0\,2\,1\,\star$ \\
7 & $\star\,2\,0\,1\,1\,0\,2\,\star$ \\
8 & $\star\,1\,1\,1\,2\,1\,1\,1\,\star$ \\
9 & $\star\,0\,2\,0\,2\,2\,0\,2\,0\,\star$ \\
10 & $\star\,2\,1\,1\,1\,0\,1\,1\,1\,2\,\star$ \\
11 & $\star\,1\,1\,0\,2\,1\,1\,2\,0\,1\,1\,\star$ \\
12 & $\star\,2\,0\,2\,1\,0\,2\,0\,1\,2\,0\,2\,\star$ \\
13 & $\star\,1\,1\,1\,1\,1\,1\,1\,1\,1\,1\,1\,1\,\star$ \\
14 & $\star\,1\,2\,0\,2\,1\,0\,2\,0\,1\,2\,0\,2\,1\,\star$ \\
15 & $\star\,2\,0\,1\,1\,0\,2\,1\,1\,2\,0\,1\,1\,0\,2\,\star$ \\
16 & $\star\,1\,1\,1\,2\,1\,1\,1\,0\,1\,1\,1\,2\,1\,1\,1\,\star$ \\
17 & $\star\,0\,2\,0\,2\,2\,0\,2\,0\,0\,2\,0\,2\,2\,0\,2\,0\,\star$ \\
\bottomrule
\end{tabular}
\caption{Atomic resonant words through $n=17$, at $U=U_n$ and the reflection-symmetric local phase. Stars denote degenerate endpoint occupations 0 and 1. Each interior 1 carries a spin, while 0 and 2 denote an empty site and a doublon.}
\label{SC:tab:words-environments}
\end{table}

Charge transfer first appears at order $V\lambda^n$, with $\lambda=t/V$. The connected spin energy is nonpositive and can occur at a lower order. Table~\ref{SC:tab:current-local-widths} compares the two contributions. A lower spin power excludes the MI or TMI phase by the gap-closure argument of Sec.~\ref{SC:sec:exchange-gapless-proof}. The surviving resonances through $n=17$ are $n=1,2,4,6,7,9,15,17$.

\begin{table}[tbp]
\centering
\small
\begin{tabular}{ccclc}
\toprule
$n$ & $|T_n|/V$ & $D_{\rm spin}/V$ & Dominant contribution & MI$_n$/TMI$_n$ survives\\\midrule
1 & $\lambda$ & $-\lambda^{2}$ & Charge transfer & Yes\\
2 & $\lambda^{2}$ & $-\lambda^{4}$ & Charge transfer & Yes\\
3 & $\lambda^{3}$ & $-\lambda^{2}$ & Spin exchange & No\\
4 & $\lambda^{4}$ & $-\lambda^{8}$ & Charge transfer & Yes\\
5 & $\lambda^{5}$ & $-\lambda^{2}$ & Spin exchange & No\\
6 & $\lambda^{6}$ & $-\lambda^{8}$ & Charge transfer & Yes\\
7 & $\lambda^{7}$ & $-\lambda^{14}$ & Charge transfer & Yes\\
8 & $\lambda^{8}$ & $-\lambda^{4}$ & Spin exchange & No\\
9 & $\lambda^{9}$ & $\order(\lambda^{18})$ & Charge transfer & Yes\\
10 & $\lambda^{10}$ & $-\lambda^{4}$ & Spin exchange & No\\
11 & $\lambda^{11}$ & $-\lambda^{10}$ & Spin exchange & No\\
12 & $\lambda^{12}$ & $-\lambda^{8}$ & Spin exchange & No\\
13 & $\lambda^{13}$ & $-\lambda^{2}$ & Spin exchange & No\\
14 & $\lambda^{14}$ & $-\lambda^{8}$ & Spin exchange & No\\
15 & $\lambda^{15}$ & $o(\lambda^{15})$ & Charge transfer & Yes\\
16 & $\lambda^{16}$ & $-\lambda^{4}$ & Spin exchange & No\\
17 & $\lambda^{17}$ & $-\lambda^{34}$ & Charge transfer & Yes\\
\bottomrule
\end{tabular}
\caption{Orders in $\lambda=t/V$ of the charge-transfer amplitudes and connected spin energies. Numerical prefactors are omitted; the $n=9,15$ spin entries specify asymptotic bounds.}
\label{SC:tab:current-local-widths}
\end{table}
\FloatBarrier

\subsection{Detailed calculations}
\label{SC:sec:detailed-calculations}
We illustrate the competition between charge order and exchange explicitly for  TMI$_1$, MI$_2$ and TMI$_3$. They show direct charge transfer, charge transfer coupled to the exterior spins, and exchange-induced gap closure, respectively.

\subsubsection{\textup{TMI}$_1$}
\label{SC:sec:qi1-power}
The resonant word and nearby environment are
\begin{equation}
\displaystyle \underbrace{0\,1\,2\,0\,2}_{-5,\ldots,-1}\;\big|\;\underbrace{\star\,\star}_{0,1}\;\big|\;\underbrace{2\,0\,2\,1\,0}_{2,\ldots,6}
\end{equation}

TMI$_1$ is created through the  simplest charge-transfer mechanism, between nearest-neighbor sites. The two neighboring endpoints have potential $Vx_1$ at the symmetric phase, where $x_1=|\cos(\pi\tau)|$ and $U_1=2Vx_1$. For a fixed spin, their one-electron Hamiltonian and ground state are
\begin{equation}
H_1=(Vx_1-U/2)I+\begin{pmatrix}0&-t\\-t&0\end{pmatrix},
\qquad |\psi_\sigma\rangle=\frac{|\sigma,0\rangle+|0,\sigma\rangle}{\sqrt2}.
\end{equation}
Charge transfer lowers the one-electron energy by $t$. For two endpoint electrons, the singlet mixes with the symmetric doublon--hole configuration. Subtracting the common energy $2Vx_1-U$, its matrix and lower eigenvalue are
\begin{equation}
\begin{pmatrix}0&-2t\\-2t&U\end{pmatrix},\qquad
e_S=\frac{U-\sqrt{U^2+16t^2}}2=-\frac{4t^2}{U}+\order(t^4/U^3).
\end{equation}
Thus $E_0=0$, $E_1=Vx_1-U/2-t$ and $E_2=2Vx_1-U+e_S$ for the isolated pair, giving
\begin{equation}
\Delta_{\rm loc}=2t+e_S=2t-\frac{4t^2}{U}+\cdots.
\end{equation}
The nearest exterior spins are four sites from the endpoints and do not modify the order-$t^2/V$ correction to $\Delta_{\rm loc}$. 
The neighboring doublons contribute separate endpoint shifts. Including them gives $U_1^*/V\simeq0.725+0.377\lambda^2$. 

\paragraph{A different two-site resonance.}
A doublon--hole configuration can also become degenerate with $(1,1)$ when neighboring potentials are $+U/2,-U/2$. The leading-order two-electron ground state is then $(|s\rangle+|0,2\rangle)/\sqrt2$, with an energy lowering of $\sqrt2t$. This occurs at $U=2V|\sin(\pi\tau)|$. For a local phase displacement $\delta\varphi$ from this configuration, the mean potential changes linearly while the potential difference changes quadratically. To leading order the charge costs are
\begin{equation}
\delta_{\rm h}=\sqrt2t+V\cos(\pi\tau)\delta\varphi,\qquad
\delta_{\rm e}=\sqrt2t-V\cos(\pi\tau)\delta\varphi.
\end{equation}
Here the first site has the higher potential and $|s\rangle=(|\uparrow,\downarrow\rangle-|\downarrow,\uparrow\rangle)/\sqrt2$. One cost reaches zero at either sign of $\delta\varphi$ of order $t/V$. Thus this local avoided crossing does not open an additional bulk gap. 

\subsubsection{\textup{MI}$_{2}$}
The resonant word and nearby environment are
\begin{equation}
\displaystyle \underbrace{0\,1\,1}_{-3,\ldots,-1}\;\big|\;\underbrace{\star\,2\,\star}_{0,\ldots,2}\;\big|\;\underbrace{1\,1\,0}_{3,\ldots,5}
\end{equation}

\paragraph{Charge configurations}
For MI$_2$, charge transfer and the nearby spin exchanges both start at order $t^2/V$. The core illustrates the charge process, but its coefficient cannot be used before the exterior spin problem has been included. We first evaluate the isolated core, then construct the complete leading-order spin--transfer Hamiltonian.

For $n=2$ we choose $s_2=-1$ in Eq.~\eqref{SC:eq:res-phase}, set $x=-\cos(2\pi\tau)>0$, and obtain
\begin{equation}
(\eps_0,\eps_1,\eps_2)=V(x,-1,x),\qquad U=2Vx.
\end{equation}
For the seven-site neighborhood, we define $c=-\cos(4\pi\tau)$ and $b=-\cos(6\pi\tau)$. The potentials are
\begin{equation}
(\eps_{-2},\dots,\eps_4)=V(b,c,x,-1,x,c,b).
\end{equation}
The nearest sites beyond this range are empty at the chosen atomic resonance. The retained core states are $\ket{0,2,0}$ ($N_\star=0$), $\ket{L,\sigma}=\ket{\sigma,2,0}$ and $\ket{R,\sigma}=\ket{0,2,\sigma}$ ($N_\star=1$), and $\ket{\sigma,2,\sigma'}$ ($N_\star=2$). 

\paragraph{Virtual excitation energies}
The second-order energy corrections depend on whether the neighboring threshold site is empty or occupied. For hopping from the central doublon to an empty endpoint, $2-0\to1-1$, Eq.~\eqref{SC:eq:general-denominator} gives
\begin{equation}
\Delta_-=\eps_0-\eps_1-U=Vx+V-2Vx=V(1-x).
\end{equation}
For $2-1\to1-2$ when an endpoint is occupied,
\begin{equation}
\Delta_+=\eps_0-\eps_1=V(1+x).
\end{equation}
For a neighboring exterior spin hopping into empty $\star$: $\Delta_{10}=V(x-c)$. For a surrounding $(1,1)$ bond, the excitation energies are $U\pm V(b-c)$. The smallest excitation energy is $V(1-x)$, so the expansion requires $t\ll V(1-x)$, which is satisfied in the $t \ll V$ limit we are studying.

\paragraph{Core contribution}
Using these denominators, we first calculate the three endpoint-sector energies for the core alone. For $N_\star=0$, hopping from the central doublon to either empty endpoint is possible for either spin orientation, giving four intermediate states:
\begin{equation}e_0^{\rm core}=-4t^2/\Delta_- .\end{equation}
For a fixed $\ket{L,\sigma}$, either electron of the central doublon can undergo hopping to the right empty endpoint ($-2t^2/\Delta_-$), while only the central electron with the opposite spin can undergo hopping to the occupied left endpoint ($-t^2/\Delta_+$). The off-diagonal transfer $\ket{L,\sigma}\leftrightarrow\ket{R,\sigma}$ is a second-order hopping process with $|T_2|=t^2/\Delta_-$, so
\begin{equation}
e_1^{\rm core}=-\frac{2t^2}{\Delta_-}-\frac{t^2}{\Delta_+}-|T_2|
=-\frac{3t^2}{\Delta_-}-\frac{t^2}{\Delta_+}.
\end{equation}
For both endpoints singly occupied, hopping from the central doublon to each endpoint is possible for one spin orientation, giving
\begin{equation}e_2^{\rm core}=-2t^2/\Delta_+ .\end{equation}
Using Eq.~\eqref{SC:eq:width}, the core estimate of the MI$_2$ interval width in $U$ is
\begin{align}
e_0^{\rm core}+e_2^{\rm core}-2e_1^{\rm core}
&=-\frac{4t^2}{\Delta_-}-\frac{2t^2}{\Delta_+}+\frac{6t^2}{\Delta_-}+\frac{2t^2}{\Delta_+}=\frac{2t^2}{\Delta_-},\\
W_2^{\rm core}&=\frac{4t^2}{V(1-x)}>0.\label{SC:eq:qi2-core-width}
\end{align}
The scalar shifts cancel by the additivity established in Eq.~\eqref{SC:eq:scalar-endpoint-additivity}. To determine the coefficient of the MI$_2$ width $W_2$ in Eq.~\eqref{SC:eq:width}, we must now include the exterior spin states, whose exchange scale is also $t^2/V$.

\paragraph{Exterior spins}
The diagonal spin energies cancel from $D_{\rm spin}$ at order $t^2/V$, as shown below. However, exchange modifies the energy lowering $E_{10}-E_1$ produced by charge transfer [Eq.~\eqref{SC:eq:connected}], and hence the coefficient of the leading-order MI$_2$ width $W_2$ in $U$ [Eq.~\eqref{SC:eq:width}]. When a $\star$ site is empty, virtual hopping on the adjacent $1-0$ bond gives $-t^2/[V(x-c)]$. When it is occupied, the $1-1$ bond supports
\begin{equation}
J_a=\frac{4t^2U}{U^2-V^2(x-c)^2},\qquad
J_b=\frac{4t^2U}{U^2-V^2(b-c)^2}
\end{equation}
on the endpoint--nearest-spin and two-exterior-spin bonds, respectively. Both are $\order(t^2/V)$. The $N_\star=0$ spin system has two independent dimers of strength $J_b$. $N_\star=1$ has a dimer on one side and a three-spin chain $J_a,J_b$ on the other. $N_\star=2$ has two such three-spin chains. Charge transfer changes which side contains the trimer. Since $J_a,J_b$ and $T_2$ are all of order $t^2/V$, we obtain $E_1$ by diagonalizing their combined Hamiltonian, Eq.~\eqref{SC:eq:local-one-electron-block}, with all these spin states retained.

For an empty endpoint the exterior hopping shift is $-t^2/[V(x-c)]$. On an occupied endpoint, the Heisenberg term is $J_a(\bm S_\star\cdot\bm S_{\rm ext}-1/4)$. The isolated exterior dimer energy is $e_{\rm pair}=-J_b$, while the three-spin doublet energy for adjacent exchanges $J_a,J_b$ is
\begin{equation}
e_{\rm trimer}(J_a,J_b)=-\frac{J_a+J_b}{2}-\frac12\sqrt{J_a^2-J_aJ_b+J_b^2}.
\end{equation}
Including the scalar shifts and exterior spin clusters gives the corrected resonance center and leading-order MI$_2$ width in $U$ [Eq.~\eqref{SC:eq:width}]:
\begin{equation}\label{SC:eq:qi2-center-width}
U_2^*/V\simeq1.475+12.058(t/V)^2+\cdots,\qquad
W_2\simeq13.406t^2/V+\cdots.
\end{equation}

\paragraph{Connected exchange}
\label{SC:sec:qi2-spin-power}
Without charge transfer, the order-$t^2/V$ spin energies
are additive between the two sides, so
\begin{equation}
D_{\rm spin}^{(2)}
=2e_{\rm pair}+2e_{\rm trimer}
-2(e_{\rm pair}+e_{\rm trimer})=0.
\end{equation}
The first connected spin contribution arises at order
$t^4/V^3$: when both endpoints are singly occupied,
virtual hopping through the central doubly occupied
site generates antiferromagnetic exchange between
their spins. This binds the two trimer ground-state
doublets and lowers $E_{11}^{\rm spin}$, giving
\begin{equation}\label{SC:eq:qi2-connected-power}
D_{\rm spin}\sim-c_2V\lambda^4,\qquad
c_2>0,\qquad p_{\rm s}=4>2.
\end{equation}
Couplings to the next exterior spin pairs start at
order $t^6/V^5$ and do not affect this fourth-order result.

\subsubsection{\textup{TMI}$_{3}$}
\label{SC:sec:qi3-core}
The resonant word and nearby environment are
\begin{equation}
\displaystyle \underbrace{1\,1\,2}_{-3,\ldots,-1}\;\big|\;\underbrace{\star\,1\,1\,\star}_{0,\ldots,3}\;\big|\;\underbrace{2\,1\,1}_{4,\ldots,6}
\end{equation}

\paragraph{Exchange couplings}
The $n=3$ resonance provides the simplest explicit example in which exchange dominates charge transfer. We calculate its spin energies and then follow the change of the ground-state charge configuration with phase. We set $x=-\cos(3\pi\tau)>0$ and $a=\cos(\pi\tau)>0$. Then
\begin{equation}
(\eps_0,\eps_1,\eps_2,\eps_3)=V(x,-a,-a,x),\quad U=2Vx,\quad 0<a<x.
\end{equation}
The central sites are singly occupied. We define $K=J_{12}$ and $J=J_{01}=J_{23}$. Equation \eqref{SC:eq:exchange} gives
\begin{equation}
K=\frac{4t^2}{U}=\frac{2t^2}{Vx},\qquad
J=\frac{4t^2}{U}\frac1{1-[(x+a)/(2x)]^2}.
\end{equation}
Because $0<(x+a)/(2x)<1$, $J>K>0$. The minimum outer-bond charge cost is $U-V(x+a)=V(x-a)>0$. 

\paragraph{Spin ground states in the three charge sectors}
We first calculate the  spin ground state of the core resonant word, before including charge transfer. We write $r=N_\star$ for the number of electrons on the two threshold sites. The core then contains $r+2$ electrons. The spin Hamiltonian on its occupied bonds is
\begin{equation}
H_{\rm s}=\sum_{\langle ij\rangle}J_{ij}
\left(\bm S_i\cdot\bm S_j-\frac14\right).
\label{SC:eq:qi3-spin-H}
\end{equation}
The scalar virtual-hopping shifts are included separately when we compare the charge sectors below.

We use the two-spin states
\begin{align}
\ket{s_{ij}}&=\frac{\ket{\uparrow_i\downarrow_j}-\ket{\downarrow_i\uparrow_j}}{\sqrt2},\\
\ket{t^+_{ij}}&=\ket{\uparrow_i\uparrow_j},\qquad
\ket{t^0_{ij}}=\frac{\ket{\uparrow_i\downarrow_j}+\ket{\downarrow_i\uparrow_j}}{\sqrt2},\qquad
\ket{t^-_{ij}}=\ket{\downarrow_i\downarrow_j}.
\label{SC:eq:qi3-pair-basis}
\end{align}

\emph{No threshold electron, $r=0$.}
The charge configuration is $(0,1,1,0)$. Only sites 1 and 2 carry spins, and their ground state is
\begin{equation}
\ket{\Psi_0}=\ket{0}_0\otimes\ket{s_{12}}\otimes\ket{0}_3,
\qquad e_0=-K.
\label{SC:eq:qi3-ground-r0}
\end{equation}
The triplet has energy zero.

\emph{One threshold electron, $r=1$.}
For charge configuration $(1,1,1,0)$, the spin Hamiltonian is
$J(\bm S_0\cdot\bm S_1-1/4)+K(\bm S_1\cdot\bm S_2-1/4)$.
In the $S=1/2$, $S^z=1/2$ subspace, we choose the orthonormal basis
\begin{align}
\ket{a_\uparrow}&=\ket{s_{01}}\otimes\ket{\uparrow_2},\\
\ket{b_\uparrow}&=\sqrt{\frac23}\ket{t^+_{01}}\otimes\ket{\downarrow_2}
-\frac1{\sqrt3}\ket{t^0_{01}}\otimes\ket{\uparrow_2}.
\label{SC:eq:qi3-three-spin-basis}
\end{align}
The first state has pair spin $S_{01}=0$, while the second has $S_{01}=1$ coupled to site 2 to give total spin $1/2$. In this ordered basis,
\begin{equation}
M_3=\begin{pmatrix}
-J-K/4&\sqrt3K/4\\
\sqrt3K/4&-3K/4
\end{pmatrix}.
\label{SC:eq:qi3-M3}
\end{equation}
Writing $R_3=\sqrt{J^2-JK+K^2}$, its lowest eigenvalue and normalized eigenstate are
\begin{align}
e_1&=-\frac{J+K+R_3}{2},\\
\ket{L,\uparrow}&=\frac{\ket{a_\uparrow}-\rho_3\ket{b_\uparrow}}{\sqrt{1+\rho_3^2}},
\qquad
\rho_3=\frac{K-2J+2R_3}{\sqrt3K}.
\label{SC:eq:qi3-ground-r1}
\end{align}
The other member of the doublet is
$\ket{L,\downarrow}=S^-_{\rm tot}\ket{L,\uparrow}$.
The spin-$3/2$ quartet has energy zero, so the lower eigenstate of $M_3$ is the spin ground state. Reflection gives a second doublet
$\ket{R,\sigma}=\mathcal R_3\ket{L,\sigma}$ in charge configuration $(0,1,1,1)$, with the same energy. The two charge configurations do not mix at order $t^2/V$.

\emph{Two threshold electrons, $r=2$.}
The charge configuration is $(1,1,1,1)$ and all four sites carry spins. The spin Hamiltonian has couplings $J,K,J$ on bonds $(0,1),(1,2),(2,3)$. We use the total-spin-zero basis
\begin{align}
\ket{A}&=\ket{s_{01}}\otimes\ket{s_{23}},\\
\ket{B}&=\frac{\ket{t^+_{01}}\otimes\ket{t^-_{23}}
-\ket{t^0_{01}}\otimes\ket{t^0_{23}}
+\ket{t^-_{01}}\otimes\ket{t^+_{23}}}{\sqrt3}.
\label{SC:eq:qi3-four-spin-basis}
\end{align}
Thus $\ket{A}$ contains two outer-bond singlets. In $\ket{B}$, both outer pairs are triplets combined to total spin zero. The matrix in the ordered basis $(\ket{A},\ket{B})$ is
\begin{equation}
M_4=\begin{pmatrix}
-2J-K/4&\sqrt3K/4\\
\sqrt3K/4&-3K/4
\end{pmatrix}.
\label{SC:eq:qi3-M4}
\end{equation}
With $R_4=\sqrt{4J^2-2JK+K^2}$, the ground-state energy and normalized singlet are
\begin{align}
e_2&=-\frac{2J+K+R_4}{2},\\
\ket{\Psi_2}&=\frac{\ket{A}-\rho_4\ket{B}}{\sqrt{1+\rho_4^2}},
\qquad
\rho_4=\frac{K-4J+2R_4}{\sqrt3K}.
\label{SC:eq:qi3-ground-r2}
\end{align}
The lowest triplet has energy
$e_{\rm T}=-(J+K+\sqrt{J^2+K^2})/2>e_2$ for $J>K>0$, and the spin-2 quintet has energy zero. Hence this singlet is the ground state of the full four-spin Hamiltonian.

For the golden mean, $\rho_3\simeq0.2724$ and $\rho_4\simeq0.1238$. The one-threshold-electron state is mainly an outer-bond singlet with a remaining spin. With both thresholds occupied, the ground state is mainly two outer-bond singlets. These expressions specify the states whose energies enter the spin-exchange contribution to the charge gap, which is given by
\begin{equation}\label{SC:eq:qi3-curv}
D_3=e_0+e_2-2e_1=-\frac K2+\sqrt{J^2-JK+K^2}-\frac12\sqrt{4J^2-2JK+K^2}.
\end{equation}
For $J>K>0$, $\sqrt{J^2-JK+K^2}<J$, and $\sqrt{4J^2-2JK+K^2}>2J-K$ because $R_4^2-(2J-K)^2=2JK>0$. Thus
\begin{equation}
D_3<-K/2+J-(2J-K)/2=0.
\end{equation}
For $J\gg K$, the first endpoint spin replaces the interior singlet by a strong outer singlet, and occupying the other endpoint allows a second strong singlet, giving $D_3\to-3K/4$. The negative second-order connected energy precedes $T_3=\order(t^3/V^2)$. Thus exchange dominates, and Sec.~\ref{SC:sec:exchange-gapless-proof} gives charge-gap closure at the leading order.

With $K\simeq2.23t^2/V$ and $J\simeq4.398t^2/V$, the spin energies are $(e_0,e_1,e_2)\simeq(-2.230,-5.218,-9.472)t^2/V$ and $2D_3\simeq-2.53t^2/V$. Thus the order-$t^2/V$ contribution to the right-hand side of Eq.~\eqref{SC:eq:width} is negative and does not define a TMI$_3$ interval in $U$. The exterior scalar shifts cancel from $D_3$ but shift the balance value $U_*$, which determines the charge sector at the symmetric phase.

The nearest exterior sites are doublons. The first exterior spins occur at $-2$ and 5, two sites from the stars, so their bridges start at order four. Thus, they cannot modify the order-two connected core spin energy.

\paragraph{Ground-state charge sector and phase dependence}
\label{SC:sec:qi3-reconstructed-charge}
The negative spin contribution in Eq.~\eqref{SC:eq:qi3-curv} gives $E_1(0)>\min[E_0(0),E_2(0)]$ at order $t^2/V$. At the reflection-symmetric phase, the ground state has $N_\star=0$ for $U<U_*$ and $N_\star=2$ for $U>U_*$ [Eq.~\eqref{SC:eq:gapless-even-sector-ordering}]. To this order, changing $\varphi$ leaves $E_0,E_2$ unchanged and lowers $E_1$ by $V|\sin(3\pi\tau)||\varphi|$ [Eq.~\eqref{SC:eq:gapless-leading-phase-sectors}]. The $N_\star=1$ state becomes the ground state beyond the crossing
\begin{equation}\label{SC:eq:qi3-shifted-threshold}
|\varphi_*|=
\frac{E_1(0)-\min[E_0(0),E_2(0)]}{V|\sin(3\pi\tau)|}.
\end{equation}
For $|U-U_*|=\order(t^2/V)$, this crossing occurs at $|\varphi_*|=\order((t/V)^2)$, making a particle-addition or removal cost vanish [Sec.~\ref{SC:sec:exchange-gapless-proof}].

\subsection{\textup{MI} phase}
\label{SC:sec:Mott-boundary}
We next apply the virtual-hopping expansion to the Mott boundary. For $U>2V$, all sites are singly occupied in the atomic ground state. Removing an electron from a site near $\varepsilon=+V$ or adding one near $\varepsilon=-V$ costs $U/2-V$, giving $\Delta_c^{(0)}=U-2V$. Hopping changes each defect energy in two ways: the defect can move virtually to a neighboring site, and the spin ground-state energy changes because the empty or doubly occupied site no longer carries a spin.

We place a hole at a potential maximum, $\varepsilon_j=V\cos(Qj)$ with the hole at $j=0$. Moving it to either neighbor costs $V(1-\cos Q)$, so the two virtual hopping processes give
\begin{equation}
\delta E_{\rm h}^{\rm charge}=-\frac{2t^2}{V(1-\cos Q)}.
\label{SC:eq:MI-defect-hopping}
\end{equation}
The spin contribution follows from Eq.~\eqref{SC:eq:exchange}. To obtain the leading-order boundary shift, its coefficients are evaluated at $U=2V$,
\begin{equation}
H_{\rm spin}^{(0)}=\frac{t^2}{V}\sum_j
\frac{8}{4-(v_{j+1}-v_j)^2}
(\bm S_j\cdot\bm S_{j+1}-1/4),
\qquad v_j=\cos(Qj).
\end{equation}
For a chain $-L,\ldots,L$, let $e_L^{(0)}$ be the ground-state energy with the factor $t^2/V$ removed. Let $e_L^{(\rm h)}$ be the corresponding energy after removing spin 0 and its two bonds. The hole cost is
\begin{equation}
\delta_{\rm h}=\frac U2-V+
\frac{t^2}{V}\left[e_L^{(\rm h)}-e_L^{(0)}-\frac{2}{1-\cos Q}\right]+\cdots.
\end{equation}
Particle--hole conjugation gives the same addition cost at the potential minimum. Hence
\begin{equation}\label{SC:eq:MI-coefficient}
C_{\rm MI}=2\lim_{L\to\infty}\bigl[e_L^{(\rm h)}-e_L^{(0)}\bigr]
-\frac{4}{1-\cos Q},
\end{equation}
and the boundary has the form
\begin{equation}
\Delta_c=U-2V+C_{\rm MI}\frac{t^2}{V}+\cdots,
\qquad U_c=2V-C_{\rm MI}\frac{t^2}{V}+\cdots.
\label{eq:SUP_MI_boundary}
\end{equation}

\subsection{Merging of \textup{MI}$_2$ with \textup{MI}}
\label{QI2MI:sec:merging}

We finally explore in more detail the merging of the MI$_2$ and MI phases, shown in Fig.~1. Both phases have $P=0$, so the polarization does not require a phase boundary between them. Deep in MI$_2$, the density pattern contains doublons and empty sites, whereas  deep in MI the density approaches one electron per site. When they join, mixing these configurations in a three-site model must be included, which we do next.

\subsubsection{ED comparison}
\label{QI2MI:sec:numerics}
We use the Hamiltonian in Eq.~\eqref{eq:SUP_H}, with $N=8$, $\tau_c=13/8$ and boundary twist $\theta$. The ED charge gap along the path is
\begin{equation}
\Delta_c^{\rm ED}=\min_{\phi,\theta}\left[E(N+1;\phi,\theta)+E(N-1;\phi,\theta)-2E(N;\phi,\theta)\right],
\label{QI2MI:eq:EDgap}
\end{equation}
where the minimization is over the grid specified below. Energies quoted numerically are in units of $t$.

The natural occupations are the eigenvalues of the spin-summed single-particle correlation matrix,
\begin{equation}
C_{ij}=\sum_\sigma\langle c^\dagger_{i\sigma}c_{j\sigma}\rangle,\qquad
\{\lambda_a\}=\operatorname{eig}(C),\qquad 0\leq\lambda_a\leq2.
\label{QI2MI:eq:natural-occupations}
\end{equation}
We diagonalize $C$ separately for each phase--twist sample and sort the eigenvalues from all samples together from largest to smallest, keeping their symmetry weights. We plot the normalized rank in this combined distribution, from zero for the largest occupations to one for the smallest. 

\begin{figure}[tbp]
\centering
\includegraphics[width=\linewidth]{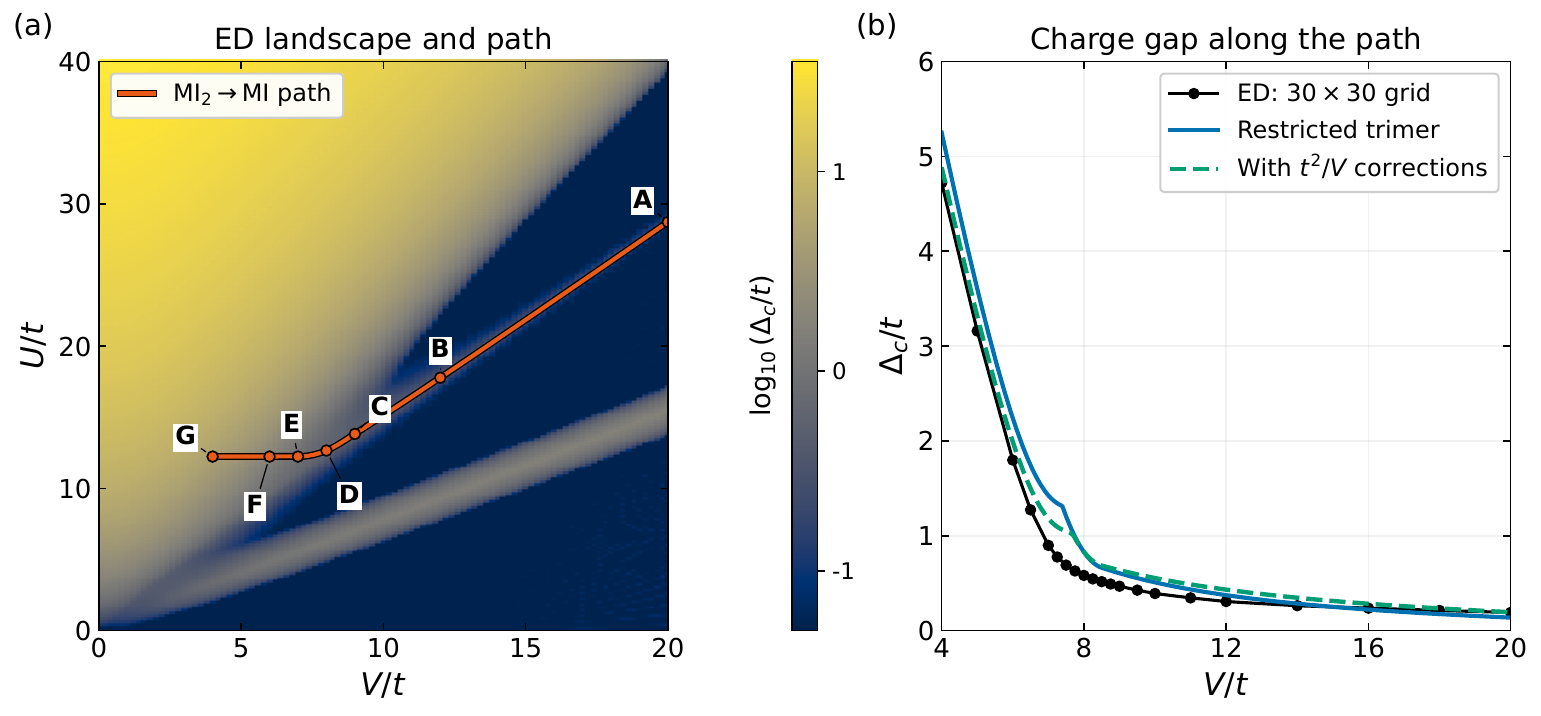}
\caption{MI$_2$--MI path and charge gap for $N=8$, $\tau_c=13/8$. (a) The background is $\log_{10}(\Delta_c/t)$ from the minimum over 200 potential phases with PBC ($\theta=0$). The orange curve connects MI$_2$ to MI, with points A--G selecting the density and occupation profiles shown below. (b) Black markers show the charge gap along this path, minimized over the $30\times30$ symmetry-reduced phase--twist grid. Blue is the restricted-trimer estimate in Eq.~\eqref{QI2MI:eq:localgap}, and dashed green includes the virtual corrections in Eq.~\eqref{QI2MI:eq:correctedgap}. Connecting the ED markers is a guide to the eye.}
\label{QI2MI:fig:gap-path}
\end{figure}

We follow the path connecting MI$_2$ and MI shown in Fig.~\ref{QI2MI:fig:gap-path}. We calculate the charge gap along the path and the density and occupation profiles at the marked points, using a $30\times30$ uniform grid on the symmetry-reduced intervals $0\leq\phi\leq\pi/8$ and $0\leq\theta\leq\pi$. The minimization in Eq.~\eqref{QI2MI:eq:EDgap} is over this grid. These finite-size results show that the charge gap, charge densities and natural orbital occupations behave smoothly along the path.

\subsubsection{Local charge mixing}
\label{QI2MI:sec:restricted-trimer}

We consider the resonant environment centered near $\eps_{\rm C}=-V$. Its particle--hole partner is centered near $+V$. At $\mu=U/2$, the particle--hole transformation maps $\eps_j\mapsto-\eps_j$ and $n_j\mapsto2-n_j$, interchanging electron addition and removal. We derive the local results for the environment near $-V$ and obtain those near $+V$ by this mapping.

We label three consecutive sites L, C and R. Around the symmetric MI$_2$ environment,
\begin{equation}
\eps_{\rm L}=-V\cos(\varphi-2\pi\tau),\qquad
\eps_{\rm C}=-V\cos\varphi,\qquad
\eps_{\rm R}=-V\cos(\varphi+2\pi\tau).
\label{QI2MI:eq:localpotential}
\end{equation}
At $\varphi=0$ these potentials are $V(x,-1,x)$, with $x=-\cos(2\pi\tau_c)>0$. 

In MI$_2$, the low-potential center favors a doublon, while one endpoint is empty. The two configurations are $120$ and $021$, where the three digits give the charges on L, C and R. Hopping moves an electron from the center to the empty endpoint and produces $111$, with one electron on each site. At $\varphi=0$, the atomic energy difference is
\begin{equation}
{\delta=E_{111}-E_{120}=E_{111}-E_{021}=(1+x)V-U.}
\label{QI2MI:eq:delta}
\end{equation}
Here $E_{abc}$ is the atomic energy of configuration $abc$. This charge rearrangement costs potential energy $(1+x)V$ and saves the interaction energy $U$. For $\delta\gg t$, $111$ can be eliminated perturbatively, leaving a virtual coupling between $120$ and $021$. As $\delta$ decreases toward MI, this elimination fails and we must keep their mixing with $111$ explicitly.

To capture this regime, we retain $120$, $021$ and all spin configurations of $111$ in the three-electron sector. To calculate addition and removal energies, we also retain $121$ in the four-electron sector and $020$, $110$ and $011$ in the two-electron sector. These are the configurations reached by adding or removing an electron without creating a doublon on the high-potential endpoints or emptying the low-potential center. 

\paragraph{Charge gap.}

For two electrons, the central doublon $\ket{020}=c^\dagger_{{\rm C}\uparrow}c^\dagger_{{\rm C}\downarrow}\ket{0}$ couples to the normalized singlets
\begin{equation}
\ket{S_{\rm LC}}=\frac{\ket{\uparrow\, \downarrow 0}-\ket{\downarrow\,\uparrow 0}}{\sqrt2},\qquad
\ket{S_{\rm CR}}=\frac{\ket{0\uparrow\,\downarrow}-\ket{0\downarrow\,\uparrow}}{\sqrt2}.
\end{equation}
These have charges $110$ and $011$, respectively, with entries ordered as L, C and R. Hopping of either spin from the doublon to the empty neighboring site is allowed. The two contributions add in the singlet, giving $\langle S_{\rm LC}|H|020\rangle=\langle S_{\rm CR}|H|020\rangle=-\sqrt{2}\,t$. At $\varphi=0$, the two singlets have the same energy and only $\ket{S_+}=(\ket{S_{\rm LC}}+\ket{S_{\rm CR}})/\sqrt2$ couples to $\ket{020}$, with amplitude $-2t$. In the ordered basis $(\ket{020},\ket{S_+})$, the lowest block is
\begin{equation}
H_2+2V\,I=\begin{pmatrix}0&-2t\\-2t&\delta\end{pmatrix},\qquad
{E_2=-2V+\frac{\delta-\sqrt{\delta^2+16t^2}}2.}
\label{QI2MI:eq:E2}
\end{equation}

Here, $E_m$ denotes the trimer ground-state energy with $m$ electrons. 

For three electrons, we work at $S^z=1/2$. The doublon--hole states are
\begin{equation}
\ket{D_{\rm L}}=c^\dagger_{{\rm L}\uparrow}c^\dagger_{{\rm C}\uparrow}c^\dagger_{{\rm C}\downarrow}\ket{0},\qquad
\ket{D_{\rm R}}=-c^\dagger_{{\rm C}\uparrow}c^\dagger_{{\rm C}\downarrow}c^\dagger_{{\rm R}\uparrow}\ket{0}.
\end{equation}
We order the $111$ states as $(\ket{s_1},\ket{s_2},\ket{s_3})=(\ket{\downarrow\uparrow\uparrow},-\ket{\uparrow\downarrow\uparrow},\ket{\uparrow\uparrow\downarrow})$, where $\ket{\sigma_{\rm L}\sigma_{\rm C}\sigma_{\rm R}}=c^\dagger_{{\rm L}\sigma_{\rm L}}c^\dagger_{{\rm C}\sigma_{\rm C}}c^\dagger_{{\rm R}\sigma_{\rm R}}\ket{0}$. With rows ordered as $(D_{\rm L},D_{\rm R})$ and columns as $(s_1,s_2,s_3)$, $K_{\ell a}=\langle D_\ell|H|s_a\rangle$ is
\begin{equation}
K=-t\begin{pmatrix}0&1&1\\1&1&0\end{pmatrix}.
\label{QI2MI:eq:coupling}
\end{equation}
At $\varphi=0$, both doublon--hole states have atomic energy $E_D=-U/2+(x-2)V$, while the three $111$ states have energy $E_D+\delta$. We define the normalized combinations
\begin{equation}
\ket{D_+}=\frac{\ket{D_{\rm L}}+\ket{D_{\rm R}}}{\sqrt2},\qquad
\ket{\chi_+}=\frac{\ket{s_1}+2\ket{s_2}+\ket{s_3}}{\sqrt6}.
\end{equation}
The coupling matrix element between these configurations is
\begin{equation}
K^\dagger\frac{1}{\sqrt2}\begin{pmatrix}1\\1\end{pmatrix}
=-\sqrt3\,t\,\frac{1}{\sqrt6}\begin{pmatrix}1\\2\\1\end{pmatrix}.
\end{equation}
Thus the hopping couples $\ket{D_+}$ to $\ket{\chi_+}$ with matrix element $-\sqrt3\,t$. In this ordered basis, the Hamiltonian is
\begin{equation}
H_{3,+}=E_D I+\begin{pmatrix}0&-\sqrt3\,t\\-\sqrt3\,t&\delta\end{pmatrix}.
\end{equation}
The antisymmetric combination
$|D_-\rangle=(|D_{\mathrm{L}}\rangle-|D_{\mathrm{R}}\rangle)/\sqrt{2}$
couples only to
$|\chi_-\rangle=(|s_3\rangle-|s_1\rangle)/\sqrt{2}$,
with matrix element $-t$. These two states form a second
block with diagonal energies $E_D$ and $E_D+\delta$.
Its weaker coupling produces less energy lowering
than the symmetric block. The remaining $111$ combination $(\ket{s_1}-\ket{s_2}+\ket{s_3})/\sqrt3$ is uncoupled. The stronger coupling in $H_{3,+}$ gives the lowest eigenvalue,
\begin{equation}
{E_3=-\frac U2+(x-2)V+\frac{\delta-\sqrt{\delta^2+12t^2}}2.}
\label{QI2MI:eq:E3}
\end{equation}

 Four electrons have only the retained charge configuration $121$, giving
\begin{equation}
{E_4=-U+(2x-2)V.}
\label{QI2MI:eq:E4}
\end{equation}
This finishes  the calculation of the  ground-state energies in the retained two-, three- and four-electron sectors. The local addition and removal costs are
\begin{align}
{\delta_{\rm e}=E_4-E_3
=\frac{\sqrt{\delta^2+12t^2}-(1-x)V}{2}}&\,,\label{QI2MI:eq:A}\\
{\delta_{\rm h}=E_2-E_3
=\frac U2-xV+\frac{\sqrt{\delta^2+12t^2}-\sqrt{\delta^2+16t^2}}2}&\,.
\label{QI2MI:eq:B}
\end{align}
Positive $\delta_{\rm e}$ and $\delta_{\rm h}$ mean that three electrons are locally stable, as we find along the sampled path. The isolated trimer has local charge gap $\Delta_{\rm loc}=\delta_{\rm e}+\delta_{\rm h}$, as in Eq.~\eqref{SC:eq:local-gap-definition}. Its particle--hole partner interchanges addition and removal. Within this local approximation, the trimer and its particle--hole partner give the charge-gap estimate
\begin{equation}
{\Delta_c^{\mathrm{tri}}=2\min(\delta_{\rm e},\delta_{\rm h}),\qquad \delta_{\rm e},\delta_{\rm h}>0.}
\label{QI2MI:eq:localgap}
\end{equation}
Along the path in Fig.~\ref{QI2MI:fig:gap-path}, the lower cost on the MI$_2$ side is $\delta_{\rm h}$, the energy needed to remove an electron. The three-electron state is then mainly a mixture of $120$ and $021$, and removal of the singly occupied endpoint electron produces $020$. On the MI side of this path, the lower cost is $\delta_{\rm e}$, the energy needed to add an electron. The three-electron state approaches $111$, and adding an electron at the low-potential center produces $121$. The two costs cross at $V/t\simeq7.4$, giving the kink we see in Fig.~\ref{QI2MI:fig:gap-path} at a positive gap $\Delta_c^{\mathrm{tri}}/t\simeq1.3$. At this crossing, the charged excitation that gives the gap estimate changes.

The MI-like branch recovers $U-2V$ as $t\to0$. At the atomic MI boundary,
\begin{equation}
2\delta_{\rm e}\big|_{U=2V}=\sqrt{(1-x)^2V^2+12t^2}-(1-x)V>0.
\label{QI2MI:eq:positive}
\end{equation}
This explains locally how the resonance can connect to MI without forcing a gap closing. 

The isolated expression omits virtual processes of order $t^2/V$, the same order as the asymptotic MI$_2$ gap. We now calculate these local corrections explicitly, retaining the resonant mixing already included above.

\subsubsection{Virtual corrections}
\label{QI2MI:sec:surroundings}

To improve this gap estimate, we keep the resonant mixing in the projected trimer and include the omitted virtual trimer configurations and the nearest exterior spin pairs. 

We label positions relative to the trimer center by $r$, so its endpoints are $r=\pm1$. At the symmetric environment, the next potentials are $\eps_{\pm2}=cV$, $\eps_{\pm3}=bV$, with $c=-\cos(4\pi\tau_c)$ and $b=-\cos(6\pi\tau_c)$. We fix the charges on these four sites to 1, as required by the atomic word. We denote the nearest and next-nearest exterior spins on side $\eta={\rm L,R}$ by $\mathbf s_{\eta1}$ and $\mathbf s_{\eta2}$.

If endpoint $\eta$ is empty, virtual hopping of an exterior electron into it and back lowers the energy by $g=t^2/[V(x-c)]$. If it is singly occupied, the two virtual doublon configurations instead give antiferromagnetic exchange. The two exterior spins also exchange at this order. Their coefficients are
\begin{equation}
{g=\frac{t^2}{V(x-c)},\qquad
J_a=\frac{4t^2U}{U^2-V^2(x-c)^2},\qquad
J_b=\frac{4t^2U}{U^2-V^2(b-c)^2}.}
\label{QI2MI:eq:local-exchange}
\end{equation}
 The resulting correction is
\begin{equation}
H_{\rm ext}^{(2)}=\sum_{\eta={\rm L,R}}\left[
-g(1-n_\eta)
+J_a\left(\mathbf S_\eta\cdot\mathbf s_{\eta1}-\frac{n_\eta}{4}\right)
+J_b\left(\mathbf s_{\eta1}\cdot\mathbf s_{\eta2}-\frac14\right)\right],
\label{QI2MI:eq:local-exterior}
\end{equation}
where $n_\eta$ and $\mathbf S_\eta$ act on the trimer endpoint, which can be empty or singly occupied. 

We also include virtual hopping into the trimer charge configurations excluded from the preceding diagonalization in Sec.~\ref{QI2MI:sec:restricted-trimer}: those with a doubly occupied endpoint or an empty center.
For example, the process $120\to210\to120$ contributes at second order through an intermediate state of energy $(1+x)V$ above $120$. We define $P_{\rm tri}$ as the projector onto the restricted trimer subspace defined in Sec.~\ref{QI2MI:sec:restricted-trimer}: empty or singly occupied endpoints and a singly or doubly occupied center, with all spins retained. We denote the hopping matrix internal to the trimer by $T_{\rm tri}$. At reflection symmetry, the missing virtual hopping costs are $d=(1+x)V$ and $U+d$, giving
\begin{equation}
\Sigma_{\rm tri}^{(2)}=-\frac{P_{\rm tri}T_{\rm tri}Q_dT_{\rm tri}P_{\rm tri}}{d}
-\frac{P_{\rm tri}T_{\rm tri}Q_{U+d}T_{\rm tri}P_{\rm tri}}{U+d}.
\label{QI2MI:eq:local-internal}
\end{equation}
Here $Q_d$ and $Q_{U+d}$ retain all spins of the following virtual charge configurations:
\begin{equation}
\begin{array}{c|cc}
\text{trimer electrons}&Q_d&Q_{U+d}\\\hline
2&101&200,\ 002\\
3&210,\ 012&201,\ 102\\
4&211,\ 112&\varnothing
\end{array}
\end{equation}
Note that the hopping between $111$ and $120,021$ is already included in $H_{\rm tri}$. Equation~\eqref{QI2MI:eq:local-internal} includes only virtual transitions through the excluded charge configurations listed above. We diagonalize
\begin{equation}
H_{\rm loc}^{(2)}=H_{\rm tri}+\Sigma_{\rm tri}^{(2)}+H_{\rm ext}^{(2)}
\label{QI2MI:eq:local-corrected-H}
\end{equation}
in the sectors with two, three and four trimer electrons, retaining the four exterior spins throughout. Here $H_{\rm tri}$ contains the onsite energies,
interaction and hopping on L-C and C-R, projected onto the charge configurations retained in Sec.~\ref{QI2MI:sec:restricted-trimer}. We denote the three lowest sector energies by $\mathcal E_2,\mathcal E_3,\mathcal E_4$. Exterior atomic energies common to all sectors cancel, and the corrected local gap is
\begin{equation}
{\Delta_c^{\mathrm{tri},(2)}=2\min(\mathcal E_4-\mathcal E_3,\mathcal E_2-\mathcal E_3),}
\label{QI2MI:eq:correctedgap}
\end{equation}
provided both costs are positive. This is the dashed green curve in Fig.~\ref{QI2MI:fig:gap-path}.

\subsubsection{Charge densities}

For the restricted trimer Hamiltonian of
Sec.~\ref{QI2MI:sec:restricted-trimer}, the probability of the $111$ configuration in the three-electron ground state at $\varphi=0$ is
\begin{equation}
w=\frac12\left(1-\frac{\delta}{\sqrt{\delta^2+12t^2}}\right).
\label{QI2MI:eq:w}
\end{equation}
The doublon--hole part has central density $2$ and average endpoint density $1/2$, while $111$ has all densities equal to one. Thus
\begin{equation}
{n_{\rm C}=2-w=\frac32+\frac{\delta}{2\sqrt{\delta^2+12t^2}},\qquad
n_{\rm L}=n_{\rm R}=w \cdot 1 + (1-w)\cdot \frac{1}{2}=\frac34-\frac{\delta}{4\sqrt{\delta^2+12t^2}}.}
\label{QI2MI:eq:symmetricdensity}
\end{equation}
These expressions describe the reflection-symmetric point, right at the plateau edge.

To describe the full plateau edge, we allow unequal endpoint potentials in Eq.~\eqref{QI2MI:eq:localpotential}. The atomic energies are
\begin{equation}
E_{120}=-\frac U2+\eps_{\rm L}+2\eps_{\rm C},\quad
E_{021}=-\frac U2+2\eps_{\rm C}+\eps_{\rm R},\quad
E_{111}=\eps_{\rm L}+\eps_{\rm C}+\eps_{\rm R}-\frac{3U}{2}.
\end{equation}
Let $\bm a$ contain the amplitudes of $120,021$ and $\bm b$ the three $111$ amplitudes. With the hopping
matrix $K$ from Eq.~\eqref{QI2MI:eq:coupling}, the Schr\"odinger equation reads
\begin{align}
\begin{pmatrix}
E_{120}&0\\
0&E_{021}
\end{pmatrix}\bm a+K\bm b&=E\bm a,\\
K^\dagger\bm a+E_{111}\bm b&=E\bm b.
\end{align}
Solving the second equation for $\bm b$ and substituting into the first gives
\begin{equation}
H_D(E)=\begin{pmatrix}E_{120}&0\\0&E_{021}\end{pmatrix}
+\frac{t^2}{E-E_{111}}\begin{pmatrix}2&1\\1&2\end{pmatrix}.
\label{QI2MI:eq:HD}
\end{equation}
The three-electron ground-state energy $E$ is the lowest root of
\begin{equation}
{\big[(E-E_{111})(E-E_{120})-2t^2\big]
\big[(E-E_{111})(E-E_{021})-2t^2\big]=t^4.}
\label{QI2MI:eq:quartic}
\end{equation}

The mean occupations follow from the
Hellmann--Feynman theorem. For the normalized
three-electron ground state,
$H_{\rm tri}|\Psi\rangle=E|\Psi\rangle$,
differentiating $E=\langle\Psi|H_{\rm tri}|\Psi\rangle$
with respect to $\eps_j$ gives
\begin{align}
\frac{\partial E}{\partial\eps_j}
&=
E\left(
\langle\partial_{\eps_j}\Psi|\Psi\rangle
+\langle\Psi|\partial_{\eps_j}\Psi\rangle
\right)
+\left\langle\Psi\left|
\frac{\partial H_{\rm tri}}{\partial\eps_j}
\right|\Psi\right\rangle\\
&=\langle\Psi|n_j|\Psi\rangle.
\end{align}
The terms containing derivatives of the state vanish
because $\partial_{\eps_j}\langle\Psi|\Psi\rangle=0$.
The remaining term is the mean occupation because the site potential enters the Hamiltonian as
$\eps_j n_j$, so $\partial H_{\rm tri}/\partial\eps_j=n_j$.
The derivative is taken with the other site potentials, $U$, $t$ and $\mu$ held fixed.

\begin{figure}[tbp]
\centering
\includegraphics[width=\linewidth]{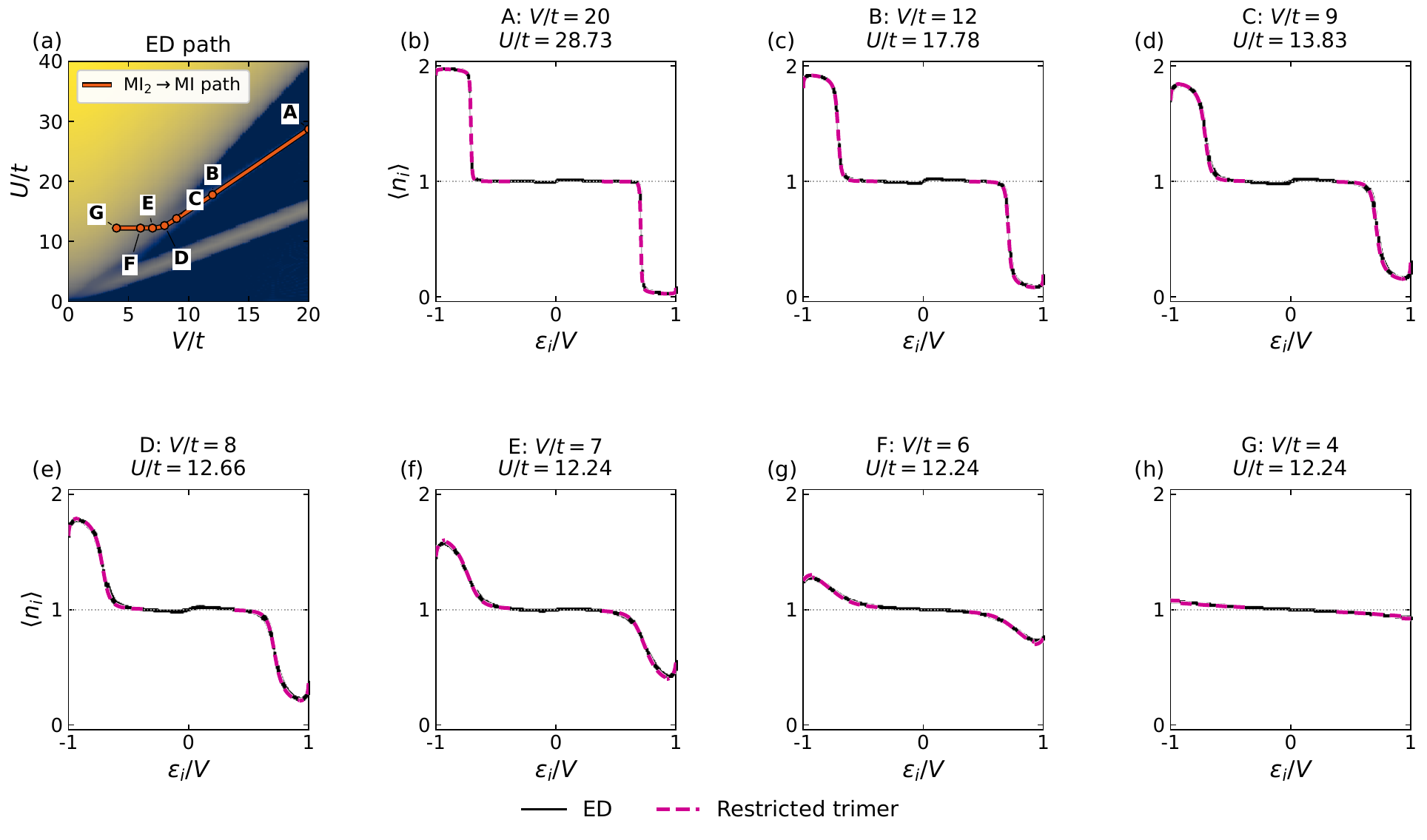}
\caption{Charge densities along the MI$_2$--MI path. (a) The same ED landscape and marked path as in Fig.~\ref{QI2MI:fig:gap-path}(a), with the same color scale. (b--h) Densities at A--G, for the indicated $U/t,V/t$. Black combines all sites and samples of the $30\times30$ phase--twist grid. Dashed magenta segments are the trimer densities in Eq.~\eqref{QI2MI:eq:detuneddensity}, with $E$ obtained from Eq.~\eqref{QI2MI:eq:quartic}, together with their particle--hole partners. Only the sites represented by these trimers are included in the analytical curves.}
\label{QI2MI:fig:densities}
\end{figure}

 A more transparent form uses
\begin{equation}
h=\frac{\eps_{\rm L}-\eps_{\rm R}}2,\qquad
T=\frac{t^2}{E_{111}-E}>0,\qquad
\frac{w}{1-w}=\frac{t^2}{(E_{111}-E)^2}
\left(2+\frac{T}{\sqrt{h^2+T^2}}\right).
\label{QI2MI:eq:weights}
\end{equation}
Here $h$ is the endpoint detuning, $T$ the effective transfer and $w$ the total $111$ probability. The endpoint densities are
\begin{equation}
{n_{\rm L,R}=\frac{1+w}{2}\mp\frac{1-w}{2}\frac{h}{\sqrt{h^2+T^2}},\qquad n_{\rm C}=2-w.}
\label{QI2MI:eq:detuneddensity}
\end{equation}
Deep in MI$_2$, $T\simeq t^2/\delta$ and $w$ is small, giving a narrow avoided crossing on the scale $|h|\sim t^2/\delta$. Toward MI, the factor $1-w$ also decreases. The step loses amplitude as well as changing width. Varying $\varphi$ gives the parametric curves $(\eps_j(\varphi),n_j(\varphi))$ in Fig.~\ref{QI2MI:fig:densities}, and particle--hole conjugation supplies the opposite plateau edge.

\subsubsection{Natural occupations}
\begin{figure}[tbp]
\centering
\includegraphics[width=\linewidth]{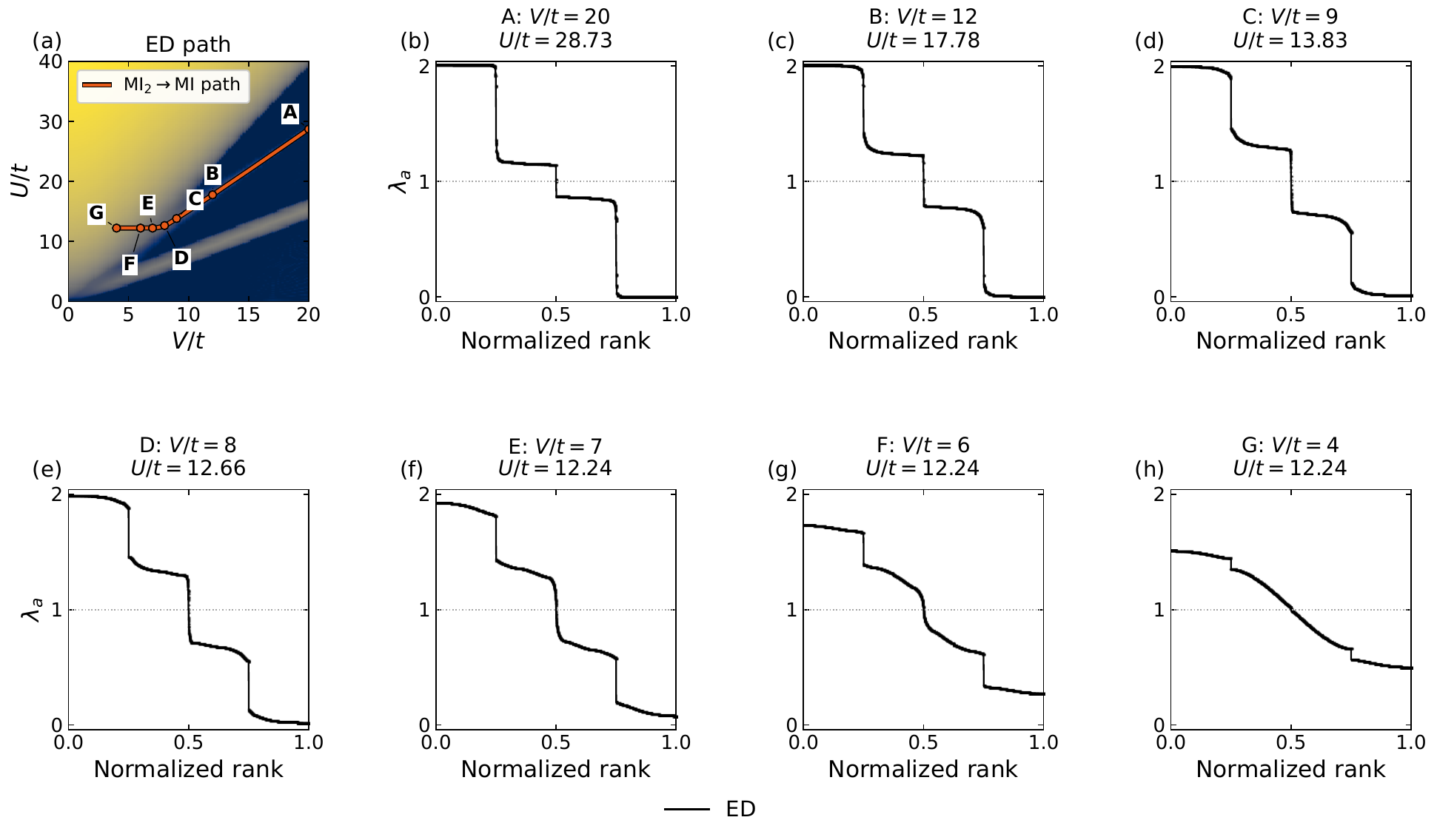}
\caption{Natural occupations along the MI$_2$--MI path. (a) The ED landscape and path are repeated from Fig.~\ref{QI2MI:fig:gap-path}(a), with the same color scale. (b--h) Eigenvalues $\lambda_a$ of the spin-summed single-particle correlation matrix at A--G. The eigenvalues from all phase--twist samples are pooled with their symmetry weights and sorted in descending order. The horizontal coordinate is their normalized rank, rather than an orbital index at one fixed phase.}
\label{QI2MI:fig:occupations}
\end{figure}

Figure~\ref{QI2MI:fig:occupations} shows the natural occupations defined in Eq.~\eqref{QI2MI:eq:natural-occupations} at the same path points. The occupations near 0 and 2 on the MI$_2$ side move closer to 1 toward MI. Together with the nonzero ED gap and the smooth density evolution, this supports a smooth MI$_2$--MI connection along the sampled path. 

\FloatBarrier

\clearpage

\section{Critical interaction scaling}
\label{RG:sec:critical-interaction}
\providecommand{\RGnorm}[1]{\left\lVert#1\right\rVert}

In this section, we derive the scaling of the Hubbard interaction at the noninteracting critical point $V=2t$. We work in the exact single-particle eigenbasis and compare the low-energy theory across Fibonacci approximants. The scaling of the energies and interaction matrix elements gives $y_U=z-D_2$, as shown by the tree-level renormalization-group calculation below~\cite{Shankar}. We then test the scaling assumptions numerically.

\subsection{Single-particle basis and action}
Let $\psi_a^{(N)}(j)$ be normalized orbitals of the $U=0$ Hamiltonian in Eq.~\eqref{eq:SUP_H}, on a commensurate ring with $\tau_c=p_N/N$. Their energies $\epsilon_a^{(N)}$ are measured from the half-filled noninteracting Fermi level. The basis change $c_{j\sigma}=\sum_a\psi_a^{(N)}(j)d_{a\sigma}$ gives
\begin{align}
H_0&=\sum_{a\sigma}\epsilon_a^{(N)}d^\dagger_{a\sigma}d_{a\sigma},\\
H_U^{(4)}&=U\sum_{abcd}V^{(N)}_{abcd}
 d^\dagger_{a\uparrow}d^\dagger_{b\downarrow}d_{d\downarrow}d_{c\uparrow},\\
V^{(N)}_{abcd}&=\sum_j\psi_a^{(N)*}(j)\psi_b^{(N)*}(j)
                         \psi_c^{(N)}(j)\psi_d^{(N)}(j).
\label{RG:eq:vertex}
\end{align}
Here $V^{(N)}_{abcd}$ is dimensionless, so the interaction matrix element is $UV^{(N)}_{abcd}$. The half-filling term $-(U/2)N_e$ is quadratic and is treated together with the generated quadratic terms in Sec.~\ref{RG:sec:hartree}.

The coherent-state path integral, with imaginary time $\tau_E$, is
\begin{equation}
Z=\int\mathcal D(\bar d,d)e^{-S},\qquad
S=\int_0^\beta d\tau_E\left[
\sum_{a\sigma}\bar d_{a\sigma}\partial_{\tau_E} d_{a\sigma}+H(\bar d,d)\right].
\label{RG:eq:exact-action}
\end{equation}
The overlap of coherent states at successive times generates the
derivative term. The trace imposes antiperiodic fields in imaginary time. We take $\beta\to\infty$.

\subsection{Low-energy approximation}
We introduce an energy cutoff $\Lambda$ and retain the complete set of levels
\begin{equation}
\mathcal B(N,\Lambda)=\{a:|\epsilon_a^{(N)}|<\Lambda\}.
\end{equation}
Integrating out modes outside this window defines the effective action,
\begin{equation}
e^{-S_{\mathrm{eff}}[\bar d_<,d_<]}
=\int\mathcal D(\bar d_>,d_>)e^{-S[\bar d,d]}.
\label{RG:eq:elimination}
\end{equation}
To first order in $U$, its quartic term contains the original vertex
restricted to four retained indices. Contracting two eliminated fields
generates a quadratic Hartree term, whose transformation is given in
Sec.~\ref{RG:sec:hartree}. Corrections to the quartic vertex start at $U^2$.

\begin{figure}[!htbp]
\centering\includegraphics[width=\linewidth]{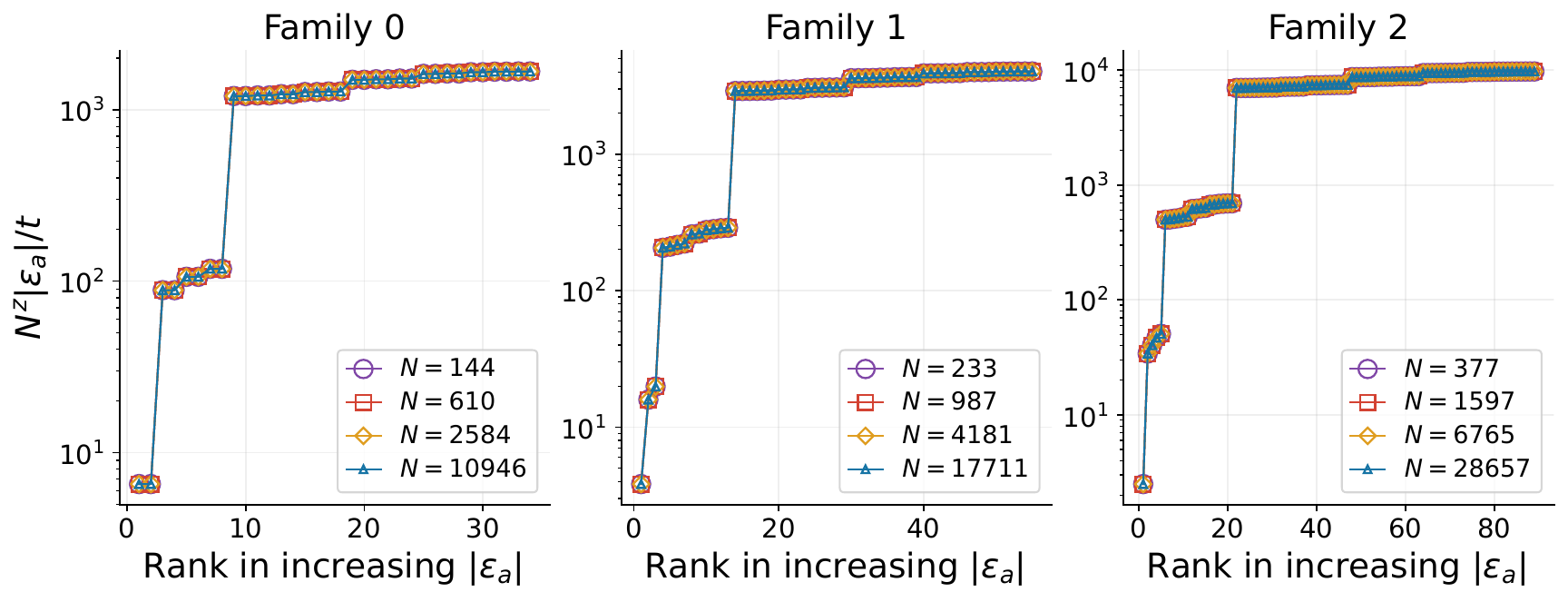}
\caption{Low-energy spectra for the three Fibonacci families, with
$z=1.829$. Each curve includes both signs of energy through two complete
broad minibands, including the innermost cluster. The horizontal axis
orders levels by increasing $|\epsilon_a|$, so corresponding levels
appear at the same rank. Magnitudes are shown because in family 1,
corresponding energies at $F_n$ and $F_{n+3}$ have opposite signs.
The RG derivation compares $F_n$ with $F_{n+6}$, where corresponding
energies have the same signs. Sampling details are in Sec.~\ref{RG:sec:spectral-tests}.}
\label{RG:fig:spectrum}
\end{figure}

For the golden-ratio potential, we use Fibonacci approximants
$\tau_c=F_{n+1}/F_n$ with $N=F_n$. The sizes form three families,
$n\bmod3=0,1,2$. Figure~\ref{RG:fig:spectrum} shows the rescaled spectra for
all four tested sizes in each family, through two complete broad
minibands around the Fermi level. Levels at the same rank in each panel
have matching rescaled energy magnitudes and identify corresponding
orbitals across sizes.

\FloatBarrier

Consecutive plotted sizes in each family are $F_n$ and $F_{n-3}$,
with ratio $F_n/F_{n-3}\to \tau^3\simeq4.236$, where $\tau=(1+\sqrt5)/2$.
For the RG derivation, we instead take $N=F_n$ and $N/b=F_{n-6}$, giving
$b=F_n/F_{n-6}\to \tau^6\simeq17.944$. For these pairs, corresponding
energies have the same signs, and the chosen boundary condition and
reduced potential phase are the same (Sec.~\ref{RG:sec:spectral-tests}).

The crucial step in the RG calculation is to use the following scaling
ansatz, supported by Fig.~\ref{RG:fig:spectrum} for the energies and
Fig.~\ref{RG:fig:collapse} for the interaction matrix elements
(Sec.~\ref{RG:sec:tensor-tests}).

\begin{align}
{b^z\epsilon_a^{(N)}=\epsilon_a^{(N/b)}+\delta\epsilon_{a,N},}
\label{RG:eq:spectral-covariance}\\
{V^{(N)}_{abcd}=b^{-D_2}V^{(N/b)}_{abcd}+\delta V_{abcd,N}.}
\label{RG:eq:covariance}
\end{align}

The quantities $\delta\epsilon$ and $\delta V$ measure departures from the
proposed scaling ansatz that vanish with $N$ and thus will be
neglected in the RG calculation below. The numerical tests in Sec.~\ref{RG:sec:evidence}
support Eq.~\eqref{RG:eq:spectral-covariance} and Eq.~\eqref{RG:eq:covariance} with
dynamical exponent $z\simeq1.829$ and fractal dimension of the Fermi-level eigenstate $D_2\simeq0.612$ over the
low-energy windows considered below. 

A crucial question is how many low-energy orbitals can be retained while this
approximation improves with size. The cutoff $\Lambda$ sets the retained
energy interval $-\Lambda<\epsilon_a<\Lambda$. To compare this interval
across sizes, we measure its width in units of the non-interacting energy scale $tN^{-z}$ and write
$X=\Lambda/(tN^{-z})$. 
Within this interval, we compare $N^{D_2}V^{(N)}_{abcd}$ with
$(N/b)^{D_2}V^{(N/b)}_{abcd}$, matching orbitals between the two sizes.
We found numerically that the largest absolute difference among these matrix elements scales
approximately as $N^{-\omega}X^p$. The numerical fits give $\omega\simeq1.43$ and
$p\simeq0.88$--$0.93$ (Fig.~\ref{RG:fig:envelope} and Sec.~\ref{RG:sec:error-envelope}). Thus the range
of rescaled energies over which this difference stays below a fixed
tolerance grows approximately as $N^{\omega/p}$, with
$\omega/p\simeq1.54$--$1.64$. Thus, choosing a rescaled cutoff proportional to
$N^\alpha$ ensures that the difference decreases for all orbitals in the retained window if $\alpha<\omega/p$. The corresponding physical cutoff
is proportional to $tN^{\alpha-z}$. For $0<\alpha<z$, it tends to zero
more slowly than $tN^{-z}$. We denote this upper energy limit for the
scaling approximation by $\Omega(N)$ and keep the RG cutoff $\Lambda$
below it,
\begin{equation}
\Omega(N)=tA_\Omega N^{\alpha-z},\qquad
0<\alpha<\min(z,\omega/p),\qquad 0<\Lambda\le\Omega(N),
\label{RG:eq:outer}
\end{equation}
where $A_\Omega$ is constant. At $\Lambda=\Omega(N)$, the same cutoff
in rescaled energy units is $X=A_\Omega N^\alpha$, so increasingly many
critical levels can be retained as their physical energies approach the
Fermi level.
The numerical tests below also compare windows containing increasing numbers of retained states. 

\subsection{Tree-level RG argument}
\subsubsection{Free action}
We write the free action as
\begin{equation}
S_0(N,\Lambda)=\int d\tau_E\int_{-\Lambda}^{\Lambda}d\epsilon
\sum_{a\sigma}\delta(\epsilon-\epsilon_a^{(N)})
\bar d_{a\sigma}(\tau_E)(\partial_{\tau_E}+\epsilon)d_{a\sigma}(\tau_E).
\label{RG:eq:S0}
\end{equation}
We first eliminate the shell $\Lambda/b^z<|\epsilon|<\Lambda$. Defining 
\begin{equation}
\epsilon'=b^z\epsilon,\qquad \tau_E'=b^{-z}\tau_E,\qquad
f_{a\sigma}(\tau_E')=d_{a\sigma}(b^z\tau_E'),
\label{RG:eq:changes}
\end{equation}
and using
\begin{equation}
d\tau_E=b^z d\tau_E',\quad d\epsilon=b^{-z}d\epsilon',\quad
\delta(\epsilon-\epsilon_a^{(N)})
=b^z\delta(\epsilon'-b^z\epsilon_a^{(N)}),
\end{equation}
we obtain
\begin{align}
S_0(N,\Lambda/b^z)
&=b^z\int d\tau_E'\int_{-\Lambda}^{\Lambda}\frac{d\epsilon'}{b^z}
\sum_{a\sigma}b^z\delta(\epsilon'-b^z\epsilon_a^{(N)})\nonumber\\[-2pt]
&\hspace{30mm}\times
\bar f_{a\sigma}(\tau_E')\,b^{-z}(\partial_{\tau_E'}+\epsilon')
f_{a\sigma}(\tau_E')\nonumber\\
&\simeq\int d\tau_E'\int_{-\Lambda}^{\Lambda}d\epsilon'
\sum_{a\sigma}\delta(\epsilon'-\epsilon_a^{(N/b)})
\bar f_{a\sigma}(\partial_{\tau_E'}+\epsilon')f_{a\sigma}\nonumber\\
&=S_0(N/b,\Lambda).
\label{RG:eq:free-step}
\end{align}

After this step, the retained modes have rescaled energies
$|\epsilon'|<\Lambda$ and coarse-grained length $N/b$. To keep using the
scaling ansatz in Eq.~\eqref{RG:eq:covariance}, we need $\Lambda\le\Omega(N/b)$, as stated in the previous section, with $\Omega(N/b)$ given in Eq.~\eqref{RG:eq:outer}. This is satisfied directly for
our initial choice $\Lambda\le\Omega(N)$, since $\alpha<z$ gives
$\Omega(N/b)=b^{z-\alpha}\Omega(N)>\Omega(N)$.

\subsubsection{Interaction term}
We now apply the same calculation to the interaction part of the action. Writing
$\boldsymbol a=(a,b,c,d)$ and $d^4\epsilon=\prod_{r=1}^4d\epsilon_r$, after eliminating the outer shell, we get
\begin{align}
S_U^<(N,\Lambda/b^z)
&=U\int d\tau_E\int_{[-\Lambda/b^z,\Lambda/b^z]^4}d^4\epsilon
\sum_{abcd}\left[\prod_{r=1}^4
\delta(\epsilon_r-\epsilon_{a_r}^{(N)})\right]V^{(N)}_{abcd}
\nonumber\\[-2pt]
&\hspace{35mm}\times
\bar d_{a\uparrow}\bar d_{b\downarrow}d_{d\downarrow}d_{c\uparrow}.
\label{RG:eq:SU-shell}
\end{align}
This yields
\begin{align}
S_U^<(N,\Lambda/b^z)
&\simeq U\underbrace{b^z}_{d\tau_E}
\underbrace{b^{-4z}}_{d^4\epsilon}
\underbrace{b^{4z}}_{\text{four delta functions}}
\underbrace{b^{-D_2}}_{V}\nonumber\\
&\quad\times\int d\tau_E'\int_{[-\Lambda,\Lambda]^4}d^4\epsilon'
\sum_{abcd}\left[\prod_{r=1}^4
\delta(\epsilon'_r-\epsilon_{a_r}^{(N/b)})\right]V^{(N/b)}_{abcd}
\nonumber\\[-2pt]
&\hspace{35mm}\times
\bar f_{a\uparrow}\bar f_{b\downarrow}f_{d\downarrow}f_{c\uparrow}
\nonumber\\
&=S_{U'}(N/b,\Lambda),\qquad U'=b^{z-D_2}U.
\label{RG:eq:quartic-step}
\end{align}
For the dimensionless interaction $U/t$, the linearized map is
\begin{equation}
{\frac{U'}{t}=b^{z-D_2}\frac Ut+O\left[(U/t)^2\right],\qquad y_U=z-D_2.}
\label{RG:eq:result}
\end{equation}
The numerical exponents quoted above give the RG exponent $y_U\simeq1.22>0$.
The Hubbard perturbation is relevant at the Aubry-Andr\'e critical point.

\subsubsection{Generated quadratic term}
\label{RG:sec:hartree}
The free action in Eq.~\eqref{RG:eq:free-step} is the action at $U=0$.
At first order in $U$, eliminated occupied modes generate an additional
quadratic coefficient. After elimination down to $\Lambda_<=\Lambda/b^z$,
its spin-up component, for $a,c\in\mathcal B(N,\Lambda_<)$, is
\begin{equation}
\Sigma_{ac,\uparrow}^{(N,\Lambda_<)}
=U\sum_{b\notin\mathcal B(N,\Lambda_<)}V^{(N)}_{abcb}\,n_F(\epsilon_b^{(N)}),
\label{RG:eq:Hartree}
\end{equation}
with the analogous opposite-spin expression. Its contribution transforms as
\begin{equation}
\int d\tau_E\sum_{a,c\in\mathcal B(N,\Lambda_<),\sigma}
\bar d_{a\sigma}\Sigma_{ac,\sigma}d_{c\sigma}
=\int d\tau_E'\sum_{a,c\in\mathcal B(N/b,\Lambda),\sigma}\bar f_{a\sigma}
\underbrace{(b^z\Sigma_{ac,\sigma})}_{\Sigma'_{ac,\sigma}}f_{c\sigma}.
\label{RG:eq:Hartree-step}
\end{equation}
The bare quadratic coefficient $-(U/2)\delta_{ac}$ is included together with $\Sigma_{ac,\sigma}$ and transforms with the same factor $b^z$. These quadratic terms flow separately from the quartic interaction.
Since a $O(U)$ self-energy affects the quartic flow only at $O(U^2)$, Eq.~\eqref{RG:eq:result}
 gives the linear interaction exponent. 

\subsection{Numerical support}
\label{RG:sec:evidence}
\subsubsection{Approximants and spectral matching}
\label{RG:sec:spectral-tests}
We use Fibonacci approximants $\tau_c=F_{n+1}/F_n$, $N=F_n$.
The tests include all orbitals through the first two complete broad
minibands around zero energy. Table~\ref{RG:tab:sizes} gives the sizes and number of 
retained orbitals.

\begin{table}[htbp]
\centering
\begin{tabular}{crrrrc}
\toprule
$n\bmod3$ & \multicolumn{4}{c}{Sizes $N=F_n$} & Retained orbitals $K$\\
\midrule
0 & 144 & 610 & 2584 & 10946 &34\\
1 & 233 & 987 & 4181 & 17711 &55\\
2 & 377 & 1597 & 6765 & 28657 &89\\
\bottomrule
\end{tabular}
\caption{Four sizes in each Fibonacci family. The corresponding complete
spectral window is retained across sizes. $K$ counts spatial orbitals.}
\label{RG:tab:sizes}
\end{table}

For these single-particle calculations, sites are labeled $j=0,\ldots,N-1$ and the boundary condition is $c_{N\sigma}=e^{i\theta_N}c_{0\sigma}$.
Each approximant uses one prescribed phase. Families 1 and 2 have
$(\theta_N,N\phi_N)=(\pi,\pi/3)$. Family 0 alternates between
$(0,2\pi/3)$ at $n=12,18$ and $(\pi,\pi/3)$ at $n=15,21$. The even Fibonacci sizes alternate between $N=0$ and $2\pmod4$, so their central spectral sectors require the two alternating choices.
The reduced phase $N\phi_N$ is fixed within each matching sector,
with one phase sample per system.
We sort the retained levels by increasing energy. In family 1, level $r$
at size $F_n$ is paired with level $K+1-r$ at size $F_{n+3}$, and their
rescaled energies agree after reversing the sign of one spectrum.
In families 0 and 2, level $r$ is paired with level $r$ without a sign
reversal. The RG derivation instead compares $F_n$ with $F_{n+6}$:
level $r$ is then paired with level $r$ with the same energy sign in all
three families. The chosen values of $\theta_N$ and $N\phi_N$ also repeat
between these sizes.

The relative Euclidean-norm discrepancy between matched rescaled spectra
decreases approximately as
$3.2\times10^{-4}\to7.5\times10^{-6}\to3.6\times10^{-7}$
over the three comparisons, taking the largest value across families
at each step.

For a normalized orbital, the inverse participation ratio (IPR) is
\[
P_{2,a}^{(N)}=\sum_j|\psi_a^{(N)}(j)|^4=V_{aaaa}^{(N)}.
\]
We extract $D_2$ from the size dependence $P_{2,a}^{(N)}\propto N^{-D_2}$
for orbitals near the Fermi level.
We use the mean of six closest-to-Fermi IPR slopes from
$987\to4181$ and $1597\to6765$, with three phases each. These slopes
give $D_2\simeq0.612$. Note that we do not extract $D_2$ from the optimization of the scaling ansatz in Eq.~\eqref{RG:eq:covariance}. The tests below ask if the scaling ansatz in Eq.~\eqref{RG:eq:covariance} is valid for the entire range of retained orbitals.

\subsubsection{Independent IPR estimate}
\label{RG:sec:ipr-check}
\begin{figure}[htbp]\centering
\includegraphics[width=.5\linewidth]{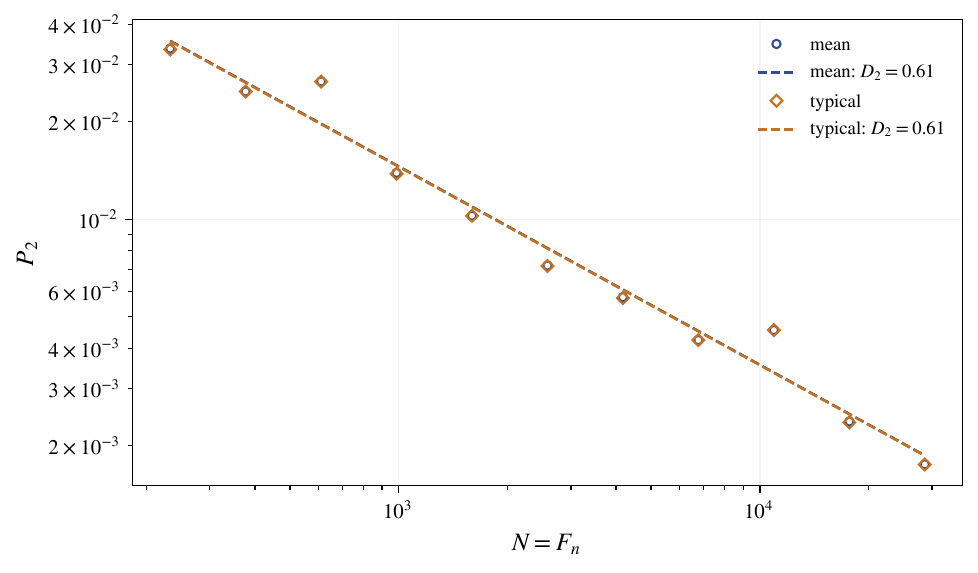}
\caption{Critical real-space IPR of the Fermi level eigenstate. Arithmetic phase averaging and geometric (typical) averaging give close exponents. The calculation uses 100 uniformly spaced potential phases and antiperiodic boundary conditions. Size-dependent oscillations motivate separate Fibonacci subsequence fits.}
\label{BOS:fig:ipr-fits}
\end{figure}

Figure~\ref{BOS:fig:ipr-fits} gives an independent critical IPR estimate using Fibonacci rings from $N=233$ to $28657$, antiperiodic closure and 100 uniformly spaced potential phases. The arithmetic mean and typical IPR are
\begin{equation}
P_2^{\rm mean}=\langle P_2\rangle_\phi,\qquad
P_2^{\rm typ}=\exp\langle\ln P_2\rangle_\phi.
\end{equation}
Both size dependences give $D_2\simeq0.61$, consistent with the Fermi-level orbital estimates above. Separate Fibonacci subsequences allow different prefactors. This is also the participation exponent used for the interaction enhancement in Sec.~\ref{sec:SUP_BOSONIZATION}.

\subsubsection{Interaction matrix elements}
\label{RG:sec:tensor-tests}
\begin{figure}[htbp]
\centering\includegraphics[width=\linewidth]{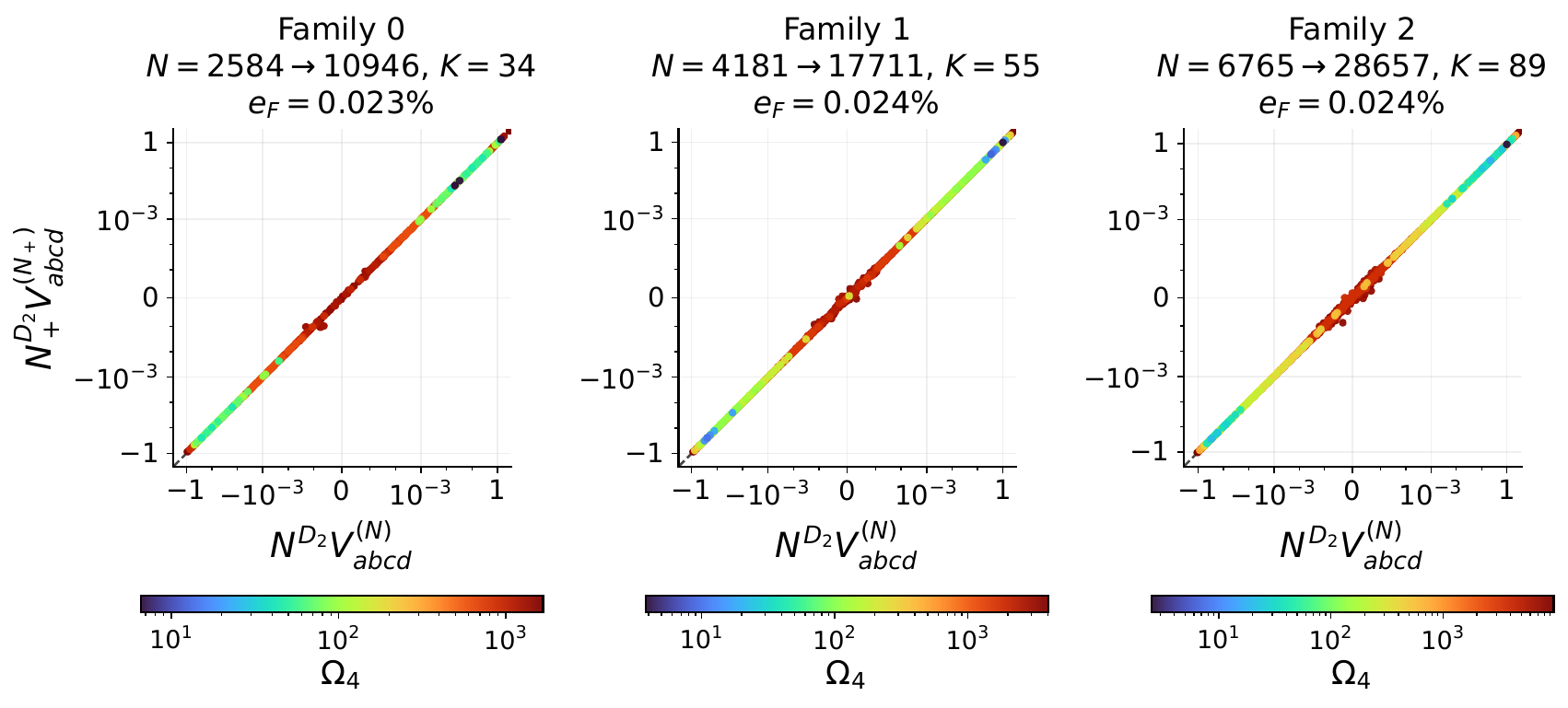}
\caption{Rescaled interaction matrix elements for the largest size pair in each
family. All independent quartets are shown. Each panel has its own
logarithmic color scale for $\Omega_4$. The dashed line is equality, and
$e_F$ is the relative Frobenius error defined in Eq.~\eqref{RG:eq:tensor-error}.}
\label{RG:fig:collapse}
\end{figure}

\begin{figure}[htbp]
\centering\includegraphics[width=\linewidth]{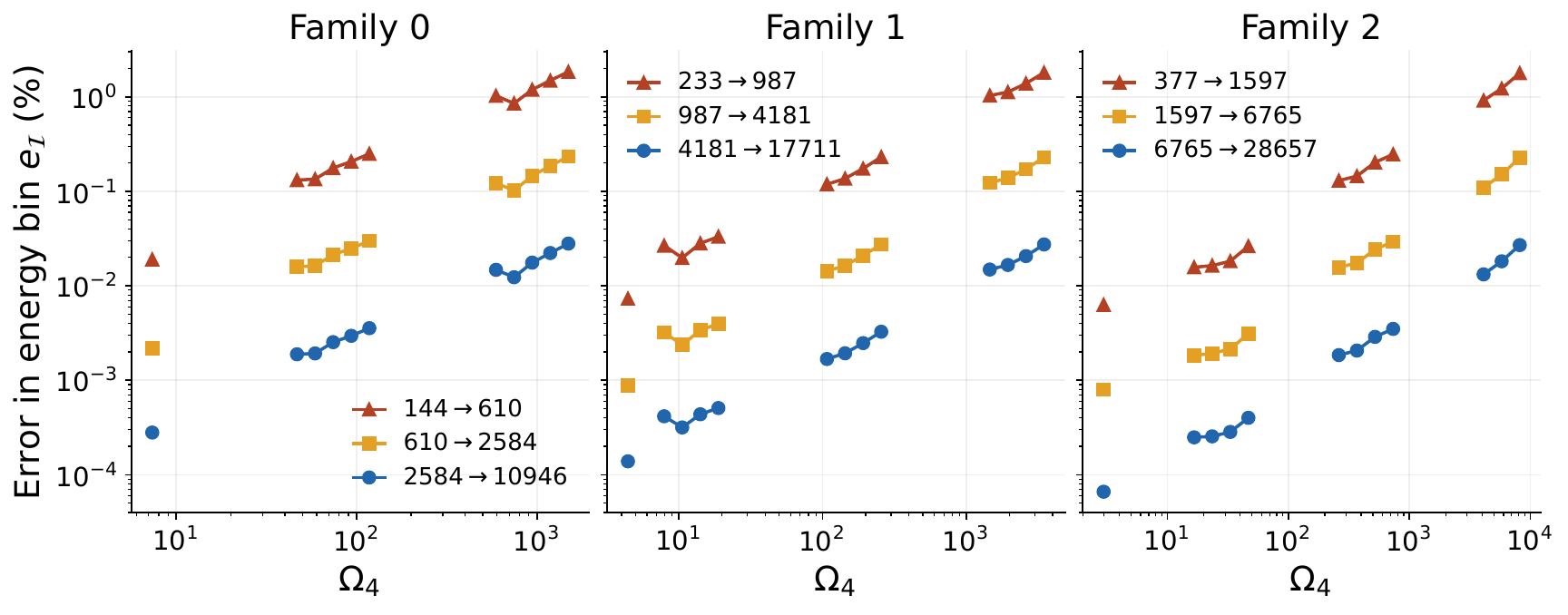}
\caption{Relative Frobenius errors $e_{\mathcal I}$ within bins of $\Omega_4$ for
three successive size comparisons. The same bins are used across sizes
within each family. The errors decrease throughout the sampled energy range.}
\label{RG:fig:energy}
\end{figure}

Let $A_N=N^{D_2}V_N$ and $B_N=N_+^{D_2}V_{N_+}$ after matching the next
available size $N_+$ in a family. Define
\begin{equation}
\Delta_N=B_N-A_N,\qquad e_F(N)=\RGnorm{\Delta_N}_F/\RGnorm{A_N}_F.
\label{RG:eq:tensor-error}
\end{equation}
Here $\RGnorm{A_N}_F^2=\sum_{abcd}|A_{N,abcd}|^2$, so $e_F$ measures the
combined difference across all ordered matrix elements.
To describe the energies entering a matrix element $V_{abcd}$, we use
their root mean square in rescaled units,
\[
\Omega_4(a,b,c,d)=\sqrt{\frac{\bar x_a^2+\bar x_b^2+\bar x_c^2+\bar x_d^2}{4}}.
\]
Here $\bar x_a$ is the average of the two rescaled orbital energies
$N^z\epsilon_a^{(N)}/t$ and $N_+^z\epsilon_a^{(N_+)}/t$, after matching
levels and energy signs as described in Sec.~\ref{RG:sec:spectral-tests}.
We use $\Omega_4$ to color the points in
Fig.~\ref{RG:fig:collapse} and group them into energy bins in Fig.~\ref{RG:fig:energy}.

Figure~\ref{RG:fig:collapse} compares the rescaled matrix elements at the
largest size pair in each family. Their agreement with the diagonal
supports Eq.~\eqref{RG:eq:covariance}, with $D_2$ fixed by the IPR.
Across the three successive size comparisons, the relative Frobenius
errors are approximately $1.55\%\to0.196\%\to0.0235\%$ in every family
(Fig.~\ref{RG:fig:norms}).

For a bin $\mathcal I$ of $\Omega_4$, let $q=(a,b,c,d)$ label an
independent quartet of orbital indices and $m_q$ count its distinct
permutations. The error in that bin is
$e_{\mathcal I}=[\sum_{q\in\mathcal I}m_q|\Delta_{N,q}|^2/
\sum_{q\in\mathcal I}m_q|A_{N,q}|^2]^{1/2}$,
with identical bins across sizes within each family. Figure~\ref{RG:fig:energy} shows that these
errors decrease with size throughout the sampled rescaled-energy range.

\subsubsection{Errors and operator norms}
\label{RG:sec:error-envelope}
\begin{figure}[htbp]
\centering\includegraphics[width=\linewidth]{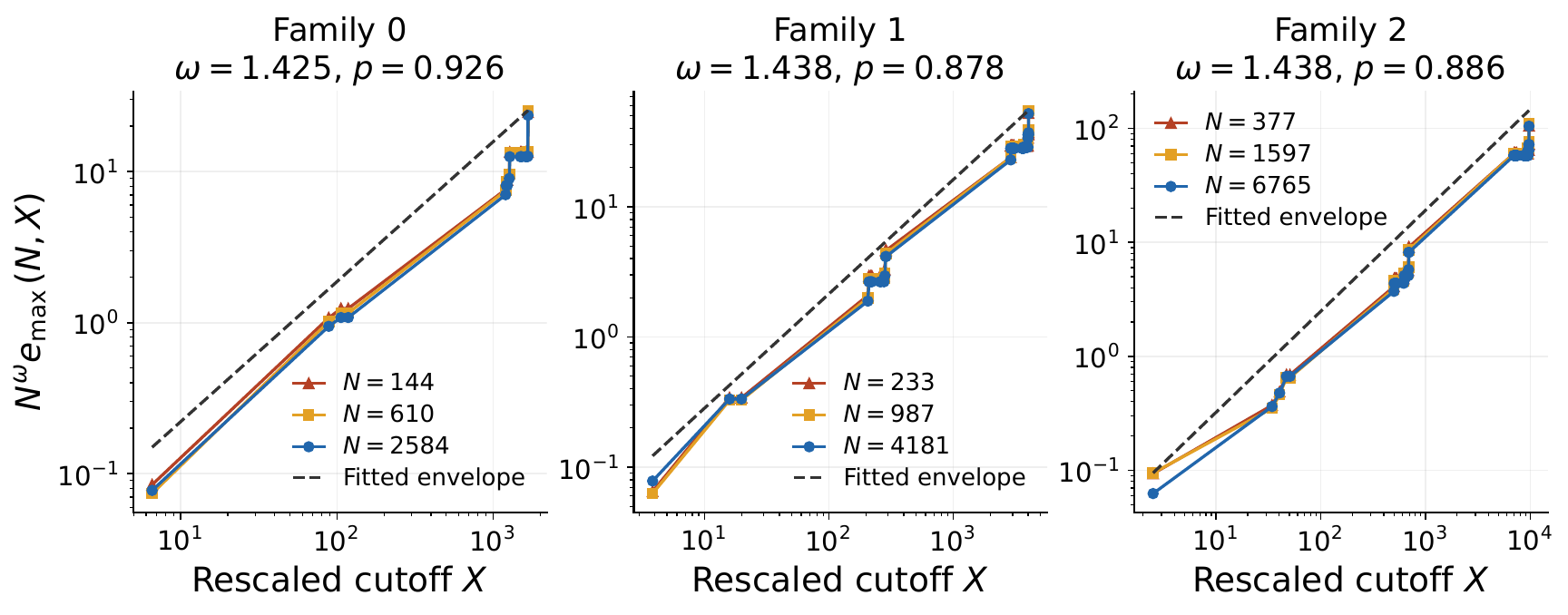}
\caption{Largest differences between rescaled matrix elements, plotted as
$N^\omega e_{\max}(N,X)$. The dashed line is the envelope fitted to the
first two size comparisons. The third comparison, shown in blue,
tests that fit at larger sizes.}
\label{RG:fig:envelope}
\end{figure}

To test individual matrix elements, let $M$ be the largest absolute
rescaled matrix element at the largest size in each family. We keep this
normalization fixed across size comparisons and cutoffs. For each
rescaled energy cutoff $X$, let $\mathcal B(X)$ contain the matched orbitals
retained at both sizes. We compute
\begin{equation}
e_{\max}(N,X)=\frac{1}{M}\max_{a,b,c,d\in\mathcal B(X)}|\Delta_{N,abcd}|.
\end{equation}
We fit $e_{\max}\le C N^{-\omega}X^p$ to the first two size comparisons
and test the third without refitting. Figure~\ref{RG:fig:envelope} shows
that every tested cutoff at the largest size satisfies this fitted
envelope. Table~\ref{RG:tab:envelope} gives the parameters and test results.
The inferred fixed-error windows grow as $N^{\alpha_*}$, with
$\alpha_*=\omega/p\simeq1.539,1.638,1.624$ for families 0, 1, and 2.
Each cutoff is evaluated at the lowest common energy threshold that
admits its retained levels.
\begin{table}[htbp]
\centering
\begin{tabular}{crrrrr}
\toprule
Family & $\omega$ & $p$ & $C$ & Cutoffs & Max. test/envelope\\
\midrule
0 &1.425&0.926&0.0262&17&0.928\\
1 &1.438&0.878&0.0376&54&0.946\\
2 &1.438&0.886&0.0421&72&0.728\\
\bottomrule
\end{tabular}
\caption{Envelope parameters fitted to the first two size comparisons.
The last column is the largest ratio between the measured difference
and the fitted envelope in the third comparison.}
\label{RG:tab:envelope}
\end{table}

\begin{figure}[htbp]
\centering\includegraphics[width=\linewidth]{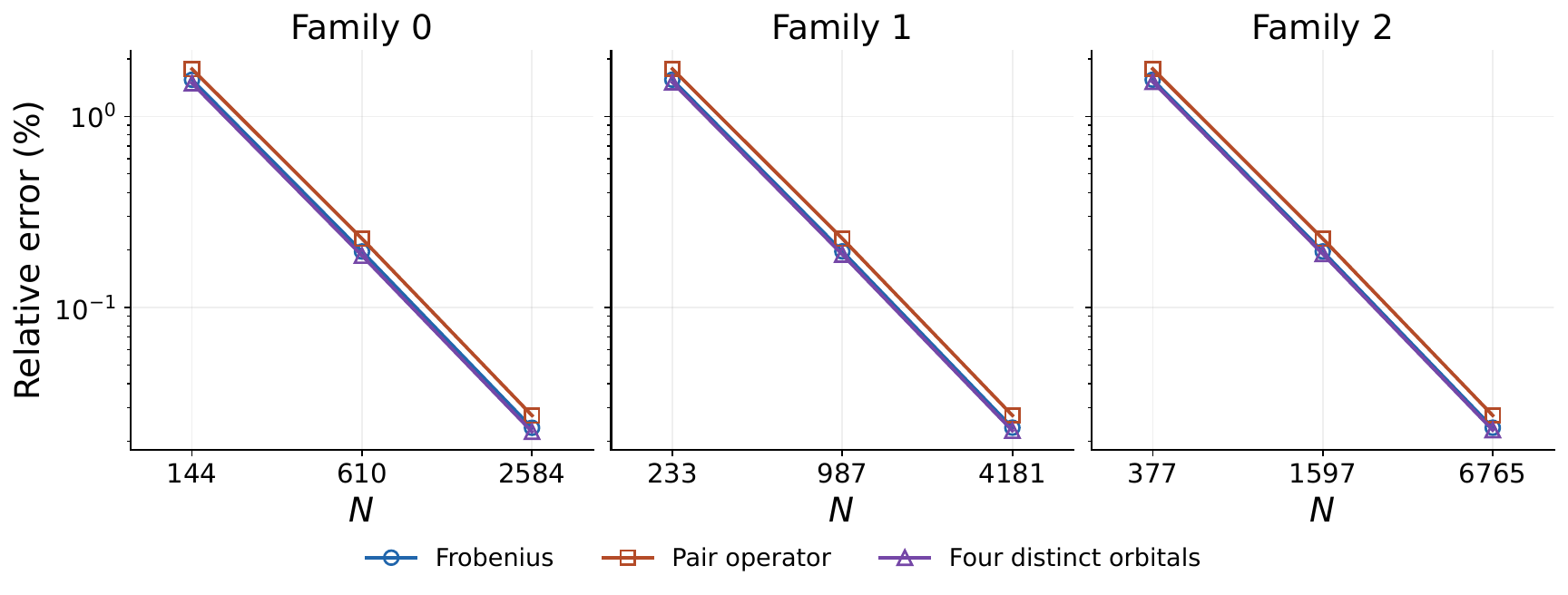}
\caption{Relative Frobenius and pair-operator errors for the complete retained
windows, together with the Frobenius error for four distinct orbital
indices. The pair-operator error decreases as
$1.77\%\to0.229\%\to0.0273\%$.}
\label{RG:fig:norms}
\end{figure}

We also arrange $A_N$ and $B_N$ as matrices on orbital pairs,
$\mathbb A_{(ab),(cd)}=A_{N,abcd}$ and
$\mathbb B_{(ab),(cd)}=B_{N,abcd}$. Their relative operator error is
$\RGnorm{\mathbb B-\mathbb A}_{\mathrm{op}}/\RGnorm{\mathbb A}_{\mathrm{op}}$.
Figure~\ref{RG:fig:norms} compares it with $e_F$ and the Frobenius error
restricted to four distinct orbital indices. All three decrease with size.

We also test whether the agreement improves while the number of retained
states increases. For $X_N\propto N$, the largest matrix-element
difference decreases. For $X_N\propto N^{1/2}$, the Frobenius and
pair-operator differences also decrease at both tested steps.
These comparisons support scaling over the tested sizes and energy
windows.

\FloatBarrier

\section{Bosonization}
\label{sec:SUP_BOSONIZATION}

In this section, we provide additional details on the low-energy bosonization construction required for the weak-$U$ phase diagram.

\subsection{Low-energy fields}
\label{sec:BOS_channels}

Our construction applies to $V<2t$, where the noninteracting
Aubry--Andr\'e model is in its extended phase. In this regime,
the eigenstates are extended in real space and localized in
the dual momentum channels: they can be represented as
plane waves multiplied by quasiperiodic envelopes. This
provides the starting point for a low-energy description
in terms of dressed right- and left-moving fermions.

At half filling, the two Fermi points are $\pm k_F$, with
$k_F=\pi/2$. The quasiperiodic potential couples momenta
differing by $Q=2\pi\tau$. A state near the right Fermi point,
labelled by $k_F+q$, contains momentum components
$k_F+q+mQ$ and can be written as
\begin{equation}
\psi_{R,q}(j)=
\frac{e^{i(k_F+q)j}u_q(\vartheta_j)}
{\sqrt{N\mathcal N_q}},
\qquad
u_q(\vartheta)=\sum_m c_m(q)e^{im\vartheta},
\label{eq:BOS_dressed_branch}
\end{equation}
where $\vartheta_j=Qj+\phi$ and
$\mathcal N_q=\sum_m|c_m(q)|^2$.
Here $q$ is the momentum displacement of the state from the
Fermi point and the channel coefficients obey
\begin{equation}
-2t\cos(k_F+q+mQ)c_m(q)
+\frac V2\bigl[c_{m-1}(q)+c_{m+1}(q)\bigr]
=\epsilon_R(q)c_m(q).
\label{eq:BOS_finite_q_channel}
\end{equation}
Time reversal gives the partner branch near $-k_F$,
$\psi_{L,q}(j)=\psi_{R,-q}^*(j)$.

At the Fermi level, $q=0$ and $\epsilon_R(0)=0$.
Writing $c_m=c_m(0)$, we obtain
\begin{equation}
2t\sin(mQ)c_m+\frac V2(c_{m-1}+c_{m+1})=0,
\qquad c_{-m}=(-1)^mc_m,
\label{eq:BOS_zero_channel}
\end{equation}
with real coefficients. The channel state is localized
with inverse localization length $\gamma=\ln(2t/V)$.
Its quasiperiodic envelope and normalization are
\begin{equation}
u(\vartheta)=u_0(\vartheta)=\sum_mc_me^{im\vartheta},
\qquad
\mathcal N_u=\sum_mc_m^2
=\langle|u|^2\rangle_\vartheta,
\label{eq:BOS_envelope}
\end{equation}
where $\langle f\rangle_\vartheta=(2\pi)^{-1}
\int_0^{2\pi}f(\vartheta)d\vartheta$. For irrational $\tau$,
the phases $\vartheta_j=Qj+\phi$ uniformly sample
$[0,2\pi)$ in the thermodynamic limit, so this phase
average equals the spatial average along the chain.
The left Fermi-level state has the conjugate envelope
$u^*(\vartheta)$.

We retain modes with $|q|<q_c$, where $q_c$ is a momentum
cutoff around each Fermi point. Within this window, our
low-energy approximation consists of linearizing the
dispersions and replacing the envelopes by their
Fermi-point values:
\begin{equation}
\epsilon_R(q)\simeq v^*q,\qquad
\epsilon_L(q)\simeq -v^*q,\qquad
u_q(\vartheta)\simeq u(\vartheta).
\label{eq:BOS_low_energy_approximation}
\end{equation}
The opposite group velocities identify the right- and
left-moving branches. Their wavefunctions become
\begin{equation}
\psi_{R,q}(j)\simeq
\frac{e^{i(k_F+q)j}u(\vartheta_j)}
{\sqrt{N\mathcal N_u}},
\qquad
\psi_{L,q}(j)\simeq
\frac{e^{i(-k_F+q)j}u^*(\vartheta_j)}
{\sqrt{N\mathcal N_u}}.
\label{eq:BOS_fixed_envelope}
\end{equation}
Thus, the $q$ dependence is retained in the plane-wave
factors while being neglected in the quasiperiodic
envelopes. The inset of Fig.~3(a) of the main text tests these fixed-envelope ansatze
against the exact single-particle eigenstates, showing that they are very accurate at sufficiently small energies.  

Let $d_{\eta,q,\sigma}$ annihilate a normalized dressed
mode in branch $\eta=R,L$. Within an orthonormal retained
mode basis,
\begin{equation}
d_{\eta,q,\sigma}
=\sum_j\psi_{\eta,q}^*(j)c_{j\sigma}.
\label{eq:BOS_dressed_modes}
\end{equation}
We define the slowly varying fields by
\begin{equation}
R_\sigma(j)=\frac{1}{\sqrt N}\sum_{|q|<q_c}
e^{iqj}d_{R,q,\sigma},
\qquad
L_\sigma(j)=\frac{1}{\sqrt N}\sum_{|q|<q_c}
e^{iqj}d_{L,q,\sigma}.
\label{eq:BOS_slow_fields}
\end{equation}
Substituting Eq.~\eqref{eq:BOS_fixed_envelope} into the
low-energy projection
$c_{j\sigma}\simeq\sum_{\eta,|q|<q_c}
\psi_{\eta,q}(j)d_{\eta,q,\sigma}$ then gives
\begin{equation}
c_{j\sigma}\simeq
\frac{e^{ik_Fj}u(\vartheta_j)R_\sigma(j)
+e^{-ik_Fj}u^*(\vartheta_j)L_\sigma(j)}
{\sqrt{\mathcal N_u}}.
\label{eq:BOS_slow_expansion}
\end{equation}

The dressed velocity follows from the channel Hamiltonian by Hellmann--Feynman differentiation,
\begin{equation}
v^*=2t\frac{\sum_m\cos(mQ)c_m^2}{\mathcal N_u}.
\label{eq:BOS_velocity}
\end{equation}

The inset of Fig.~3(a) tests this construction: each exact low-energy eigenstate is matched to the normalized right- or left-moving ansatz, with the channel shift giving the largest squared overlap. The exact energy relative to the Fermi level is plotted against the assigned momentum displacement $q$. Purple and green distinguish the two branches, and opacity is the maximal squared overlap. The high-overlap interval defines the effective low-energy miniband. This interval shrinks as $V$ approaches $2t$.

The coefficients in Fig.~3(a,b) are calculated for the golden mean, increasing the channel cutoff $|m|\le M$ until they converge. Near $2t$, we compare $M=15000$ and $20000$ and retain points with less than $5\%$ relative difference in both vertices, restricting to $\delta=2-V/t\ge2.5\times10^{-4}$. The weak-coupling theory requires $UG_2/(\pi v^*)\ll1$ and a generated charge gap within the low-energy miniband. These conditions can be satisfied at each fixed $V<2t$ by taking $U$ sufficiently small.

\subsection{Interaction and polarization}
\label{sec:BOS_projection}
\label{sec:BOS_fields}
Substituting Eq.~\eqref{eq:BOS_slow_expansion} into the Hubbard interaction gives the spatially uniform couplings
\begin{equation}
g_1=g_2=g_4=UG_2,\qquad g_3=UG_3,\qquad
G_2=\frac{\langle|u|^4\rangle_\vartheta}{\mathcal N_u^2},\qquad
G_3=\frac{\langle u^4\rangle_\vartheta}{\mathcal N_u^2}.
\label{eq:BOS_gology}
\end{equation}
Forward scattering and spin backscattering contain the intensity product $|u|^4$. Charge umklapp transfers an opposite-spin pair between branches and contains $u^4$, since $4k_F=2\pi$. The relation in Eq.~\eqref{eq:BOS_zero_channel} makes $G_3$ real. At fixed $V<2t$, nonuniform coefficients have exponentially decaying Fourier harmonics, while the golden-mean small denominators grow only polynomially. Their bounded spatial antiderivative gives an additional derivative of the slow fields after summation by parts. These terms are irrelevant in the leading-order weak-coupling bulk theory.

Using the standard spinful bosonization normalization~\cite{giamarchi2004quantum}, the averaged Hamiltonian is
\begin{align}
H_{\rm bos}&=\sum_{\nu=c,s}\frac{v_\nu}{2\pi}\int \mathrm{d}x\,
\left[K_\nu(\partial_x\theta_\nu)^2+K_\nu^{-1}(\partial_x\varphi_\nu)^2\right]\nonumber\\
&\quad+\frac{2U}{(2\pi a)^2}\int \mathrm{d}x\,
\left[G_2\cos(\sqrt8\varphi_s)+G_3\cos(\sqrt8\varphi_c)\right].
\label{eq:BOS_H}
\end{align}
Here $a$ is the short-distance cutoff, $\varphi_{c,s}=(\varphi_\uparrow\pm\varphi_\downarrow)/\sqrt2$ and $\theta_{c,s}$ are dual fields. The velocities satisfy $v_{c,s}=v^*+O(U)$. Repulsive spin backscattering is marginally irrelevant, leaving a gapless spin sector. In the charge sector,
\begin{equation}
K_c=1-\frac{UG_2}{2\pi v^*}+O(U^2).
\label{eq:BOS_Kc}
\end{equation}
Thus the umklapp cosine has dimension $2K_c<2$ and is relevant for every nonzero $G_3$ at weak positive $U$.

The charge-sector renormalization-group flow is of Kosterlitz--Thouless form. Define
\begin{equation}
x=2(1-K_c),\qquad y=\frac{U G_3}{\pi v^*}.
\label{eq:BOS_charge_KT_variables}
\end{equation}
To leading order in $U$, the one-loop flow equations are
\begin{equation}
\frac{dx}{d\ell}=y^2,\qquad \frac{dy}{d\ell}=xy.
\label{eq:BOS_charge_KT_flow}
\end{equation}
Using Eq.~\eqref{eq:BOS_Kc}, the bare value of $x$ is
\begin{equation}
x(0)=\frac{U G_2}{\pi v^*}+O(U^2).
\end{equation}
The quantity $x^2-y^2$ is invariant under the flow. Defining
\begin{equation}
r(V)=\frac{G_3(V)}{G_2(V)},
\end{equation}
integration up to the scale $\ell_*$ at which the umklapp coupling becomes of order one gives
\begin{equation}
\ell_*=\frac{\pi v^*}{U G_2(V)}\frac{\operatorname{arccosh}\left(1/|r(V)|\right)}{\sqrt{1-r(V)^2}}.
\label{eq:BOS_charge_strong_scale}
\end{equation}
Consequently, the weak-coupling bulk charge gap is
\begin{equation}
\Delta_c(V,U)\simeq\Lambda\exp\left[-\frac{B(V)}{U}\right].
\label{eq:BOS_weak_charge_gap}
\end{equation}
Here
\begin{equation}
B(V)=\frac{\pi v^*}{G_2(V)}\frac{\operatorname{arccosh}\left(1/|r(V)|\right)}{\sqrt{1-r(V)^2}},\qquad r(V)=\frac{G_3(V)}{G_2(V)}.
\label{eq:BOS_gap_coefficient}
\end{equation}
Here $\Lambda$ is a nonuniversal ultraviolet scale. The lattice spacing is set to one in these expressions.

At weak $V$, away from quasiperiodic channel resonances, the Fermi-level envelope can be approximated by a phase-only modulation,
\begin{equation}
u(\vartheta)\simeq e^{-i\alpha(V)\sin\vartheta},\qquad \mathcal N_u\simeq1.
\label{eq:BOS_phase_only_envelope}
\end{equation}
Here $\alpha(V)=K_c w(V)/(v^*Q)$, where $w(V)$ is the effective smooth forward-scattering amplitude generated by the quasiperiodic potential. In the simplest continuum identification, $w(V)=V$ in units where the lattice spacing is one. Substitution into Eq.~\eqref{eq:BOS_gology} gives
\begin{equation}
G_2\simeq1,\qquad G_3\simeq\left\langle e^{-4i\alpha(V)\sin\vartheta}\right\rangle_\vartheta=J_0\left(4\alpha(V)\right).
\label{eq:BOS_bessel_limit}
\end{equation}
Therefore, $r(V)\simeq J_0\left(4\alpha(V)\right)$. Substituting this result into the full Kosterlitz--Thouless gap equation gives
\begin{equation}
\Delta_c^{\rm ph}(V,U)\simeq\Lambda\exp\left[-\frac{\pi v^*}{U}\frac{\operatorname{arccosh}\!\left(1/\left|J_0(4\alpha(V))\right|\right)}{\sqrt{1-J_0(4\alpha(V))^2}}\right].
\label{eq:BOS_bessel_gap}
\end{equation}
The sign of $J_0(4\alpha)$ determines the sign of the effective umklapp coupling and selects between the two pinning patterns, but it does not affect the magnitude of the bulk charge gap. This is why the absolute value appears in the argument of the $\operatorname{arccosh}$. At a simple zero of the Bessel function, $J_0(4\alpha(V_*))=0$, the full expression gives $\Delta_c\to0$. For $V$ close to $V_*$, the asymptotic relation $\operatorname{arccosh}(1/|r|)\simeq\ln(2/|r|)$ with $r=J_0(4\alpha(V))$ gives
\begin{equation}
\Delta_c^{\rm ph}\propto\left|J_0\left(4\alpha(V)\right)\right|^{\pi v^*/U}.
\label{eq:BOS_bessel_gap_asymptotic}
\end{equation}

At a simple zero $V_j^*$ of the effective umklapp coupling, $G_3(V_j^*)=0$, the charge gap closes as
\begin{equation}
\Delta_c\propto|G_3(V)|^{1/(2-2K_c)}\propto|V-V_j^*|^{1/(2-2K_c)}.
\label{eq:BOS_gaussian_gap_closing}
\end{equation}
Thus the Gaussian transitions occur at the zeros of the renormalized umklapp coupling. At finite $U$, higher-order interaction processes can shift these transitions away from the zeros of the bare function $G_3(V)$.

The sign of $G_3$ selects the pinning minima,
\begin{equation}
G_3>0:\quad\varphi_c=\frac{(2m+1)\pi}{\sqrt8},\qquad
G_3<0:\quad\varphi_c=\frac{2m\pi}{\sqrt8}.
\end{equation}
The smooth excess density is $\delta\rho=-\sqrt2\,\partial_x\varphi_c/\pi$. Comparing this with the bound density $\delta\rho=-\partial_xP$ identifies $P=\sqrt2\,\varphi_c/\pi+C\pmod1$, where $C$ fixes the polarization reference. The two pinning patterns differ by $|\Delta\varphi_c|=\pi/\sqrt8$, and therefore by $\Delta P=1/2\pmod1$. Fixing the reference at the ordinary Hubbard MI at $V=0$ gives
\begin{equation}
G_3>0:\ P=0,\qquad G_3<0:\ P=1/2\pmod1.
\label{eq:BOS_polarization}
\end{equation}
At a tuned zero of the renormalized first umklapp, the gap closes according to Eq.~\eqref{eq:BOS_gaussian_gap_closing}. The next harmonic has scaling dimension $8K_c\simeq8$ and is irrelevant at weak coupling, so it does not reopen the gap at the Gaussian transition. The zeros of the noninteracting function $G_3(V)$ locate the transitions to leading order at small positive $U$. Higher-order interaction corrections can shift their positions at finite $U$.

\subsection{Hierarchy and critical scaling}
\label{BOS:sec:zero-cancellation}
\label{BOS:sec:zero-accumulation}
The sign changes can be expressed directly in terms of the Fourier coefficients of $u^2$. Writing $d_\ell=\sum_m c_mc_{\ell-m}$ gives
\begin{equation}
\mathcal N_u^2G_2=\sum_\ell d_\ell^2,\qquad
\mathcal N_u^2G_3=\sum_\ell(-1)^\ell d_\ell^2.
\label{BOS:eq:zero-G3-sum}
\end{equation}
Even and odd harmonics compete in $G_3$, while their nonnegative weights add in $G_2$. The calculated zeros $V_j^*$, indexed by $j=1,2,\ldots$ in increasing order of $V$, begin near $V/t=0.81,1.55,1.89,1.97$, producing the alternating polarization intervals in the yellow box in Fig.~1(c) and its enlargement in Fig.~1(f).

The index $j$ labels successive transitions, whereas $n$ denotes the real-space separation of the resonant sites at strong coupling. The channels closest to the opposite Fermi point satisfy $mQ\simeq\pi\pmod{2\pi}$. For the golden mean, their successive record indices are $m_j=F_{3j}/2=1,4,17,\ldots$, with $m_{j+1}/m_j\to\tau^3$. The localization estimate $m_j\gamma(V_j^*)\sim1$ gives $\delta_j=2-V_j^*/t\propto m_j^{-1}$ near criticality and hence $\delta_{j+1}/\delta_j\to\tau^{-3}$, in agreement with the resolved numerical zeros. The detailed Fourier sum determines the sign and location of each zero. Matching this hierarchy to the special strong-coupling orders motivates the connections in Fig.~1, rather than proving their continuation through intermediate coupling.

The enhancement in Fig.~3(b) follows from the real-space IPR. For the normalized noninteracting single-particle Fermi-level state, $\sum_j|\psi_F(j)|^2=1$, the finite-size vertex satisfies
\begin{equation}
G_{2,N}=N P_2(N),\qquad P_2(N)=\sum_j|\psi_F(j)|^4.
\label{BOS:eq:ipr-overlap-relation}
\end{equation}
The crossover form $P_2(N,\delta)=N^{-D_2}\mathcal F(N/\xi)$, with $\xi\propto\delta^{-1}$, must recover $P_2\propto1/N$ for $N\gg\xi$. It gives
\begin{equation}
G_2\propto\delta^{-\kappa},\qquad \kappa=1-D_2\simeq0.39.
\label{BOS:eq:kappa_D2}
\end{equation}
The independent IPR calculation is given in Sec.~\ref{RG:sec:critical-interaction}. At the resolved peaks, $|G_3|$ has the same enhancement within numerical accuracy, with fitted powers approximately $0.38$ and $0.39$ for $|G_3|$ and $G_2$. The ratio $UG_2/(\pi v^*)$ is the dimensionless charge coupling appearing in $1-K_c=UG_2/(2\pi v^*)+\order(U^2)$ [Eq.~\eqref{eq:BOS_Kc}]: it compares the dressed interaction with the low-energy kinetic scale. Using the peaks of $U|G_3|/(\pi v^*)$ gives the same exponent. Combining this enhancement with $v^*/t\propto\delta^{z-1}$ yields $UG_2/(\pi v^*)\propto(U/t)\delta^{-(z-D_2)}$, consistent with the interaction exponent derived in Sec.~\ref{RG:sec:critical-interaction}.

\subsection{Spin correlations}
\label{sec:BOS_spin_harmonics}
The weak-coupling spin theory is gapless on both sides of the MI--TMI$_1$ transition, but the physical spin operator depends on the pinned charge field. Its leading staggered part has the form
\begin{equation}
S^z_{j,\rm stag}\propto\frac{(-1)^j}{\mathcal N_u}
\left[\operatorname{Re}(u^2)\sin(\sqrt2\varphi_c)
-\operatorname{Im}(u^2)\cos(\sqrt2\varphi_c)\right]
\sin(\sqrt2\varphi_s).
\label{eq:BOS_spin_quadratures}
\end{equation}
The MI pinning selects $\operatorname{Re}(u^2)$, while TMI$_1$ selects $\operatorname{Im}(u^2)$. Since $u(\vartheta+\pi)=u^*(\vartheta)$, these contain only even and odd harmonics, respectively. The allowed leading staggered wavevectors are consequently
\begin{equation}
k_{\rm MI}=\pi+2mQ,\qquad
k_{\rm TMI}=\pi+(2m+1)Q\pmod{2\pi}.
\label{eq:BOS_spin_wavevectors}
\end{equation}
The MI includes $k=\pi$. In TMI$_1$, the first allowed pair $\pi\pm Q$ folds to $k_* =\pi\tau^{-3}$ and $2\pi-k_*$, as observed in Fig.~\ref{fig:SUP_spin_transition}. The Fourier weights determine which allowed harmonic is largest. This argument concerns the leading long-distance staggered correlations beyond the charge correlation length. It agrees with the strong-coupling estimate: Eq.~\eqref{SC:eq:SUP_atomic_fractions} gives $\rho_1=\tau^{-3}$ at the TMI$_1$ resonance, so antiferromagnetic correlations among the diluted spins have wavevector $\pi\rho_1=k_*$.
\FloatBarrier

\clearpage

\section{Boundary modes in \textup{TMI}$_1$ phase}
\label{sec:SUP_EDGES}

\subsection{Strong-coupling boundary picture}
\label{subsec:SUP_EDGES_BOUNDARY_CHARGES}

At large $U/t$ and $V/t$, the charge resonance that opens the TMI$_1$ gap also gives a simple picture of its boundary charges, providing an explicit example of the sketch in Fig.~1(b) of the main text. 

For $j=1,\ldots,N$, reflection $j\mapsto N+1-j$ sends $\phi$ to $-\phi-2\pi\tau(N+1)$. Thus the potential is reflection symmetric at
\begin{equation}
\phi_R=-\pi\tau(N+1)\pmod\pi.
\label{eq:SUP_phi_R}
\end{equation}

\begin{figure}[htbp]
\centering
\includegraphics[width=0.8\linewidth]{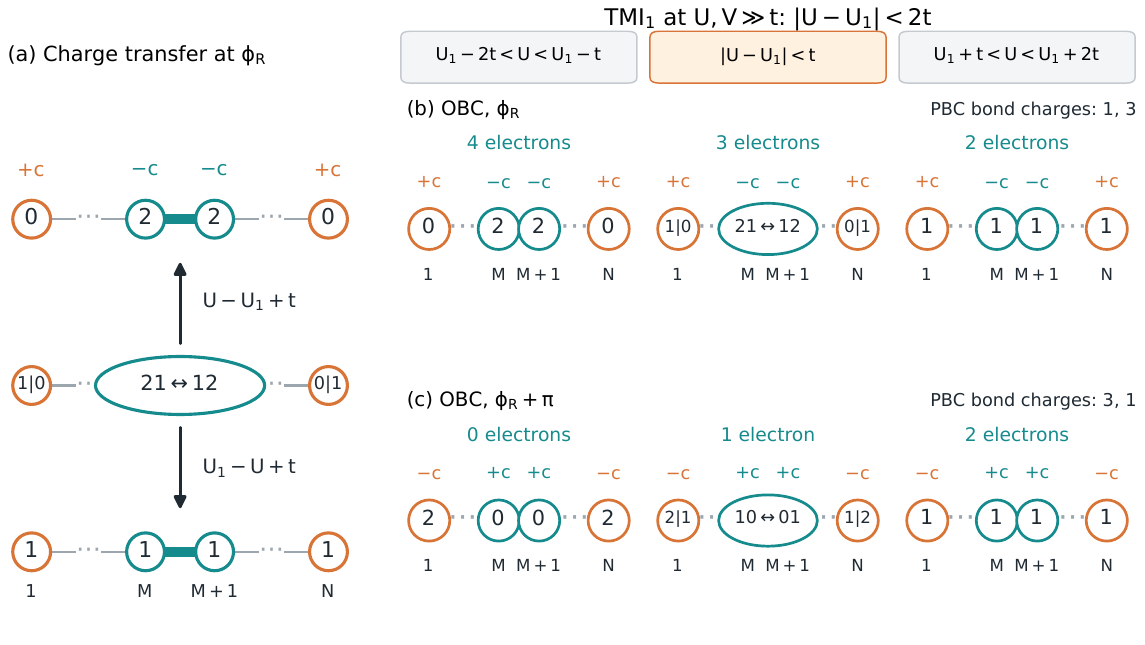}
\caption{Leading-order OBC charge configurations in TMI$_1$ at $U,V\gg t$. (a) At $\phi_R$, the arrows give the energy costs of transferring an electron between an endpoint and the central bond, at fixed total particle number. Both costs are positive for $|U-U_1|<t$, making the central configuration the ground-state. (b,c) Favored configurations across the bulk interval $|U-U_1|<2t$ at $\phi_R$ and $\phi_R+\pi$. Here $M=N/2$, and $\pm c$ label the on-site potentials. Numbers in circles denote  occupations. Ellipses indicate resonant configurations mixed by hopping. In the middle configurations, the alternatives are written directly inside the endpoint circles: choosing the entries before both vertical bars gives $10$ in (a,b) and $21$ in (c), while choosing the entries after both bars gives $01$ and $12$, respectively. The PBC bond charges refer to $(N,1)$ and $(M,M+1)$, respectively. }
\label{fig:SUP_obc_intervals}
\end{figure}

Figure~\ref{fig:SUP_obc_intervals} summarizes the boundary configurations. At the first reflection phase, the endpoints have potential $+c$ and the central sites $M,M+1$ have potential $-c$, with $M=N/2$ and $c=V|\cos(\pi\tau)|$. Throughout the bulk TMI$_1$ interval $|U-U_1|<2t$, with $U_1=2c$, the bond $(N,1)$ under PBC contains one electron and the central bond contains three. At the reflection phase $\phi_R$, the two sites on each bond are equivalent, so hopping selects resonant states with mean occupations $(1/2,1/2)$ on the upper occupation threshold bond and $(3/2,3/2)$ on the lower occupation threshold bond. Cutting the $(N,1)$  bond removes the direct coupling between the end sites. Because of this, the remaining electron can occupy either end, giving the distinct configurations $10$ and $01$ illustrated in Fig.~\ref{fig:SUP_obc_intervals}(a,b), which have the same energy at $\phi_R$. Relative to the intact bond, these configurations carry boundary excesses $(+1/2,-1/2)$ and $(-1/2,+1/2)$, respectively.

The arrows in Fig.~\ref{fig:SUP_obc_intervals}(a) compare OBC configurations with the same total particle number. The middle configuration we just discussed remains favored for $|U-U_1|<t$: transferring the endpoint electron to the central bond costs $U-U_1+t$, while the reverse transfer costs $U_1-U+t$.

The OBC lowest-energy charge configuration changes in the intervals $t<|U-U_1|<2t$ (although the PBC configuration does not) due to either of the energy costs illustrated in  Fig.~\ref{fig:SUP_obc_intervals}(a) becoming negative. Nonetheless,   as illustrated in Fig.~\ref{fig:SUP_obc_intervals}(b), fractional boundary charges persist in this case: for $U<U_1-t$, both endpoints are empty, giving boundary excesses $(-1/2,-1/2)$, while for $U>U_1+t$, both are singly occupied, giving $(+1/2,+1/2)$. At the other reflection phase, particle--hole symmetry, Eq.~\eqref{eq:SUP_PH_covariance}, exchanges electrons and holes, giving the configurations in Fig.~\ref{fig:SUP_obc_intervals}(c). 
The fractional boundary charges extend to intermediate and weak coupling. We will study the general case, including the other TMI phases, in detail in a separate work.

\FloatBarrier

\subsection{Vanishing many-body Chern number}
\label{sec:SUP_Chern}
In the noninteracting Aubry--Andr\'e model, the family of Hamiltonians obtained by varying $\phi$ can be viewed as momentum slices of a two-dimensional Harper-Hofstadter model, with $\phi$ playing the role of momentum in the additional direction. This dimensional extension is a standard route to higher-dimensional topology in quasiperiodic systems: a one-dimensional quasiperiodic family can carry a two-dimensional Chern number and exhibit boundary spectral flow as $\phi$ varies~\cite{Kraus2012Pumping}.

For an interacting chain, we use the many-body ground state under the boundary twist $\theta$ in place of crystal momentum~\cite{NiuThouless1984Transport}. Since both $\theta$ and $\phi$ are periodic, they define a parameter torus.

For a nondegenerate ring ground state $|\Psi(\theta,\phi)\rangle$ isolated for all $(\theta,\phi)$, the Berry connection $\mathcal A_a$ ($a=\theta,\phi$), Berry curvature $F_{\theta\phi}$, and Chern number are defined by
\begin{equation}
\mathcal A_a=i\langle\Psi|\partial_a\Psi\rangle,
\qquad F_{\theta\phi}=\partial_\theta\mathcal A_\phi-\partial_\phi\mathcal A_\theta,
\qquad C=\frac1{2\pi}\int_0^{2\pi}d\theta\int_0^{2\pi}d\phi\,F_{\theta\phi}.
\end{equation}
The unitary particle--hole transformation in Eq.~\eqref{eq:SUP_PH_covariance} maps the half-filled sector to itself and sends $(\theta,\phi)$ to $(-\theta,\phi+\pi)$. Its parameter-independent action on the states gives directly
\begin{equation}
F_{\theta\phi}(\theta,\phi)=-F_{\theta\phi}(-\theta,\phi+\pi),
\qquad C=0.
\label{eq:SUP_C_zero}
\end{equation}
Thus, the many-body Chern number vanishes whenever it is defined.

\FloatBarrier

\ifdefined\CombinedPaper
\else
\bibliographystyle{apsrev4-1}
\bibliography{refs}

@article{AubryAndre,
author = {Aubry, Serge and Andr{\'{e}}, Gilles},
journal = {Proceedings, VIII International Colloquium on Group-Theoretical Methods in Physics},
title = {{Analyticity breaking and Anderson localization in incommensurate lattices}},
volume = {3},
year = {1980}
}

@article{Lieb1989TwoTheorems,
  title = {Two theorems on the Hubbard model},
  author = {Lieb, Elliott H.},
  journal = {Phys. Rev. Lett.},
  volume = {62},
  issue = {10},
  pages = {1201--1204},
  numpages = {4},
  year = {1989},
  month = {Mar},
  publisher = {American Physical Society},
  doi = {10.1103/PhysRevLett.62.1201},
  url = {https://link.aps.org/doi/10.1103/PhysRevLett.62.1201}
}

@article{PhysRevB.109.014211,
  title = {Short-range interactions are irrelevant at the quasiperiodicity-driven Luttinger liquid to Anderson glass transition},
  author = {Gon{\ifmmode \mbox{\c{c}}\else \c{c}\fi{}}alves, Miguel and Pixley, J. H. and Amorim, B. and Castro, Eduardo V. and Ribeiro, Pedro},
  journal = {Phys. Rev. B},
  volume = {109},
  issue = {1},
  pages = {014211},
  numpages = {18},
  year = {2024},
  month = {Jan},
  publisher = {American Physical Society},
  doi = {10.1103/PhysRevB.109.014211},
  url = {https://link.aps.org/doi/10.1103/PhysRevB.109.014211}
}

@article{goncalves2023incommensurability,
  author = {Gonçalves, Miguel and Amorim, Bruno and Riche, Flavio and Castro, Eduardo V. and Ribeiro, Pedro},
  title = {{Incommensurability enabled quasi-fractal order in 1D narrow-band moiré systems}},
  journal = {Nature Phys.},
  volume = {20},
  pages = {1933--1940},
  year = {2024},
  doi = {10.1038/s41567-024-02662-2},
  url = {https://doi.org/10.1038/s41567-024-02662-2},
}

@article{RG_paper,
  author = {Gonçalves, Miguel and Amorim, B. and Castro, Eduardo V. and Ribeiro, Pedro},
  title = {{Renormalization group theory of one-dimensional quasiperiodic lattice models with commensurate approximants}},
  journal = {Phys. Rev. B},
  volume = {108},
  pages = {L100201},
  year = {2023},
  doi = {10.1103/physrevb.108.l100201},
  url = {https://doi.org/10.1103/physrevb.108.l100201},
}

@article{10.21468/SciPostPhys.13.3.046,
	title={{Hidden dualities in 1D quasiperiodic lattice models}},
	author={Miguel Gonçalves and Bruno Amorim and Eduardo V. Castro and Pedro Ribeiro},
	journal={SciPost Phys.},
	volume={13},
	pages={046},
	year={2022},
	publisher={SciPost},
	doi={10.21468/SciPostPhys.13.3.046},
	url={https://scipost.org/10.21468/SciPostPhys.13.3.046},
}

@article{itensorpaper,
    title={{The ITensor Software Library for Tensor Network Calculations}},
    author={Matthew Fishman and Steven R. White and E. Miles Stoudenmire},
    journal={SciPost Phys. Codebases},
    pages={4},
    year={2022},
    publisher={SciPost},
    doi={10.21468/SciPostPhysCodeb.4},
    url={https://scipost.org/10.21468/SciPostPhysCodeb.4}
}

@article{PhysRevLett.82.370,
  title = {Electron Localization in the Insulating State},
  author = {Resta, Raffaele and Sorella, Sandro},
  journal = {Phys. Rev. Lett.},
  volume = {82},
  issue = {2},
  pages = {370--373},
  numpages = {0},
  year = {1999},
  month = {Jan},
  publisher = {American Physical Society},
  doi = {10.1103/PhysRevLett.82.370},
  url = {https://link.aps.org/doi/10.1103/PhysRevLett.82.370}
}

@article{PhysRevLett.83.3908,
  title = {Correlated Fermions in a One-Dimensional Quasiperiodic Potential},
  author = {Vidal, Julien and Mouhanna, Dominique and Giamarchi, Thierry},
  journal = {Phys. Rev. Lett.},
  volume = {83},
  issue = {19},
  pages = {3908--3911},
  numpages = {0},
  year = {1999},
  month = {Nov},
  publisher = {American Physical Society},
  doi = {10.1103/PhysRevLett.83.3908},
  url = {https://link.aps.org/doi/10.1103/PhysRevLett.83.3908}
}

@article{PhysRevB.65.014201,
  title = {Interacting fermions in self-similar potentials},
  author = {Vidal, Julien and Mouhanna, Dominique and Giamarchi, Thierry},
  journal = {Phys. Rev. B},
  volume = {65},
  issue = {1},
  pages = {014201},
  numpages = {15},
  year = {2001},
  month = {Nov},
  publisher = {American Physical Society},
  doi = {10.1103/PhysRevB.65.014201},
  url = {https://link.aps.org/doi/10.1103/PhysRevB.65.014201}
}

@article{Agrawal2020,
author={Agrawal, Utkarsh
and Gopalakrishnan, Sarang
and Vasseur, Romain},
title={Universality and quantum criticality in quasiperiodic spin chains},
journal={Nature Communications},
year={2020},
month={May},
day={06},
volume={11},
number={1},
pages={2225},
issn={2041-1723},
doi={10.1038/s41467-020-15760-5},
url={https://doi.org/10.1038/s41467-020-15760-5}
}

@article{PhysRevLett.126.036803,
  title = {Moir\'e versus Mott: Incommensuration and Interaction in One-Dimensional Bichromatic Lattices},
  author = {Vu, DinhDuy and Das Sarma, S.},
  journal = {Phys. Rev. Lett.},
  volume = {126},
  issue = {3},
  pages = {036803},
  numpages = {5},
  year = {2021},
  month = {Jan},
  publisher = {American Physical Society},
  doi = {10.1103/PhysRevLett.126.036803},
  url = {https://link.aps.org/doi/10.1103/PhysRevLett.126.036803}
}

@article{PhysRevA.78.023628,
  title = {Quasiperiodic Bose-Hubbard model and localization in one-dimensional cold atomic gases},
  author = {Roux, G. and Barthel, T. and McCulloch, I. P. and Kollath, C. and Schollw\"ock, U. and Giamarchi, T.},
  journal = {Phys. Rev. A},
  volume = {78},
  issue = {2},
  pages = {023628},
  numpages = {18},
  year = {2008},
  month = {Aug},
  publisher = {American Physical Society},
  doi = {10.1103/PhysRevA.78.023628},
  url = {https://link.aps.org/doi/10.1103/PhysRevA.78.023628}
}

@article{PhysRevB.65.115114,
  title = {Interacting particles at a metal-insulator transition},
  author = {Schuster, Cosima and R\"omer, Rudolf A. and Schreiber, Michael},
  journal = {Phys. Rev. B},
  volume = {65},
  issue = {11},
  pages = {115114},
  numpages = {7},
  year = {2002},
  month = {Mar},
  publisher = {American Physical Society},
  doi = {10.1103/PhysRevB.65.115114},
  url = {https://link.aps.org/doi/10.1103/PhysRevB.65.115114}
}

@article{PhysRevB.101.174203,
  title = {Critical properties of the ground-state localization-delocalization transition in the many-particle Aubry-Andr\'e model},
  author = {Cookmeyer, Taylor and Motruk, Johannes and Moore, Joel E.},
  journal = {Phys. Rev. B},
  volume = {101},
  issue = {17},
  pages = {174203},
  numpages = {14},
  year = {2020},
  month = {May},
  publisher = {American Physical Society},
  doi = {10.1103/PhysRevB.101.174203},
  url = {https://link.aps.org/doi/10.1103/PhysRevB.101.174203}
}

@article{PhysRevLett.115.180401,
  title = {Localization of Interacting Fermions in the Aubry-Andr\'e Model},
  author = {Mastropietro, Vieri},
  journal = {Phys. Rev. Lett.},
  volume = {115},
  issue = {18},
  pages = {180401},
  numpages = {5},
  year = {2015},
  month = {Oct},
  publisher = {American Physical Society},
  doi = {10.1103/PhysRevLett.115.180401},
  url = {https://link.aps.org/doi/10.1103/PhysRevLett.115.180401}
}

@article{Mastropietro2017,
author = {Mastropietro, Vieri},
doi = {10.1007/s00220-016-2773-x},
issn = {1432-0916},
journal = {Communications in Mathematical Physics},
number = {1},
pages = {283--309},
title = {{Localization in Interacting Fermionic Chains with Quasi-Random Disorder}},
url = {https://doi.org/10.1007/s00220-016-2773-x},
volume = {351},
year = {2017}
}

@book{giamarchi2004quantum,
  title={Quantum Physics in One Dimension},
  author={Giamarchi, T.},
  isbn={9780198525004},
  lccn={2004299020},
  series={International Series of Monographs on Physics},
  url={https://books.google.pt/books?id=1MwTDAAAQBAJ},
  year={2004},
  publisher={Clarendon Press}
}

@article{PhysRevLett.91.080403,
  title = {Atomic Bose and Anderson Glasses in Optical Lattices},
  author = {Damski, B. and Zakrzewski, J. and Santos, L. and Zoller, P. and Lewenstein, M.},
  journal = {Phys. Rev. Lett.},
  volume = {91},
  issue = {8},
  pages = {080403},
  numpages = {4},
  year = {2003},
  month = {Aug},
  publisher = {American Physical Society},
  doi = {10.1103/PhysRevLett.91.080403},
  url = {https://link.aps.org/doi/10.1103/PhysRevLett.91.080403}
}

@article{PhysRevA.68.023604,
  title = {Phase diagram of bosonic atoms in two-color superlattices},
  author = {Roth, Robert and Burnett, Keith},
  journal = {Phys. Rev. A},
  volume = {68},
  issue = {2},
  pages = {023604},
  numpages = {17},
  year = {2003},
  month = {Aug},
  publisher = {American Physical Society},
  doi = {10.1103/PhysRevA.68.023604},
  url = {https://link.aps.org/doi/10.1103/PhysRevA.68.023604}
}

@article{PhysRevA.77.063605,
  title = {Bosons in one-dimensional incommensurate superlattices},
  author = {Roscilde, Tommaso},
  journal = {Phys. Rev. A},
  volume = {77},
  issue = {6},
  pages = {063605},
  numpages = {21},
  year = {2008},
  month = {Jun},
  publisher = {American Physical Society},
  doi = {10.1103/PhysRevA.77.063605},
  url = {https://link.aps.org/doi/10.1103/PhysRevA.77.063605}
}

@article{PhysRevA.78.013625,
  title = {Phase diagram and momentum distribution of an interacting Bose gas in a bichromatic lattice},
  author = {Deng, Xiaolong and Citro, R. and Minguzzi, A. and Orignac, E.},
  journal = {Phys. Rev. A},
  volume = {78},
  issue = {1},
  pages = {013625},
  numpages = {9},
  year = {2008},
  month = {Jul},
  publisher = {American Physical Society},
  doi = {10.1103/PhysRevA.78.013625},
  url = {https://link.aps.org/doi/10.1103/PhysRevA.78.013625}
}

@article{Resta,
  author = {Resta, Raffaele},
  title = {Quantum-Mechanical Position Operator in Extended Systems},
  journal = {Phys. Rev. Lett.},
  volume = {80},
  pages = {1800--1803},
  year = {1998},
  doi = {10.1103/PhysRevLett.80.1800}
}

@article{Kraus2012Pumping,
  author = {Kraus, Yaacov E. and Lahini, Yoav and Ringel, Zohar and Verbin, Mor and Zilberberg, Oded},
  title = {Topological States and Adiabatic Pumping in Quasicrystals},
  journal = {Phys. Rev. Lett.},
  volume = {109},
  pages = {106402},
  year = {2012},
  doi = {10.1103/PhysRevLett.109.106402},
  url = {https://doi.org/10.1103/PhysRevLett.109.106402}
}

@incollection{senechal2004introduction,
  title={An introduction to bosonization},
  author={S{\'e}n{\'e}chal, David},
  booktitle={Theoretical Methods for Strongly Correlated Electrons},
  pages={139--186},
  year={2004},
  publisher={Springer}
}

@article{voit1995one,
  title={One-dimensional Fermi liquids},
  author={Voit, Johannes},
  journal={Reports on Progress in Physics},
  volume={58},
  number={9},
  pages={977--1116},
  year={1995}
}

@misc{itensorsjl,
    author       = {{ITensor developers}},
    title        = {{ITensors.jl}},
    howpublished = {\url{https://github.com/ITensor/ITensors.jl}},
    note         = {Version 0.9.6}
}

@misc{itensormpsjl,
    author       = {{ITensor developers}},
    title        = {{ITensorMPS.jl}},
    howpublished = {\url{https://github.com/ITensor/ITensorMPS.jl}},
    note         = {Version 0.3.17}
}

@article{Shankar,
  author = {Shankar, R.},
  title = {Renormalization-group approach to interacting fermions},
  journal = {Rev. Mod. Phys.},
  volume = {66},
  number = {1},
  pages = {129--192},
  year = {1994},
  doi = {10.1103/RevModPhys.66.129},
  url = {https://doi.org/10.1103/RevModPhys.66.129}
}

@article{NiuThouless1984Transport,
 author = {Niu, Q. and Thouless, D. J.},
 title = {Quantised adiabatic charge transport in the presence of substrate disorder and many-body interaction},
 journal = {J. Phys. A: Math. Gen.},
 volume = {17},
 pages = {2453--2462},
 year = {1984},
 doi = {10.1088/0305-4470/17/12/016}
}

@article{LiebWu1968,
  author = {Lieb, Elliott H. and Wu, F. Y.},
  title = {Absence of Mott Transition in an Exact Solution of the Short-Range, One-Band Model in One Dimension},
  journal = {Phys. Rev. Lett.},
  volume = {20},
  pages = {1445--1448},
  year = {1968},
  doi = {10.1103/PhysRevLett.20.1445},
  url = {https://doi.org/10.1103/PhysRevLett.20.1445}
}

@article{PhysRevB.110.165117,
  author = {Chi, Runze and Yu, Josephine J. and Murthy, Chaitanya and Xiang, T.},
  title = {Luttinger liquid phase in the {Aubry--Andr\'e Hubbard} chain},
  journal = {Phys. Rev. B},
  volume = {110},
  pages = {165117},
  year = {2024},
  doi = {10.1103/PhysRevB.110.165117},
  url = {https://doi.org/10.1103/PhysRevB.110.165117}
}

@article{PhysRevLett.86.1331,
  author = {Hida, Kazuo},
  title = {Quasiperiodic Hubbard Chains},
  journal = {Phys. Rev. Lett.},
  volume = {86},
  pages = {1331--1334},
  year = {2001},
  doi = {10.1103/PhysRevLett.86.1331},
  url = {https://doi.org/10.1103/PhysRevLett.86.1331}
}

@article{PhysRevLett.125.060401,
  author = {Yao, Hepeng and Giamarchi, Thierry and Sanchez-Palencia, Laurent},
  title = {{Lieb--Liniger} Bosons in a Shallow Quasiperiodic Potential: {Bose} Glass Phase and Fractal {Mott} Lobes},
  journal = {Phys. Rev. Lett.},
  volume = {125},
  pages = {060401},
  year = {2020},
  doi = {10.1103/PhysRevLett.125.060401},
  url = {https://doi.org/10.1103/PhysRevLett.125.060401}
}

@article{PhysRevLett.133.123401,
  author = {Yao, Hepeng and Tanzi, Luca and Sanchez-Palencia, Laurent and Giamarchi, Thierry and Modugno, Giovanni and D'Errico, Chiara},
  title = {Mott Transition for a {Lieb--Liniger} Gas in a Shallow Quasiperiodic Potential: Delocalization Induced by Disorder},
  journal = {Phys. Rev. Lett.},
  volume = {133},
  pages = {123401},
  year = {2024},
  doi = {10.1103/PhysRevLett.133.123401},
  url = {https://doi.org/10.1103/PhysRevLett.133.123401}
}

@article{Giamarchi1997Mott,
  author = {Giamarchi, Thierry},
  title = {Mott transition in one dimension},
  journal = {Physica B},
  volume = {230--232},
  pages = {975--980},
  year = {1997},
  doi = {10.1016/S0921-4526(96)00768-5},
  url = {https://doi.org/10.1016/S0921-4526(96)00768-5}
}

@article{Harper1955,
  author = {Harper, P. G.},
  title = {Single Band Motion of Conduction Electrons in a Uniform Magnetic Field},
  journal = {Proc. Phys. Soc. A},
  volume = {68},
  pages = {874--878},
  year = {1955},
  doi = {10.1088/0370-1298/68/10/304},
  url = {https://doi.org/10.1088/0370-1298/68/10/304},
}

@article{Hofstadter1976,
  author = {Hofstadter, Douglas R.},
  title = {Energy levels and wave functions of Bloch electrons in rational and irrational magnetic fields},
  journal = {Phys. Rev. B},
  volume = {14},
  pages = {2239--2249},
  year = {1976},
  doi = {10.1103/PhysRevB.14.2239},
  url = {https://doi.org/10.1103/PhysRevB.14.2239},
}

@article{Roati2008,
  author = {Roati, Giacomo and D'Errico, Chiara and Fallani, Leonardo and Fattori, Marco and Fort, Chiara and Zaccanti, Matteo and Modugno, Giovanni and Modugno, Michele and Inguscio, Massimo},
  title = {Anderson localization of a non-interacting Bose--Einstein condensate},
  journal = {Nature},
  volume = {453},
  pages = {895--898},
  year = {2008},
  doi = {10.1038/nature07071},
  url = {https://doi.org/10.1038/nature07071},
}

@article{Fallani2007,
  author = {Fallani, L. and Lye, J. E. and Guarrera, V. and Fort, C. and Inguscio, M.},
  title = {Ultracold Atoms in a Disordered Crystal of Light: Towards a Bose Glass},
  journal = {Phys. Rev. Lett.},
  volume = {98},
  pages = {130404},
  year = {2007},
  doi = {10.1103/PhysRevLett.98.130404},
  url = {https://doi.org/10.1103/PhysRevLett.98.130404},
}

@article{Schreiber2015,
  author = {Schreiber, Michael and Hodgman, Sean S. and Bordia, Pranjal and L{\"u}schen, Henrik P. and Fischer, Mark H. and Vosk, Ronen and Altman, Ehud and Schneider, Ulrich and Bloch, Immanuel},
  title = {Observation of many-body localization of interacting fermions in a quasirandom optical lattice},
  journal = {Science},
  volume = {349},
  pages = {842--845},
  year = {2015},
  doi = {10.1126/science.aaa7432},
  url = {https://doi.org/10.1126/science.aaa7432},
}

@article{KrausZilberberg2012Equivalence,
  author = {Kraus, Yaacov E. and Zilberberg, Oded},
  title = {Topological Equivalence between the Fibonacci Quasicrystal and the Harper Model},
  journal = {Phys. Rev. Lett.},
  volume = {109},
  pages = {116404},
  year = {2012},
  doi = {10.1103/PhysRevLett.109.116404},
  url = {https://doi.org/10.1103/PhysRevLett.109.116404},
}

@article{Jitomirskaya1999,
  author = {Jitomirskaya, Svetlana Ya.},
  title = {Metal-insulator transition for the almost Mathieu operator},
  journal = {Ann. of Math.},
  volume = {150},
  pages = {1159--1175},
  year = {1999},
  doi = {10.2307/121066},
  url = {https://doi.org/10.2307/121066},
}

@article{AvilaJitomirskaya2009,
  author = {Avila, Artur and Jitomirskaya, Svetlana},
  title = {The Ten Martini Problem},
  journal = {Ann. of Math.},
  volume = {170},
  pages = {303--342},
  year = {2009},
  doi = {10.4007/annals.2009.170.303},
  url = {https://doi.org/10.4007/annals.2009.170.303},
}

@article{BiddleDasSarma2010,
  author = {Biddle, J. and Das Sarma, S.},
  title = {Predicted Mobility Edges in One-Dimensional Incommensurate Optical Lattices: An Exactly Solvable Model of Anderson Localization},
  journal = {Phys. Rev. Lett.},
  volume = {104},
  pages = {070601},
  year = {2010},
  doi = {10.1103/PhysRevLett.104.070601},
  url = {https://doi.org/10.1103/PhysRevLett.104.070601},
}

@article{GaneshanPixleyDasSarma2015,
  author = {Ganeshan, Sriram and Pixley, J. H. and Das Sarma, S.},
  title = {Nearest Neighbor Tight Binding Models with an Exact Mobility Edge in One Dimension},
  journal = {Phys. Rev. Lett.},
  volume = {114},
  pages = {146601},
  year = {2015},
  doi = {10.1103/PhysRevLett.114.146601},
  url = {https://doi.org/10.1103/PhysRevLett.114.146601},
}

@article{Liu2022Anomalous,
  author = {Liu, Tong and Xia, Xu and Longhi, Stefano and Sanchez-Palencia, Laurent},
  title = {Anomalous mobility edges in one-dimensional quasiperiodic models},
  journal = {SciPost Phys.},
  volume = {12},
  pages = {027},
  year = {2022},
  doi = {10.21468/SciPostPhys.12.1.027},
  url = {https://doi.org/10.21468/SciPostPhys.12.1.027},
}

@article{Deissler2010,
  author = {Deissler, B. and Zaccanti, M. and Roati, G. and D'Errico, C. and Fattori, M. and Modugno, M. and Modugno, G. and Inguscio, M.},
  title = {Delocalization of a disordered bosonic system by repulsive interactions},
  journal = {Nature Phys.},
  volume = {6},
  pages = {354--358},
  year = {2010},
  doi = {10.1038/nphys1635},
  url = {https://doi.org/10.1038/nphys1635},
}

@article{Tanzi2013,
  author = {Tanzi, Luca and Lucioni, Eleonora and Chaudhuri, Saptarishi and Gori, Lorenzo and Kumar, Avinash and D'Errico, Chiara and Inguscio, Massimo and Modugno, Giovanni},
  title = {Transport of a Bose Gas in 1D Disordered Lattices at the Fluid-Insulator Transition},
  journal = {Phys. Rev. Lett.},
  volume = {111},
  pages = {115301},
  year = {2013},
  doi = {10.1103/PhysRevLett.111.115301},
  url = {https://doi.org/10.1103/PhysRevLett.111.115301},
}

@article{DErrico2014,
  author = {D'Errico, Chiara and Lucioni, Eleonora and Tanzi, Luca and Gori, Lorenzo and Roux, Guillaume and McCulloch, Ian P. and Giamarchi, Thierry and Inguscio, Massimo and Modugno, Giovanni},
  title = {Observation of a Disordered Bosonic Insulator from Weak to Strong Interactions},
  journal = {Phys. Rev. Lett.},
  volume = {113},
  pages = {095301},
  year = {2014},
  doi = {10.1103/PhysRevLett.113.095301},
  url = {https://doi.org/10.1103/PhysRevLett.113.095301},
}

@article{Kohlert2019,
  author = {Kohlert, Thomas and Scherg, Sebastian and Li, Xiao and L{\"u}schen, Henrik P. and Das Sarma, S. and Bloch, Immanuel and Aidelsburger, Monika},
  title = {Observation of Many-Body Localization in a One-Dimensional System with a Single-Particle Mobility Edge},
  journal = {Phys. Rev. Lett.},
  volume = {122},
  pages = {170403},
  year = {2019},
  doi = {10.1103/PhysRevLett.122.170403},
  url = {https://doi.org/10.1103/PhysRevLett.122.170403},
}

@article{An2021,
  author = {An, Fangzhao Alex and Padavi{\'c}, Karmela and Meier, Eric J. and Hegde, Suraj and Ganeshan, Sriram and Pixley, J. H. and Vishveshwara, Smitha and Gadway, Bryce},
  title = {Interactions and Mobility Edges: Observing the Generalized Aubry-Andr{\'e} Model},
  journal = {Phys. Rev. Lett.},
  volume = {126},
  pages = {040603},
  year = {2021},
  doi = {10.1103/PhysRevLett.126.040603},
  url = {https://doi.org/10.1103/PhysRevLett.126.040603},
}

@article{Deng2009WeakBosons,
  author = {Deng, Xiaolong and Citro, Roberta and Minguzzi, Anna and Orignac, Edmond},
  title = {Superfluidity and Anderson localisation for a weakly interacting Bose gas in a quasiperiodic potential},
  journal = {Eur. Phys. J. B},
  volume = {68},
  pages = {435--441},
  year = {2009},
  doi = {10.1140/epjb/e2009-00069-7},
  url = {https://doi.org/10.1140/epjb/e2009-00069-7},
}

@article{GautierYaoSanchezPalencia2021,
  author = {Gautier, Ronan and Yao, Hepeng and Sanchez-Palencia, Laurent},
  title = {Strongly Interacting Bosons in a Two-Dimensional Quasicrystal Lattice},
  journal = {Phys. Rev. Lett.},
  volume = {126},
  pages = {110401},
  year = {2021},
  doi = {10.1103/PhysRevLett.126.110401},
  url = {https://doi.org/10.1103/PhysRevLett.126.110401},
}

@incollection{AvilaJitomirskaya2006,
  author = {Avila, Artur and Jitomirskaya, Svetlana},
  title = {Solving the Ten Martini Problem},
  booktitle = {Mathematical Physics of Quantum Mechanics},
  editor = {Asch, Joachim and Joye, Alain},
  series = {Lecture Notes in Physics},
  volume = {690},
  pages = {5--16},
  year = {2006},
  publisher = {Springer},
  address = {Berlin, Heidelberg},
  doi = {10.1007/3-540-34273-7_2},
  url = {https://doi.org/10.1007/3-540-34273-7_2}
}

@article{SoukoulisEconomou1982,
  author = {Soukoulis, C. M. and Economou, E. N.},
  title = {{Localization in One-Dimensional Lattices in the Presence of Incommensurate Potentials}},
  journal = {Phys. Rev. Lett.},
  volume = {48},
  pages = {1043--1046},
  year = {1982},
  doi = {10.1103/physrevlett.48.1043},
  url = {https://doi.org/10.1103/physrevlett.48.1043},
}

@article{KohmotoSutherlandTang1987,
  author = {Kohmoto, Mahito and Sutherland, Bill and Tang, Chao},
  title = {{Critical wave functions and a Cantor-set spectrum of a one-dimensional quasicrystal model}},
  journal = {Phys. Rev. B},
  volume = {35},
  pages = {1020--1033},
  year = {1987},
  doi = {10.1103/physrevb.35.1020},
  url = {https://doi.org/10.1103/physrevb.35.1020},
}

@article{HanThoulessHiramotoKohmoto1994,
  author = {Han, J. H. and Thouless, D. J. and Hiramoto, H. and Kohmoto, M.},
  title = {{Critical and bicritical properties of Harper's equation with next-nearest-neighbor coupling}},
  journal = {Phys. Rev. B},
  volume = {50},
  pages = {11365--11380},
  year = {1994},
  doi = {10.1103/physrevb.50.11365},
  url = {https://doi.org/10.1103/physrevb.50.11365},
}

@article{Bodyfelt2014,
  author = {Bodyfelt, Joshua D. and Leykam, Daniel and Danieli, Carlo and Yu, Xiaoquan and Flach, Sergej},
  title = {{Flatbands under Correlated Perturbations}},
  journal = {Phys. Rev. Lett.},
  volume = {113},
  pages = {236403},
  year = {2014},
  doi = {10.1103/physrevlett.113.236403},
  url = {https://doi.org/10.1103/physrevlett.113.236403},
}

@article{DanieliBodyfeltFlach2015,
  author = {Danieli, Carlo and Bodyfelt, Joshua D. and Flach, Sergej},
  title = {{Flat-band engineering of mobility edges}},
  journal = {Phys. Rev. B},
  volume = {91},
  pages = {235134},
  year = {2015},
  doi = {10.1103/physrevb.91.235134},
  url = {https://doi.org/10.1103/physrevb.91.235134},
}

@article{LiuGhoshChong2015,
  author = {Liu, Fangli and Ghosh, Somnath and Chong, Y. D.},
  title = {{Localization and adiabatic pumping in a generalized Aubry-André-Harper model}},
  journal = {Phys. Rev. B},
  volume = {91},
  pages = {014108},
  year = {2015},
  doi = {10.1103/physrevb.91.014108},
  url = {https://doi.org/10.1103/physrevb.91.014108},
}

@article{Deng2019PowerLaw,
  author = {Deng, X. and Ray, S. and Sinha, S. and Shlyapnikov, G. V. and Santos, L.},
  title = {{One-Dimensional Quasicrystals with Power-Law Hopping}},
  journal = {Phys. Rev. Lett.},
  volume = {123},
  pages = {025301},
  year = {2019},
  doi = {10.1103/physrevlett.123.025301},
  url = {https://doi.org/10.1103/physrevlett.123.025301},
}

@article{Wang2020Mosaic,
  author = {Wang, Yucheng and Xia, Xu and Zhang, Long and Yao, Hepeng and Chen, Shu and You, Jiangong and Zhou, Qi and Liu, Xiong-Jun},
  title = {{One-Dimensional Quasiperiodic Mosaic Lattice with Exact Mobility Edges}},
  journal = {Phys. Rev. Lett.},
  volume = {125},
  pages = {196604},
  year = {2020},
  doi = {10.1103/physrevlett.125.196604},
  url = {https://doi.org/10.1103/physrevlett.125.196604},
}

@article{Wang2020RamanCritical,
  author = {Wang, Yucheng and Zhang, Long and Niu, Sen and Yu, Dapeng and Liu, Xiong-Jun},
  title = {{Realization and Detection of Nonergodic Critical Phases in an Optical Raman Lattice}},
  journal = {Phys. Rev. Lett.},
  volume = {125},
  pages = {073204},
  year = {2020},
  doi = {10.1103/physrevlett.125.073204},
  url = {https://doi.org/10.1103/physrevlett.125.073204},
}

@article{Wang2022Coexisting,
  author = {Wang, Yucheng and Zhang, Long and Sun, Wei and Poon, Ting-Fung Jeffrey and Liu, Xiong-Jun},
  title = {{Quantum phase with coexisting localized, extended, and critical zones}},
  journal = {Phys. Rev. B},
  volume = {106},
  pages = {L140203},
  year = {2022},
  doi = {10.1103/physrevb.106.l140203},
  url = {https://doi.org/10.1103/physrevb.106.l140203},
}

@article{Zhou2023ExactCritical,
  author = {Zhou, Xin-Chi and Wang, Yongjian and Poon, Ting-Fung Jeffrey and Zhou, Qi and Liu, Xiong-Jun},
  title = {{Exact New Mobility Edges between Critical and Localized States}},
  journal = {Phys. Rev. Lett.},
  volume = {131},
  pages = {176401},
  year = {2023},
  doi = {10.1103/physrevlett.131.176401},
  url = {https://doi.org/10.1103/physrevlett.131.176401},
}

@article{Goncalves2023CriticalDualities,
  author = {Gonçalves, Miguel and Amorim, Bruno and Castro, Eduardo V. and Ribeiro, Pedro},
  title = {{Critical Phase Dualities in 1D Exactly Solvable Quasiperiodic Models}},
  journal = {Phys. Rev. Lett.},
  volume = {131},
  pages = {186303},
  year = {2023},
  doi = {10.1103/physrevlett.131.186303},
  url = {https://doi.org/10.1103/physrevlett.131.186303},
}

@article{Yao2019Shallow,
  author = {Yao, Hepeng and Khoudli, Hakim and Bresque, Léa and Sanchez-Palencia, Laurent},
  title = {{Critical Behavior and Fractality in Shallow One-Dimensional Quasiperiodic Potentials}},
  journal = {Phys. Rev. Lett.},
  volume = {123},
  pages = {070405},
  year = {2019},
  doi = {10.1103/physrevlett.123.070405},
  url = {https://doi.org/10.1103/physrevlett.123.070405},
}

@article{Avila2015Global,
  author = {Avila, Artur},
  title = {{Global theory of one-frequency Schrödinger operators}},
  journal = {Acta Math.},
  volume = {215},
  pages = {1--54},
  year = {2015},
  doi = {10.1007/s11511-015-0128-7},
  url = {https://doi.org/10.1007/s11511-015-0128-7},
}

@article{Shimasaki2024,
  author = {Shimasaki, Toshihiko and Prichard, Max and Kondakci, H. Esat and Pagett, Jared E. and Bai, Yifei and Dotti, Peter and Cao, Alec and Dardia, Anna R. and Lu, Tsung-Cheng and Grover, Tarun and Weld, David M.},
  title = {{Anomalous localization in a kicked quasicrystal}},
  journal = {Nature Phys.},
  volume = {20},
  pages = {409--414},
  year = {2024},
  doi = {10.1038/s41567-023-02329-4},
  url = {https://doi.org/10.1038/s41567-023-02329-4},
}

@article{Wang2022InteractionMobility,
  author = {Wang, Yunfei and Zhang, Jia-Hui and Li, Yuqing and Wu, Jizhou and Liu, Wenliang and Mei, Feng and Hu, Ying and Xiao, Liantuan and Ma, Jie and Chin, Cheng and Jia, Suotang},
  title = {{Observation of Interaction-Induced Mobility Edge in an Atomic Aubry-André Wire}},
  journal = {Phys. Rev. Lett.},
  volume = {129},
  pages = {103401},
  year = {2022},
  doi = {10.1103/physrevlett.129.103401},
  url = {https://doi.org/10.1103/physrevlett.129.103401},
}

@article{Gottlob2025,
  author = {Gottlob, Emmanuel and Borgnia, Dan S. and Slager, Robert-Jan and Schneider, Ulrich},
  title = {{Quasiperiodicity Protects Quantized Transport in Disordered Systems Without Gaps}},
  journal = {PRX Quantum},
  volume = {6},
  pages = {020359},
  year = {2025},
  doi = {10.1103/zvng-w46m},
  url = {https://doi.org/10.1103/zvng-w46m},
}

@article{Mondal2026,
  author = {Mondal, Suman and Gottlob, Emmanuel and Heidrich-Meisner, Fabian and Schneider, Ulrich},
  title = {{Breakdown of bosonic Thouless pump due to interaction in a quasiperiodic lattice}},
  journal = {Phys. Rev. B},
  volume = {113},
  pages = {235131},
  year = {2026},
  doi = {10.1103/6gdw-nmjk},
  url = {https://doi.org/10.1103/6gdw-nmjk},
}

@article{Conte2024FractalHubbard,
  author = {Conte, Monica and Zampronio, Vinicius and Röntgen, Malte and Morais Smith, Cristiane},
  title = {{The Fractal-Lattice Hubbard Model}},
  journal = {Quantum},
  volume = {8},
  pages = {1469},
  year = {2024},
  doi = {10.22331/q-2024-09-11-1469},
  url = {https://doi.org/10.22331/q-2024-09-11-1469},
}

@article{Moustaj2025Polarization,
  author = {Moustaj, Anouar and Krebbekx, Julius and Morais Smith, Cristiane},
  title = {{Anomalous Polarization in One-Dimensional Aperiodic Insulators}},
  journal = {Condensed Matter},
  volume = {10},
  pages = {3},
  year = {2025},
  doi = {10.3390/condmat10010003},
  url = {https://doi.org/10.3390/condmat10010003},
}

@article{MarraNitta2020,
  author = {Marra, Pasquale and Nitta, Muneto},
  title = {{Topologically quantized current in quasiperiodic Thouless pumps}},
  journal = {Phys. Rev. Research},
  volume = {2},
  pages = {042035},
  year = {2020},
  doi = {10.1103/physrevresearch.2.042035},
  url = {https://doi.org/10.1103/physrevresearch.2.042035},
}

@article{Mastropietro1999,
  author = {Mastropietro, Vieri},
  title = {{Small Denominators and Anomalous Behaviour in the Incommensurate Hubbard-Holstein Model}},
  journal = {Commun. Math. Phys.},
  volume = {201},
  pages = {81--115},
  year = {1999},
  doi = {10.1007/s002200050550},
  url = {https://doi.org/10.1007/s002200050550},
}

@article{Mastropietro2016Dense,
  author = {Mastropietro, Vieri},
  title = {{Dense gaps in the interacting Aubry-André model}},
  journal = {Phys. Rev. B},
  volume = {93},
  pages = {245154},
  year = {2016},
  doi = {10.1103/physrevb.93.245154},
  url = {https://doi.org/10.1103/physrevb.93.245154},
}

@article{Mastropietro2016Localization,
  author = {Mastropietro, Vieri},
  title = {{Localization in the Ground State of an Interacting Quasi-Periodic Fermionic Chain}},
  journal = {Commun. Math. Phys.},
  volume = {342},
  pages = {217--250},
  year = {2016},
  doi = {10.1007/s00220-015-2498-2},
  url = {https://doi.org/10.1007/s00220-015-2498-2},
}

@article{Mastropietro2017Spinful,
  author = {Mastropietro, Vieri},
  title = {{Interacting spinning fermions with quasi-random disorder}},
  journal = {Annalen der Physik},
  volume = {529},
  pages = {1600270},
  year = {2017},
  doi = {10.1002/andp.201600270},
  url = {https://doi.org/10.1002/andp.201600270},
}

@article{Mastropietro2022Drude,
  author = {Mastropietro, Vieri},
  title = {{Vanishing of Drude Weight in Interacting Fermions on {$\mathbb{Z}^d$} with Quasi-Periodic Disorder}},
  journal = {J. Stat. Phys.},
  volume = {186},
  pages = {36},
  year = {2022},
  doi = {10.1007/s10955-021-02868-1},
  url = {https://doi.org/10.1007/s10955-021-02868-1},
}

@article{Hida2004Fibonacci,
  author = {Hida, Kazuo},
  title = {{New Universality Class in Spin-One-Half Fibonacci Heisenberg Chains}},
  journal = {Phys. Rev. Lett.},
  volume = {93},
  pages = {037205},
  year = {2004},
  doi = {10.1103/physrevlett.93.037205},
  url = {https://doi.org/10.1103/physrevlett.93.037205},
}

@article{Hida2004XXZ,
  author = {Hida, Kazuo},
  title = {{Real Space Renormalization Group Study of the {$S=1/2$} {XXZ} Chains with Fibonacci Exchange Modulation}},
  journal = {J. Phys. Soc. Jpn.},
  volume = {73},
  pages = {2296--2304},
  year = {2004},
  doi = {10.1143/jpsj.73.2296},
  url = {https://doi.org/10.1143/jpsj.73.2296},
}

@article{Vieira2005PRL,
  author = {Vieira, André P.},
  title = {{Low-Energy Properties of Aperiodic Quantum Spin Chains}},
  journal = {Phys. Rev. Lett.},
  volume = {94},
  pages = {077201},
  year = {2005},
  doi = {10.1103/physrevlett.94.077201},
  url = {https://doi.org/10.1103/physrevlett.94.077201},
}

@article{Vieira2005XXZ,
  author = {Vieira, André P.},
  title = {{Aperiodic quantum {XXZ} chains: Renormalization-group results}},
  journal = {Phys. Rev. B},
  volume = {71},
  pages = {134408},
  year = {2005},
  doi = {10.1103/physrevb.71.134408},
  url = {https://doi.org/10.1103/physrevb.71.134408},
}

@article{Zhang2015Bosons2D,
  author = {Zhang, C. and Safavi-Naini, A. and Capogrosso-Sansone, B.},
  title = {{Equilibrium phases of two-dimensional bosons in quasiperiodic lattices}},
  journal = {Phys. Rev. A},
  volume = {91},
  pages = {031604},
  year = {2015},
  doi = {10.1103/physreva.91.031604},
  url = {https://doi.org/10.1103/physreva.91.031604},
}

@article{NiederleRieger2015,
  author = {Niederle, A. E. and Rieger, H.},
  title = {{Bosons in a two-dimensional bichromatic quasiperiodic potential: Analysis of the disorder in the Bose-Hubbard parameters and phase diagrams}},
  journal = {Phys. Rev. A},
  volume = {91},
  pages = {043632},
  year = {2015},
  doi = {10.1103/physreva.91.043632},
  url = {https://doi.org/10.1103/physreva.91.043632},
}

@article{ZhuYaoSanchezPalencia2023,
  author = {Zhu, Zhaoxuan and Yao, Hepeng and Sanchez-Palencia, Laurent},
  title = {{Thermodynamic Phase Diagram of Two-Dimensional Bosons in a Quasicrystal Potential}},
  journal = {Phys. Rev. Lett.},
  volume = {130},
  pages = {220402},
  year = {2023},
  doi = {10.1103/physrevlett.130.220402},
  url = {https://doi.org/10.1103/physrevlett.130.220402},
}

@article{Ray2016Bosons,
  author = {Ray, Sayak and Pandey, Mohit and Ghosh, Anandamohan and Sinha, Subhasis},
  title = {{Localization of weakly interacting Bose gas in quasiperiodic potential}},
  journal = {New J. Phys.},
  volume = {18},
  pages = {013013},
  year = {2016},
  doi = {10.1088/1367-2630/18/1/013013},
  url = {https://doi.org/10.1088/1367-2630/18/1/013013},
}

@article{MatsudaTezukaKawakami2014,
  author = {Matsuda, Fuyuki and Tezuka, Masaki and Kawakami, Norio},
  title = {{Topological Properties of Ultracold Bosons in One-Dimensional Quasiperiodic Optical Lattice}},
  journal = {J. Phys. Soc. Jpn.},
  volume = {83},
  pages = {083707},
  year = {2014},
  doi = {10.7566/jpsj.83.083707},
  url = {https://doi.org/10.7566/jpsj.83.083707},
}

@article{Ahn2018Quasicrystal,
  author = {Ahn, Sung Joon and Moon, Pilkyung and Kim, Tae-Hoon and Kim, Hyun-Woo and Shin, Ha-Chul and Kim, Eun Hye and Cha, Hyun Woo and Kahng, Se-Jong and Kim, Philip and Koshino, Mikito and Son, Young-Woo and Yang, Cheol-Woong and Ahn, Joung Real},
  title = {{Dirac electrons in a dodecagonal graphene quasicrystal}},
  journal = {Science},
  volume = {361},
  pages = {782--786},
  year = {2018},
  doi = {10.1126/science.aar8412},
  url = {https://doi.org/10.1126/science.aar8412},
}

@article{Yao2018Quasicrystal,
  author = {Yao, Wei and Wang, Eryin and Bao, Changhua and Zhang, Yiou and Zhang, Kenan and Bao, Kejie and Chan, Chun Kai and Chen, Chaoyu and Avila, Jose and Asensio, Maria C. and Zhu, Junyi and Zhou, Shuyun},
  title = {{Quasicrystalline 30° twisted bilayer graphene as an incommensurate superlattice with strong interlayer coupling}},
  journal = {Proc. Natl. Acad. Sci. USA},
  volume = {115},
  pages = {6928--6933},
  year = {2018},
  doi = {10.1073/pnas.1720865115},
  url = {https://doi.org/10.1073/pnas.1720865115},
}

@article{Uri2023Quasicrystal,
  author = {Uri, Aviram and de la Barrera, Sergio C. and Randeria, Mallika T. and Rodan-Legrain, Daniel and Devakul, Trithep and Crowley, Philip J. D. and Paul, Nisarga and Watanabe, Kenji and Taniguchi, Takashi and Lifshitz, Ron and Fu, Liang and Ashoori, Raymond C. and Jarillo-Herrero, Pablo},
  title = {{Superconductivity and strong interactions in a tunable moiré quasicrystal}},
  journal = {Nature},
  volume = {620},
  pages = {762--767},
  year = {2023},
  doi = {10.1038/s41586-023-06294-z},
  url = {https://doi.org/10.1038/s41586-023-06294-z},
}

@article{Hao2024Quasicrystal,
  author = {Hao, Chen-Yue and Zhan, Zhen and Pantaleón, Pierre A. and He, Jia-Qi and Zhao, Ya-Xin and Watanabe, Kenji and Taniguchi, Takashi and Guinea, Francisco and He, Lin},
  title = {{Robust flat bands in twisted trilayer graphene moiré quasicrystals}},
  journal = {Nat. Commun.},
  volume = {15},
  pages = {8437},
  year = {2024},
  doi = {10.1038/s41467-024-52784-7},
  url = {https://doi.org/10.1038/s41467-024-52784-7},
}

@article{Lai2025Quasicrystal,
  author = {Lai, Xinyuan and Li, Guohong and Coe, Angela M. and Pixley, Jedediah H. and Watanabe, Kenji and Taniguchi, Takashi and Andrei, Eva Y.},
  title = {{Moiré periodic and quasiperiodic crystals in heterostructures of twisted bilayer graphene on hexagonal boron nitride}},
  journal = {Nat. Mater.},
  volume = {24},
  pages = {1019--1026},
  year = {2025},
  doi = {10.1038/s41563-025-02222-w},
  url = {https://doi.org/10.1038/s41563-025-02222-w},
}

@article{Liu2026SemiconductorQuasicrystal,
  author = {Liu, Zhida and Gao, Qiang and Li, Yanxing and Espitia, Giovanny and Liu, Xiaohui and Shi, Chuqiao and Zhang, Fan and Kim, Dong Seob and Ni, Yue and Mackenzie, Miles and Abudayyeh, Hamza and Watanabe, Kenji and Taniguchi, Takashi and Han, Yimo and Naik, Mit H. and Shih, Chih-Kang and Khalaf, Eslam and Li, Xiaoqin},
  title = {{Field-tunable valley coupling in a dodecagonal semiconductor quasicrystal}},
  journal = {Nat. Phys.},
  volume = {22},
  pages = {33--38},
  year = {2026},
  doi = {10.1038/s41567-025-03080-8},
  url = {https://doi.org/10.1038/s41567-025-03080-8},
}

@article{Li2025Quasicrystal,
  author = {Li, Jingwei and Bao, Kejie and Sun, Honglin and Yan, Xingxu and Huang, Ting and Zhang, Qicheng and Zhou, Yaoqiang and Huang, Yifeng and Liu, Zhenjing and Das, Paul Masih and You, Jiawen and Zhao, Jiong and Xu, Jianbin and Pan, Xiaoqing and Mi, Yongli and Zhu, Junyi and Gao, Zhaoli},
  title = {{Emergent moiré fringes in direct-grown quasicrystals}},
  journal = {Phys. Rev. B},
  volume = {111},
  pages = {235449},
  year = {2025},
  doi = {10.1103/r8d8-rgw7},
  url = {https://doi.org/10.1103/r8d8-rgw7},
}

@article{Hoke2026Trilayer,
  author = {Hoke, Jesse C. and Li, Yifan and Hu, Yuwen and May-Mann, Julian and Watanabe, Kenji and Taniguchi, Takashi and Devakul, Trithep and Sharpe, Aaron and Feldman, Benjamin E.},
  title = {{Link between thermodynamic correlation signatures and superconductivity in twisted trilayer graphene}},
  journal = {Nat. Nanotechnol.},
  volume = {21},
  pages = {772--778},
  year = {2026},
  doi = {10.1038/s41565-026-02155-8},
  url = {https://doi.org/10.1038/s41565-026-02155-8},
}

@article{Xia2025MagicContinuum,
  author = {Xia, Li-Qiao and Uri, Aviram and Yan, Jiaojie and Sharpe, Aaron and Gaggioli, Filippo and Ticea, Nicole S. and May-Mann, Julian and Watanabe, Kenji and Taniguchi, Takashi and Fu, Liang and Devakul, Trithep and Smet, Jurgen H. and Jarillo-Herrero, Pablo},
  title = {{Magic continuum in multi-moir\'e twisted trilayer graphene}},
  journal = {arXiv preprint arXiv:2509.03583},
  year = {2025},
  eprint = {2509.03583},
  archivePrefix = {arXiv},
  primaryClass = {cond-mat.mes-hall},
  url = {https://arxiv.org/abs/2509.03583},
}

@article{ImadaFujimoriTokura1998,
  author = {Imada, Masatoshi and Fujimori, Atsushi and Tokura, Yoshinori},
  title = {Metal-insulator transitions},
  journal = {Rev. Mod. Phys.},
  volume = {70},
  pages = {1039--1263},
  year = {1998},
  doi = {10.1103/RevModPhys.70.1039},
  url = {https://doi.org/10.1103/RevModPhys.70.1039},
}

@article{orso2009lattice,
  title={Lattice modulation spectroscopy of strongly interacting bosons in disordered and quasiperiodic optical lattices},
  author={Orso, G and Iucci, A and Cazalilla, MA and Giamarchi, Thierry},
  journal={Physical Review A—Atomic, Molecular, and Optical Physics},
  volume={80},
  number={3},
  pages={033625},
  year={2009},
  publisher={APS}
}

@article{vongkovit2024effective,
  title={Effective Luttinger parameter and Kane-Fisher effect in quasiperiodic systems},
  author={Vongkovit, Teerit J and Singh, Hansveer and Vasseur, Romain and Gopalakrishnan, Sarang},
  journal={Physical Review B},
  volume={110},
  number={2},
  pages={L020201},
  year={2024},
  publisher={APS}
}

@article{haldane1983nonlinear,
  title={Nonlinear field theory of large-spin Heisenberg antiferromagnets: Semiclassically quantized solitons of the one-dimensional easy-axis N{\'e}el state},
  author={Haldane, F Duncan M},
  journal={Physical review letters},
  volume={50},
  number={15},
  pages={1153},
  year={1983},
  publisher={APS}
}

@article{Lee2023Rydberg,
  title = {{Rydberg}-dressed spin-$1/2$ {Fermi} gases in one dimension},
  author = {Lee, Junhyun and Volkov, Pavel A. and DeSalvo, B. J. and Pixley, J. H.},
  journal = {Phys. Rev. A},
  volume = {107},
  number = {5},
  pages = {053307},
  year = {2023},
  month = {May},
  publisher = {American Physical Society},
  doi = {10.1103/PhysRevA.107.053307},
  url = {https://doi.org/10.1103/PhysRevA.107.053307}
}

@article{tang2025measurement,
  title={The measurement-induced phase transition in strongly disordered spin chains},
  author={Tang, Yicheng and Kattel, Pradip and Pal, Arijeet and Yuzbashyan, Emil A and Pixley, JH},
  journal={arXiv preprint arXiv:2512.02100},
  year={2025}
}

@article{an2018engineering,
  title={Engineering a flux-dependent mobility edge in disordered zigzag chains},
  author={An, Fangzhao Alex and Meier, Eric J and Gadway, Bryce},
  journal={Physical Review X},
  volume={8},
  number={3},
  pages={031045},
  year={2018},
  publisher={APS}
}

@article{Bampoulis2023Germanene,
  title = {Quantum Spin Hall States and Topological Phase Transition in Germanene},
  author = {Bampoulis, Pantelis and Castenmiller, Carolien and Klaassen, Dennis J. and van Mil, Jelle and Liu, Yichen and Liu, Cheng-Cheng and Yao, Yugui and Ezawa, Motohiko and Rudenko, Alexander N. and Zandvliet, Harold J. W.},
  journal = {Phys. Rev. Lett.},
  volume = {130},
  issue = {19},
  pages = {196401},
  numpages = {6},
  year = {2023},
  month = {May},
  publisher = {American Physical Society},
  doi = {10.1103/PhysRevLett.130.196401},
  url = {https://link.aps.org/doi/10.1103/PhysRevLett.130.196401}
}

@article{ChouCanoPixley2021,
  title = {Band manipulation and spin texture in interacting moir{\'e} helical edges},
  author = {Chou, Yang-Zhi and Cano, Jennifer and Pixley, J. H.},
  journal = {Physical Review B},
  volume = {104},
  number = {20},
  pages = {L201113},
  year = {2021},
  month = {Nov},
 publisher = {American Physical Society},
  doi = {10.1103/PhysRevB.104.L201113},
  url = {https://doi.org/10.1103/PhysRevB.104.L201113}
}

@article{Bampoulis2024TwistedGermanene,
  title = {Moir{\'e}-modulated band gap and van Hove singularities in twisted bilayer germanene},
  author = {Bampoulis, Pantelis and Castenmiller, Carolien and Klaassen, Dennis J and V Mil, Jelle and de Boeij, Paul L and Ezawa, Motohiko and Zandvliet, Harold J W},
  journal = {2D Materials},
  volume = {11},
  number = {3},
  pages = {035016},
  year = {2024},
  month = {May},
  publisher = {IOP Publishing},
  doi = {10.1088/2053-1583/ad4166},
  url = {https://doi.org/10.1088/2053-1583/ad4166}
}
\fi

\SupplementDocumentEnd

\end{document}